\documentclass[11pt,authoryear,round]{elsarticle}

\usepackage[english]{babel}

\usepackage{geometry}
\usepackage{amsmath}
\usepackage{amssymb}
\usepackage{mathtools}
\usepackage{amsthm}
\usepackage{graphicx}
\usepackage{booktabs}
\usepackage{array}
\usepackage{siunitx}
\usepackage{listings}
\usepackage{xcolor}
\usepackage{float}
\usepackage{titlesec}

\titleformat{\paragraph}[runin]
  {\normalfont\normalsize\bfseries}
  {}
  {0pt}
  {}
\titlespacing*{\paragraph}
  {2em}  
  {0pt}  
  {0.5em}  

\usepackage[section]{placeins}
\usepackage{algorithm}
\usepackage{algpseudocode}
\algrenewcommand\algorithmicrequire{\textbf{Input:}}
\algrenewcommand\algorithmicensure{\textbf{Output:}}
\usepackage[colorlinks=true, allcolors=blue]{hyperref}

\newtheorem{proposition}{Proposition}

\theoremstyle{definition}

\newtheorem*{definition}{Definition}

\usepackage{xcolor}
\usepackage[normalem]{ulem}

\definecolor{JueGreen}{RGB}{0,128,0}

\begin{document}
\begin{frontmatter}

\title{Fly Parcels to Remove Truck Stops: The Economics of Selective Drone Delivery}

\author[a]{Qi Liu}
\author[a]{Jue Zhou}
\author[b]{Dingshan Sun}
\author[a]{Yiming Bie}
\author[b]{Wanjing Ma}

\address[a]{School of Transportation, Jilin University,\\
5988 Renmin St., Changchun, Jilin 130022, China}
\address[b]{Key Laboratory of Road and Traffic Engineering of the Ministry of Education, College of Transportation, Tongji University, 4800 Cao'an Rd., Shanghai 201804, China}

\begin{abstract}
Conventional hybrid truck--drone models impose a uniform spatial boundary on all eligible parcels, overlooking stop-level cost indivisibility: a truck's fixed stop and routing cost vanishes only when drones deliver \emph{every} parcel at an address, amortizing that saving across all required flights. Extending spatial market-area theory via continuous approximation, we jointly optimize drone entry, hub density, and address-specific service radii. Optimal deployment obeys \emph{fly parcels to remove truck stops}: an \emph{inverse parcel-count rule} assigns clearable addresses wider radii that decline with parcel count, while a simpler \emph{two-radius rule} retains the clearable--non-clearable split. Selectivity induces a counterintuitive ``cherry-picking'' effect: flying fewer parcels lowers total cost while supporting fewer hubs and larger service areas. At optimal density, the highest-yield class achieves gap-free coverage, and a closed-form cubic threshold rules out unprofitable entry ex ante. Across synthetic sweeps, six city networks, and 3,052 Amazon routes, benchmark Amazon replays show that all-eligible service \emph{raises} cost by 5.47\% and a uniform radius saves 0.31\%, whereas the inverse and two-radius rules save 2.35\% and 2.01\% under tour consolidation. Static radii calibrated from historical demand nearly match daily re-optimization, decoupling hub planning from daily dispatch.
\end{abstract}
\end{frontmatter}

    

    
    
        
    


\section{Introduction}\label{sec:introduction}

Commercial drone delivery is moving from pilot trials to routine 
urban operations, with Amazon Prime Air serving 10 U.S. metropolitan 
areas in 2026 \citep{greenawalt2026primeair} and Meituan operating 
70 urban routes across cities including Shenzhen, Shanghai, and 
Dubai \citep{meituan2026csr}. By flying directly over congested 
traffic and circuitous road networks, drones offer an additional 
means of serving urban last-mile demand. However, given their 
weight and size limitations \citep{madani2022hybrid,bettisorbelli2024uav}, 
drones can serve only a subset of this demand. Their introduction 
into existing parcel distribution networks therefore gives rise 
to hybrid delivery systems in which trucks and drones jointly 
serve urban last-mile demand.

One configuration of such hybrid delivery systems relies on 
local hubs from which drones serve nearby addresses. Trucks 
operate in milk-run mode, carrying multiple parcels to multiple 
addresses on a single route, whereas drones operate in a 
hub-and-spoke mode, delivering one parcel at a time from local 
hubs replenished by trucks (Figure~\ref{fig:operations}). 
For parcel carriers, designing such a system involves 
determining \emph{which} parcels should fly, \emph{how far} 
from each hub drones should serve them, and \emph{how densely} 
drone hubs should be deployed. An important consideration in 
these decisions is the amount of truck work that drone deliveries 
can replace. A substantial portion of last-mile trucking costs 
is incurred \emph{per stop}, including parking, doorstep access, 
and local driving, rather than per parcel. Assigning some of 
the parcels bound for an address to drones saves the time the 
truck driver would spend handling those parcels. If drones 
deliver every parcel at the address, the truck can skip the 
stop and save its fixed service time and associated local 
driving. However, eliminating a truck stop may require one 
flight at some addresses and several flights at others, while 
some addresses always require a truck visit because they receive 
ineligible parcels. The amount of truck work saved per drone 
flight therefore varies with the composition of demand at 
each address. Ignoring this stop-level indivisibility is not merely a second-order approximation error: near the break-even margin, dispatching drones to every eligible parcel indiscriminately can increase total system
cost rather than reduce it.

The truck work saved per flight is central to determining 
how far drones should serve demand from a hub. In classical 
spatial market-area analysis, serving a more distant customer 
is economical when the benefit covers the additional travel 
cost \citep{launhardt1885,losch1954economics,beckmann1989shape}. 
A homogeneous economic benefit per unit of demand gives rise 
to a common economic service boundary. In hybrid truck--drone 
delivery, however, parcels at the same distance from a hub 
may yield different economic benefits when transferred to 
drones. This reflects a broader class of spatial mode-splitting 
and facility-entry problems with multi-unit bundled demand 
and all-or-nothing fixed-cost elimination. The economic reach 
of a facility in such settings depends not only on the spatial 
distribution of demand but also on how demand is bundled at 
each location. As the economic service area determines the 
demand from which a facility can generate savings to cover 
its fixed costs, the composition of demand also has 
implications for facility density and market entry.

These observations suggest that the strategic design of 
drone delivery networks requires a joint consideration of 
address-level demand composition, economic service boundaries, 
and hub density. Yet the literature does not fully provide 
such a framework. Existing studies characterize economical 
delivery distances \citep{zhang2024continuous}, optimize 
drone facilities \citep{lamb2024planning}, and examine mixed 
fleets and operator productivity 
\citep{lamb2023mixed,hansen2024multimodal}. Although 
\citet{lohn2017buzz} explicitly accounts for the truck visits 
that remain after parcels are transferred to drones, existing 
spatial models typically apply a uniform economic boundary 
to eligible parcels within a zone. Thus, it remains unclear 
how far drones should serve different types of addresses 
and how such differentiated service coverage shapes optimal 
hub density and the conditions for drone entry.

This paper addresses this gap by developing an analytical 
framework that links drone service coverage to hub network 
design through the truck work saved by drone deliveries. 
We characterize delivery demand at the address level, 
distinguishing addresses according to the number of parcels 
they receive and whether their truck visits can be eliminated. 
A parcel is \emph{eligible} if it meets the drone's weight 
and size limits, and an address is \emph{clearable} if every 
parcel delivered there is eligible. Building on classical 
spatial market-area theory, we develop a continuous-approximation 
model that jointly determines service radii for different 
address classes and hub density to minimize total truck--drone 
delivery cost. This framework enables an analytical 
characterization of optimal service coverage and hub-density 
equilibrium, as well as an examination of how alternative 
service policies and address-level demand composition affect 
the economic viability of drone deployment.

Within this framework, our primary conceptual contribution is to establish the operating principle \emph{fly parcels to remove truck stops} and trace its implications from address-level coverage to hub network structure. Exploiting the convexity of the fixed-density coverage problem, we derive an \emph{inverse parcel-count rule} that assigns wider service radii to clearable addresses requiring fewer flights, alongside a simpler \emph{two-radius rule} separating clearable from non-clearable stops. At the network level, the analysis shows that optimal hub density achieves gap-free coverage for the highest-yield address class and yields a closed-form cubic threshold that rules out unprofitable deployment ex ante. Comparing all-eligible, common-radius, two-radius, and inverse-rule designs further reveals a network-level ``cherry-picking'' effect: flying fewer parcels concentrates sorties on high-yield stops, lowering total cost while supporting fewer hubs and larger service cells across standard operating regimes. Simple diagnostic indicators then identify when the two-radius simplification suffices in place of full parcel-count differentiation, providing a transparent link between analytical optimality and operational convenience.

Our computational study examines both the theoretical predictions and practical implications of the proposed
framework through synthetic routing experiments, , multi-class network sweeps, microscopic SUMO street-network simulations in six cities, and replays of historical $3{,}052$ Amazon delivery routes \citep{merchan2022amazon}.
The results demonstrate that selective coverage consistently outperforms uniform-radius and all-eligible baselines under realistic routing and street geometry, and that static radii calibrated from historical demand closely match daily re-optimization. Equally importantly, the empirical replays delineate clear commercial boundaries: while selective coverage is necessary to turn hybrid operations profitable near break-even, net savings at moderate wages still hinge on consolidating residual truck tours, containing hub fixed costs, and supervising multiple drones per operator. Together, these findings provide actionable guidance for coordinating strategic hub network planning with daily dispatch in urban last-mile delivery.

The remainder of the paper is organized as follows. Section~\ref{sec:related} reviews related literature. 
Section~\ref{sec:setting} presents the studied problem in detail. Section~\ref{sec:method} formulates the continuum model of hybrid truck--drone delivery, and Section~\ref{sec:rules} derives the coverage rules, network properties, and entry threshold. Section~\ref{sec:experiments} presents our four numerical and empirical experiments, and Section~\ref{sec:conclusion} concludes with managerial implications and directions for future research. Appendix~\ref{app:proofs} contains all proofs, Appendix~\ref{app:technical} details the algorithms, and the online supplementary material provides additional experimental details.

\section{Related literature}\label{sec:related}

To situate our research within the broader context, we begin
with studies on the strategic and operational design of
drone delivery networks (Section~\ref{sec:jointdesign}).
We then examine the economic service boundaries of hybrid
delivery systems to contextualize our primary theoretical
contribution (Section~\ref{sec:ecoreview}).
\subsection{Strategic design of hybrid delivery systems}
\label{sec:jointdesign}

Strategic planning is a central theme in the drone delivery
literature, focusing on facility location, service coverage,
and fleet sizing. Facility-location studies examine how
flight range, capacity, and profitability govern site
selection and delivery assignment
\citep{hong2018range,chauhan2019maximum,chauhan2022profit}.
More recent studies incorporate operational considerations
into system design, including inventory holding and ground
replenishment \citep{lamb2024planning}, relay-point selection
and collaborative truck--drone routing
\citep{gobachew2026hybrid,yang2025relay}, and fleet sizing
and operator supervision
\citep{lamb2023mixed,nam2026sequential}.

When drone delivery is integrated with conventional truck
delivery, system performance depends not only on how drone
services are organized but also on how they affect truck
operations. In truck-launched hybrid systems, this interaction
has been extensively studied through the coordination of
truck routes and drone sorties
\citep{murray2015flying,agatz2018optimization}.
Another strand of research examines the truck service that
remains after parcels are transferred to drones.
\citet{lohn2017buzz} explicitly accounts for remaining
truck stops, while \citet{tavana2017drone} examine the
economic implications of the number of parcels per stop.
\citet{lemardele2021potentialities} further distinguish
fixed service time per truck stop from additional handling
time per parcel.
Related operational models accommodate multi-parcel
addresses and order splitting
\citep{kim2020rooftops,yang2025integrated}. In operational routing studies, this interaction
has been extensively analyzed through formulations and algorithms for
truck-launched and multi-drone delivery
\citep{murray2015flying,agatz2018optimization,wang2019vehicle,roberti2021exact,tinic2023exact},
energy-constrained drone routing \citep{cheng2020drone},
and drone-assisted resupply of en-route delivery vehicles
\citep{dayarian2020same}.
Together, these studies highlight the importance of
evaluating drone services in relation to the truck
operations they replace.

\subsection{Spatial market-area theory and hybrid delivery economics}\label{sec:ecoreview}

Spatial market-area theory establishes a relationship
between the economic margin of serving demand, transportation
costs, and the spatial configuration of facilities
\citep{launhardt1885,losch1954economics,beckmann1989shape}.
Under homogeneous per-unit margins and standard spatial
assumptions, a common economic service radius can be
established, linking market-area size to facility spacing
and entry conditions.
In transportation and logistics, continuous approximation
provides a tractable approach to characterizing such
spatial relationships as functions of demand density
and aggregate operating characteristics
\citep{daganzo1984distance,daganzo2005logistics,
ansari2018advancements}. Within this methodological lineage,
continuum models have been validated against discrete terminal
layouts \citep{ouyang2006discretization} and extended to
multi-echelon urban parcel distribution \citep{winkenbach2016enabling},
integrated first- and last-mile urban e-commerce routing
\citep{bergmann2020integrating}, and continuous-space service
facility location under last-mile congestion and disruption risks
\citep{wang2022planning}.

This approach has likewise been extended to the economic design
of multimodal and hybrid delivery systems
\citep{carlsson2018coordinated,qi2018shared}.
In hybrid truck--drone delivery,
\citet{zhang2024continuous} derive economic boundaries
between truck-only, drone-only, and integrated delivery
systems, while \citet{jasmine2024service} examine the
service areas of urban drone ports and
\citet{hansen2024multimodal} compare multimodal strategies
involving truck-supplied drone facilities.
These studies establish spatial conditions under which
different delivery modes or system configurations are
economically preferable.
Their analyses, however, typically rely on common
economic boundaries within a service zone.

When the economic margins differ across demand classes
because of shared service costs, the relationship between
service coverage and facility spacing becomes more complex.
In hybrid delivery systems, the economic margin per drone
flight depends on whether a truck stop can be eliminated
and how many flights are required to eliminate it.
Whether classical market-area properties extend to such
demand structures, and how the resulting service boundaries
jointly determine facility spacing and entry, remain open
analytical questions.

\subsection{Research gap}

Although the literature has made substantial progress in
the integrated design of hybrid delivery systems and the
spatial economic analysis of delivery services, an important
gap remains at the intersection of these research streams.
Research on hybrid delivery operations has recognized
the economic importance of multi-parcel addresses and
residual truck stops, while spatial economic models have
established analytical relationships between service
boundaries and facility deployment, typically under
homogeneous demand margins.

To the best of our knowledge, the literature still lacks
a spatial economic framework that internalizes address-level
stop elimination into the joint design of drone service
coverage and hub density.
This gap motivates the present study, which extends
classical spatial market-area theory to multi-parcel
demand with stop-level cost indivisibility.

\section{Problem description}\label{sec:setting}

We study the strategic design of a hub-based hybrid
truck--drone delivery system. The planner determines
whether to introduce drone services, how densely to
deploy drone hubs, and how delivery demand should be
allocated between trucks and drones.
A candidate design is evaluated through the daily
delivery operations it induces, including truck delivery
tours, drone flights, and the replenishment of drone hubs.
The objective is to minimize total delivery cost while
satisfying all delivery demand and operational constraints. The input data and notation used to define the system
are summarized in Table~\ref{tab:system_definition}.

\begin{figure}[htbp]
\centering
\includegraphics[width=0.65\textwidth]{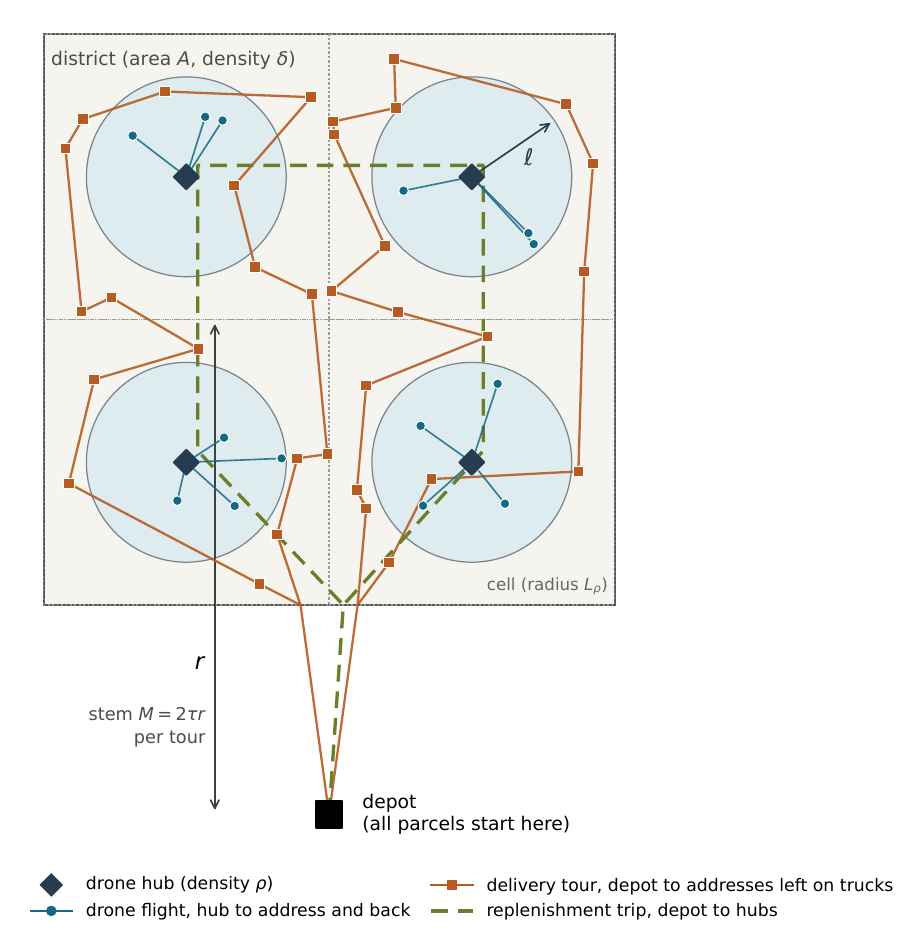}
\caption{Schematic of the hybrid truck--drone delivery system. Trucks perform direct delivery tours and
separate hub replenishment trips, while drones
selectively serve addresses within class-specific
service radii around each hub.}
\label{fig:operations}
\end{figure}

Consider an urban district of area $A$, supplied by
a depot located outside the district at a straight-line
distance $r$ from its center (Figure~\ref{fig:operations}).
Every parcel originates at the depot and is delivered
through one of two channels. Truck delivery tours
depart from the depot, serve multiple addresses in
milk-run mode, and return to the depot.
Parcels assigned to drones are transported from the
depot to local hubs on separate replenishment trips.
Drones operate in hub-and-spoke mode, delivering
individual parcels from their assigned hubs and
returning to the same hubs.

\begin{table}[htbp]
\centering\scriptsize
\caption{Input data and system definition. Values in brackets are the defaults used in every experiment unless stated otherwise.}
\label{tab:system_definition}
\setlength{\tabcolsep}{3.5pt}\renewcommand{\arraystretch}{1.08}
\begin{tabular}{@{}
  >{\raggedright\arraybackslash}p{0.070\textwidth}
  >{\raggedright\arraybackslash}p{0.407\textwidth}
  @{\hspace{14pt}}
  >{\raggedright\arraybackslash}p{0.068\textwidth}
  >{\raggedright\arraybackslash}p{0.385\textwidth}@{}}
\toprule
Symbol & Description & Symbol & Description\\
\midrule
\multicolumn{2}{@{}l}{\emph{Demand and spatial characteristics}} & \multicolumn{2}{@{}l}{\emph{Truck operations}}\\
$\delta, A$ & Daily parcel density (parcels/km$^2$/day); district area (km$^2$) & $C$ & Parcel capacity per truck delivery tour\\
$r$ & Straight-line distance from depot to district center (km) & $H$ & Maximum duration of a truck tour [9~h]\\
$\mathcal J, f_j$ & Set of address classes; proportion of class-$j$ addresses & $v_T$ & Average truck travel speed [20~km/h]\\
$n_j, k_j$ & Parcels and drone-eligible parcels per class-$j$ address & $\tau$ & Road circuity factor [1.4]\\
$\mathcal C, \mathcal O$ & Sets of clearable and non-clearable address classes & $s_T$ & Fixed service time per truck stop (h)\\
$\sigma, e_j$ & Mean parcels per address; eligible parcel share of class $j$ & $s_p$ & Additional handling time per parcel (h)\\
\addlinespace[6pt]
\multicolumn{2}{@{}l}{\emph{Drone operations}} & \multicolumn{2}{@{}l}{\emph{Hub and replenishment operations}}\\
$v_D$ & Average drone flight speed [60~km/h] & $P$ & Upper bound on drones based per hub\\
$R$ & Maximum round-trip flight range [4~km] & $H_D$ & Daily operating window per drone [12~h]\\
$\tau_D$ & Air circuity factor [1.15] & $\alpha$ & Share of operating window available [0.85]\\
$s_D$ & Fixed non-cruise time per sortie [270~s] & $\eta$ & Share of available drone-hours schedulable [1]\\
$E_0$ & Fixed energy consumption per sortie [0.059~kWh] & $C_R$ & Parcel capacity per replenishment trip [600]\\
$\mu$ & Number of drones supervised per operator & $c_H$ & Fixed daily cost per hub (USD/day)\\
\addlinespace[6pt]
\multicolumn{4}{@{}l}{\emph{Two-class case}}\\
$F, M$ & Clearable and mixed address classes & $n_F, n_M$ & Parcels per clearable and mixed address\\
$f$ & Proportion of clearable addresses ($f=f_F$) & $k_M$ & Eligible parcels per mixed address\\
\bottomrule
\end{tabular}
\end{table}

Let $\delta$ denote the daily parcel demand density,
so that the district receives $\delta A$ parcels
per day. A parcel is \emph{eligible} if it meets
the drone's weight and size limits. Let $\mathcal J$
denote the set of address classes, where each class
$j\in\mathcal J$ is characterized by a pair $(n_j,k_j)$:
an address in class $j$ receives $n_j\geq1$ parcels,
of which $0\leq k_j\leq n_j$ are eligible.
A proportion $f_j$ of addresses belongs to class $j$,
with $\sum_{j\in\mathcal J}f_j=1$.
An address is \emph{clearable} if all its parcels
are eligible ($k_j=n_j$), and \emph{non-clearable}
otherwise. Let $\mathcal C$ and $\mathcal O$ denote
the corresponding sets of address classes.
Non-clearable classes with $0<k_j<n_j$ are referred
to as \emph{mixed} classes, whereas those with
$k_j=0$ contain no eligible parcels.

The mean number of parcels per address, $\sigma$,
and the share of total parcel demand comprising
eligible parcels at class-$j$ addresses, $e_j$,
are given by
\begin{equation}
    \sigma=\sum_{j\in\mathcal J}f_jn_j,
    \qquad
    e_j=\frac{f_jk_j}{\sigma}.
    \label{eq:composition}
\end{equation}
The district therefore contains $\delta A/\sigma$
addresses, with an address density of $\delta/\sigma$.
In empirical applications, the demand density $\delta$
and address-class proportions $f_j$ can be estimated
from historical delivery records.
A special case used throughout the analysis involves
two address classes. A proportion $f=f_F$ of addresses
belongs to a clearable class $F\in\mathcal C$, with
$n_F$ eligible parcels, while the remaining addresses
belong to a mixed class $M\in\mathcal O$, with $n_M$
parcels, of which $0<k_M<n_M$ are eligible. In this case,
\begin{equation}
    \sigma=fn_F+(1-f)n_M,
    \qquad
    e_F=\frac{fn_F}{\sigma},
    \qquad
    e_M=\frac{(1-f)k_M}{\sigma}.
    \label{eq:twoclass}
\end{equation}

The strategic design and delivery operations are
linked through drone service coverage.
If drone services are introduced, let $N>0$ denote
the number of hubs deployed in the district, with
hub density $\rho=N/A$.
Each hub is associated with a service cell of area
$1/\rho$. Let
\begin{equation}
    L_\rho=\frac{1}{\sqrt{\pi\rho}}
    \label{eq:cellradius}
\end{equation}
denote the radius of a circle with the same area
as the service cell.
For each address class $j$ with $k_j>0$, let $\ell_j$
denote its drone service radius, common to all hubs.
Within this radius, all eligible parcels at class-$j$
addresses are assigned to drones, while the remaining
parcels are delivered by trucks.
Let $a_j$ denote the proportion of class-$j$ addresses
covered by drone service.
The design of a hybrid delivery system is therefore
characterized by the hub density $\rho$ and the vector
of class-specific service radii
$\ell=(\ell_j)_{j:k_j>0}$.

Before turning to the analytical model, we state
the main assumptions underlying the system
representation.

\begin{itemize}

\item \textbf{Demand representation.}
The daily parcel demand density $\delta$ and
address-class proportions $f_j$ characterize a
representative operating day and are taken as given.
Addresses of each class are uniformly distributed
over the district. All eligible parcels are assumed
to have identical flight requirements and landing
accessibility. In dense urban areas
where multi-unit buildings combine high parcel counts with restricted landing access,
practical inaccessibility would further concentrate drone service on low-parcel clearable
addresses, reinforcing the selective-coverage mechanism below.

\item \textbf{Spatial representation.}
Each address is associated with its nearest hub.
For analytical tractability, the service cells are
represented by equal-area circles centered at their
respective hubs, abstracting from irregular cell
boundaries and individual hub locations.

\item \textbf{Truck operations.}
Ground vehicles are homogeneous electric delivery vans (called trucks below)
with parcel capacity $C$, maximum tour duration
$H$, and average travel speed $v_T$.
Road distances are approximated using a circuity
factor $\tau$, defined as the ratio of road distance
to straight-line distance.
Each address can be served in a single truck visit,
requiring a fixed service time $s_T$ and an
additional handling time $s_p$ per parcel.
Truck tours can be reorganized after parcels are
transferred to drones.

\item \textbf{Drone operations.}
Drones are homogeneous and carry one parcel per
round-trip sortie, with flight speed $v_D$ and
round-trip range $R$.
Each sortie incurs a fixed non-cruise time $s_D$ for loading, takeoff, delivery, and landing, together with a fixed energy consumption $E_0$.
An aircraft is occupied throughout its delivery
cycle, including handling, flight, and turnaround.
Flight distances are approximated using an air
circuity factor $\tau_D$, defined as the ratio of
flight distance to straight-line distance.
Each operator supervises $\mu$ drones.

\item \textbf{Hub operations.}
Each hub incurs a fixed daily cost $c_H$ and
can accommodate at most $P$ drones, each with
a daily operating window $H_D$.
The fleet limit $P$ is an exogenous planning
parameter reflecting fleet availability or hub
capacity; the actual number of drones deployed
may be smaller.
Aircraft availability $\alpha$ denotes the
proportion of the operating window available
for service; it lowers available drone-hours (Eq.~\eqref{eq:site}) and raises the cost per working hour (Eq.~\eqref{eq:rates}). The utilization allowance
$\eta$ denotes the proportion of available time
that may be scheduled (e.g., setting $\eta=0.8$ reserves a fifth of available time against weather or maintenance disruptions).
Both factors are fixed; $\eta$ enters only the capacity limit and equals $1$ unless
otherwise specified.
Shared takeoff, landing, and ground-handling
facilities are assumed to provide sufficient
throughput for the planned fleet.
Replenishment vehicles have a parcel capacity
$C_R$ and may supply multiple hubs on one trip.

\item \textbf{Operational aggregation.}
Truck tour counts and replenishment loads are
treated as continuous quantities at the planning
level, with replenishment costs approximated
using full, divisible loads.
Detailed vehicle routing, drone scheduling,
hub-level queuing, and airspace congestion are
not explicitly modeled.
Labor and equipment are priced continuously in proportion to productive operating time, without modeling minimum paid shifts, integer fleet and staffing constraints, or separately costed idle reserves. Translating
reduced truck hours into paid labor savings therefore presumes that residual truck tours
can be re-consolidated.

\end{itemize}

All vehicle capacities, travel speeds, operating
windows, and demand densities are positive.
Cost, energy consumption, and service-time parameters
are nonnegative, with $0<\alpha,\eta\leq1$.
Under the spatial and demand assumptions above,
the coverage of each address class with eligible
parcels is given by

\begin{equation}
    a_j=\pi\rho\ell_j^2
       =\frac{\ell_j^2}{L_\rho^2},
    \qquad 0\leq\ell_j\leq L_\rho,
    \quad j\in\mathcal J:\ k_j>0.
    \label{eq:coverage}
\end{equation}

For classes with $k_j=0$, we set $a_j=0$. Full coverage ($a_j=1$) means every class-$j$ address in the district lies within its hub's service radius and is served by drone.
Given the coverage vector $a=(a_j)_{j\in\mathcal J}$,
the proportion of parcels assigned to drones,
$\phi(a)$, and the proportion of addresses that
still require a truck visit, $q(a)$, are

\begin{equation}
    \phi(a)=\sum_{j\in\mathcal J}e_ja_j,
    \qquad
    q(a)=1-\sum_{j\in\mathcal C}f_ja_j.
    \label{eq:remaining}
\end{equation}

While $\phi(a)$ determines the parcel workload
transferred to drones, $q(a)$ and the spatial
distribution of remaining addresses characterize
the residual truck service requirements.
All classes with eligible parcels contribute to the share of parcels flown, whereas only clearable classes contribute to the reduction in truck stops.

\section{Analytical model}\label{sec:method}

This section formulates the joint design problem in terms of hub density and drone service coverage. The cost functions are derived using continuous approximation. Table~\ref{tab:model_parameters} lists the additional notation used in the model.

\begin{table}[p]
\centering\scriptsize
\caption{Additional model parameters, decision variables, and derived quantities.}
\label{tab:model_parameters}
\setlength{\tabcolsep}{3.5pt}\renewcommand{\arraystretch}{1.08}
\begin{tabular}{@{}
  >{\raggedright\arraybackslash}p{0.094\textwidth}
  >{\raggedright\arraybackslash}p{0.246\textwidth}
  >{\raggedright\arraybackslash}p{0.105\textwidth}
  @{\hspace{10pt}}
  >{\raggedright\arraybackslash}p{0.094\textwidth}
  >{\raggedright\arraybackslash}p{0.228\textwidth}
  >{\raggedright\arraybackslash}p{0.133\textwidth}@{}}
\toprule
Symbol & Description & Def./Ref. & Symbol & Description & Def./Ref.\\
\midrule
\multicolumn{3}{@{}l}{\emph{Design variables and coverage}} & \multicolumn{3}{@{}l}{\emph{Objective and feasibility}}\\
$\mathcal N$ & Set of candidate positive hub counts & Sec.~\ref{sec:problem} & $G_\rho(a), G_0$ & Hybrid and truck-only costs per original parcel & Eqs.~\eqref{eq:objective}, \eqref{eq:system_design}\\
$N, \rho$ & Hub count and density ($\rho=N/A$) & Sec.~\ref{sec:setting} & $G_\rho^*$ & Minimum hybrid cost at density $\rho$ & Eq.~\eqref{eq:fixed_density_problem}\\
$\ell_j, a_j$ & Service radius and coverage of class $j$ & Eq.~\eqref{eq:coverage} & $\ell_R, \bar a_\rho$ & Flight-range limit [1.74~km]; coverage bound & Eq.~\eqref{eq:range}\\
$L_\rho$ & Radius of equivalent hub service cell & Eq.~\eqref{eq:cellradius} & $\bar L_\rho, Z(a)$ & Full-cell mean sortie distance; coverage factor & Eq.~\eqref{eq:flight}\\
$\phi(a), q(a)$ & Shares of parcels flown and truck stops left & Eq.~\eqref{eq:remaining} & $t_{D,\rho}(a)$ & Flight time per original parcel & Eq.~\eqref{eq:flight}\\
$\mathcal A_\rho$ & Feasible coverage set at density $\rho$ & Sec.~\ref{sec:problem} & $w_\rho(a), W_\rho$ & Required and usable drone-hours per original parcel & Eqs.~\eqref{eq:workload}, \eqref{eq:site}\\
\addlinespace[6pt]
\multicolumn{3}{@{}l}{\emph{Cost inputs and rates}} & \multicolumn{3}{@{}l}{\emph{Truck delivery}}\\
$w_T, w_D$ & Hourly labor costs (drivers; operators) & Sec.~\ref{sec:costs} & $\chi$ & Local truck tour-length constant & Eq.~\eqref{eq:localbase}\\
$c_T^{\rm cap}, c_D^{\rm cap}$ & Hourly equipment costs (trucks; drones) & Sec.~\ref{sec:costs} & $L_S, \tilde H$ & Depot round-trip stem; remaining tour time & Sec.~\ref{sec:remaining}\\
$p_e$ & Electricity price (USD/kWh) & Sec.~\ref{sec:costs} & $h(a)$ & Truck service time per original parcel & Eq.~\eqref{eq:handling}\\
$e_T, e_D$ & Energy consumption per km (truck; drone) & Sec.~\ref{sec:costs} & $\bar\lambda, \bar d$ & Baseline local driving per parcel and stop & Eq.~\eqref{eq:localbase}\\
$\gamma_T, \gamma_D$ & Cost per working hour (truck; drone) & Eq.~\eqref{eq:rates} & $p(a)$ & Share of baseline local truck driving left & Eq.~\eqref{eq:local}, \eqref{eq:localcone}\\
$\beta_T, \beta_D$ & Cost per km traveled (truck; drone) & Eq.~\eqref{eq:rates} & $G_T(a)$ & Residual truck cost per original parcel & Eq.~\eqref{eq:ground}\\
\addlinespace[6pt]
\multicolumn{6}{@{}l}{\emph{Drone delivery, replenishment, and infrastructure}}\\
$b_{D,\rho}(a)$ & Distance-dependent drone cost per original parcel & Eq.~\eqref{eq:flightcost} & $m$ & Hubs supplied by one full replenishment load & Sec.~\ref{sec:replenishment}\\
$d_0$ & Fixed cost per flown parcel & Eq.~\eqref{eq:fixed} & $\mathcal R_\rho(\phi)$ & Inter-hub replenishment cost per original parcel & Eq.~\eqref{eq:replenishment}\\
$H_\rho$ & Hub site cost per original parcel ($c_H\rho/\delta$) & Eq.~\eqref{eq:fixed} & $J_\rho, l_\rho$ & Inter-hub cost intercept; marginal saving & Eq.~\eqref{eq:replenishment}\\
\addlinespace[6pt]
\multicolumn{6}{@{}l}{\emph{Coverage rules (Section~\ref{sec:rules})}}\\
$S_j, c_j$ & Cumulative clearable share; local-driving saving coeff. & Eq.~\eqref{eq:localcone} & $V_j, \psi_j$ & Truck work; local km saved per removed stop & Eq.~\eqref{eq:stopvalue}\\
$B_M$ & Truck saving per flown parcel, visit kept & Eq.~\eqref{eq:mixedsaving} & $B_j$ & Truck saving per flown parcel of class $j$ & Eqs.~\eqref{eq:mixedsaving}, \eqref{eq:fullysaving}\\
$D_\rho, K_\rho$ & Drone cost per sortie; per km of distance & Eq.~\eqref{eq:marginaldrone} & $\ell_0, \ell(n)$ & Base radius; radius for $n$ parcels & Eq.~\eqref{eq:ruleplain}\\
$\theta, \iota$ & Subgradient weights ($\theta=1$ if load sets tours, $0$ if hours; $\iota=1$ if inter-hub restocking remains) & Sec.~\ref{sec:thresholds} & $\nu, \bar\ell_\rho$ & Price of fleet capacity; coverage bound $\min\{L_\rho,\ell_R\}$ & Eq.~\eqref{eq:marginaldrone}\\
\addlinespace[6pt]
\multicolumn{6}{@{}l}{\emph{Drone entry (Section~\ref{sec:entry})}}\\
$\theta^0, B_j^0$ & $\theta$ and $B_j$ at truck-only values & Sec.~\ref{sec:entry} & $\Pi(\ell), \Pi^\circ$ & One hub's daily saving before site cost and restocking; upper bound & Eqs.~\eqref{eq:hub_gain_upper_bound}, \eqref{eq:hubgain}\\
$K_0$ & Direct flight cost per km from hub ($2\tau_D\beta_D$) & Sec.~\ref{sec:entry} & $\ell_j^\circ, \ell_e$ & Economic radius of class $j$; entry radius & Prop.~\ref{prop:entryradius}, Eq.~\eqref{eq:entryradius}\\
\bottomrule
\end{tabular}
\end{table}

\subsection{Model formulation}\label{sec:problem}

Let $\mathcal N$ denote the set of candidate positive hub counts, with $\rho=N/A$ for each $N\in\mathcal N$. For a given hub density, the radii $\ell_j$ and coverages $a_j$ are related by Eq.~\eqref{eq:coverage}. We formulate the design problem in terms of $(\rho,a)$.

All costs are in USD per \emph{original parcel}: the day's total cost divided by the number of parcels in the district before any is moved to drones.
This denominator, the total number of parcels, does not depend on the plan, so minimizing cost per original parcel is the same as minimizing total daily cost, and costs that
arise per flight, per load, or per hub can be added on a common scale.
A cost incurred per flown parcel is converted by multiplying by the share of parcels flown $\phi$ (Eq.~\eqref{eq:remaining}); a cost per parcel left on trucks, by the share $1-\phi$.
Other denominators change with the plan and mislead: dividing by the parcels that remain on trucks would make truck cost per parcel rise as drones take parcels away, even when total cost falls, and dividing by the parcels flown would make a plan that flies more parcels look cheaper per flight even when it costs more in total.
Aggregate operating quantities are normalized by the same denominator.

\subsubsection{Objective and constraints} 

Total cost of the truck--drone delivery system has four parts: i)~the cost of the trucks for the parcels they still deliver, ii)~the cost of drone flights, iii)~the cost of restocking the drone hubs, and iv)~the cost of the hub sites.
Let $G_T(a)$ denote the truck cost.
$d_0\phi(a)$ is the fixed cost of flown parcels; $b_{D,\rho}(a)$ is the distance-dependent drone flight cost.
Let $\mathcal R_\rho(\phi(a))$ denote the cost of restocking drives between hubs, and $H_\rho$ the hub site cost, all per original parcel. 
The total cost per original parcel is
\begin{equation}
 G_\rho(a)=G_T(a)+ d_0\phi(a) + b_{D,\rho}(a) + \mathcal R_\rho(\phi(a)) + H_\rho.
 \label{eq:objective}
\end{equation}
The individual cost components are detailed in Section~\ref{sec:costs}.
The fixed sortie cost $d_0$ is multiplied by $\phi(a)$ because it is incurred per flown parcel. All other terms are already expressed per original parcel.

Drone service coverage is subject to two operational
constraints: the flight range of individual drones
and the aggregate fleet workload at each hub. A flight cannot exceed the drone's range, so no
radius may exceed the \emph{flight limit} $\ell_R=R/(2\tau_D)$, the farthest address a drone
can reach and return from. Together with the cell boundary, this gives
\begin{equation}
 0\le a_j\le\bar a_\rho
 =\min\left\{1,\pi\rho\left(\frac{R}{2\tau_D}\right)^2\right\},
 \quad j\in\mathcal J,\ k_j>0.
 \label{eq:range}
\end{equation}
For classes with $k_j=0$, we set $a_j=0$.

Each sortie flies from the hub to one address and back. For
addresses spread uniformly within radius $\ell$, the mean distance from the hub
is $2\ell/3$, so a sortie flies $4\tau_D\ell/3$ on average. Each class $j$ with eligible parcels
contributes $e_ja_j$ flown parcels per original parcel, served within radius
$\ell_j= \sqrt{a_j} L_{\rho}$, so the flight distance per original parcel is $\bar L_\rho Z(a)$ and the flight time is given by $t_{D,\rho}(a)$:

\begin{equation}
\begin{aligned}
 \bar L_\rho&=\frac{4\tau_D}{3\sqrt{\pi\rho}}=\frac{4\tau_D}{3}L_\rho,&
 Z(a)&=\sum_je_ja_j^{3/2},&
 t_{D,\rho}(a)&=\frac{\bar L_\rho Z(a)}{v_D}.
\end{aligned}\label{eq:flight}
\end{equation}

Here $\bar L_\rho$ is the distance of an average sortie when the radius reaches the
cell edge, so $\bar L_\rho Z$ is the distance flown per original parcel, converted to time at speed $v_D$ in $t_{D,\rho}$. The sum
$Z$ is shorthand for the part that
depends on coverage; it has no units. Its exponent $3/2$ reflects that widening
a radius increases both the number of parcels flown and their mean distance.

The fleet of at most $P$ drones per hub also has a limited number of usable working hours.
The workload per original parcel is 
\begin{equation}
 w_\rho(a)=s_D\phi(a)+t_{D,\rho}(a).
 \label{eq:workload}
\end{equation}
The fleet-workload constraint is
\begin{equation}
 w_\rho(a)\le W_\rho=\frac{\rho\eta PH_D\alpha}{\delta}.
 \label{eq:site}
\end{equation}
The right-hand side of Eq.~\eqref{eq:site} is the usable
time of the maximum fleet, divided by the daily demand per hub, $\delta/\rho$.
Equivalently, multiplying both sides by $\delta/\rho$ compares the total daily
drone workload at a representative hub with $PH_D\alpha\eta$.

\subsubsection{The design problem}
The planning problem proceeds in two stages. First, for each candidate number of hubs
$N\in\mathcal N$, we choose the radii that minimize total cost at $\rho=N/A$ subject to the constraints
\eqref{eq:range} and~\eqref{eq:site}; we call this the \emph{active-network
problem}. Let $\mathcal A_\rho$ denote the set of coverage vectors satisfying these limits, with $a_j=0$ for $k_j=0$. The minimum cost at a given density is
\begin{equation}
 G_\rho^*=\min_{a\in\mathcal A_\rho}G_\rho(a).
 \label{eq:fixed_density_problem}
\end{equation}
Second, compare the best of these networks with truck-only delivery,
which costs $G_0\coloneqq G_T(0)$ and has no hub or restocking costs, and choose the cheaper:
\begin{equation}
 \min\left\{G_0,\min_{N\in\mathcal N}G_{N/A}^*\right\}.
 \label{eq:system_design}
\end{equation}
Building hubs and flying nothing is never better than truck-only delivery. Drone services are introduced only if the optimized hybrid cost is strictly lower than $G_0$.

\subsection{System cost functions}\label{sec:costs}

In this section, we detail the cost components of Eq.~\eqref{eq:objective}.
Let $w_T$ and $w_D$ be hourly labor costs of truck driver and drone operator respectively, $c_T^{\rm cap}$ and $c_D^{\rm cap}$
hourly equipment costs, $p_e$ the electricity price, and $e_T,e_D$ energy per
kilometer. The composite rates are given as
\begin{equation}
\begin{aligned}
 \gamma_T&=w_T+c_T^{\rm cap},&
 \beta_T&=\gamma_T/v_T+p_e e_T,\\
 \gamma_D&=(w_D/\mu+c_D^{\rm cap})/\alpha,&
 \beta_D&=\gamma_D/v_D+p_e e_D,
\end{aligned}\label{eq:rates}
\end{equation}
where $\gamma$ is the cost of one hour of a vehicle's working time (labor and
equipment), and $\beta$ the cost of one kilometer traveled (the working time it
takes plus energy). For a drone, labor is the operator's wage shared among the
$\mu$ drones they supervise, and dividing by $\alpha$ charges the hours in which
an aircraft is unavailable to its available working hours. Drone equipment covers aircraft, batteries, and dedicated servicing equipment; the hub cost covers the site and shared infrastructure. Any dedicated hub-handling labor
beyond the supervisory share must be added to the per-sortie cost or hub fixed costs. We assume $\beta_D>0$.

\subsubsection{Residual truck delivery cost}\label{sec:remaining}

A truck's cost has three parts: time at the doorstep, local driving from stop to
stop inside the district, and driving to and from the depot. Drone deliveries can reduce all
three, but in different ways. Every parcel moved to a drone saves its handling
time, but a stop, and the driving to reach it, disappears only when all of an
address's parcels fly.

\emph{Local driving.} Before drones, truck stops have density $\delta/\sigma$
per km$^2$. By the Beardwood--Halton--Hammersley approximation for tours through
many points \citep{beardwood1959shortest,daganzo1984distance}, the length of a
tour per unit area is $\chi\tau$ times the square root of the stop density,
where $\chi$ is a tour constant. The square root is the key property: removing
a quarter of the stops shortens the route by less than a quarter, because the
remaining stops are farther apart. Dividing the length per unit area by the
$\delta$ parcels per unit area, local driving before drones is $\bar\lambda$ per
parcel, or $\bar d$ per stop:
\begin{equation}
 \bar\lambda=\frac{\chi\tau}{\sqrt{\sigma\delta}},\qquad
 \bar d=\bar\lambda\sigma=\chi\tau\sqrt{\frac{\sigma}{\delta}}.
 \label{eq:localbase}
\end{equation}
The two factors play different roles. The model knows only how many stops there are per
km$^2$, not where they are, so it uses the \emph{stop spacing} $\sqrt{\sigma/\delta}$, the side of
the square each stop has to itself on average, as a measure of the distance between stops. The tour constant $\chi$ turns this
into the straight-line length a tour drives per stop, which depends on how the stops cluster and
in what order they are visited; for the shortest tour through many uniformly random points it is
about 0.71 \citep{beardwood1959shortest}. The circuity $\tau$ then turns straight-line into road
distance; unlike $\chi$, it also applies to single trips, such as the run from the depot. For
example, at 20 stops per km$^2$, $\sqrt{\sigma/\delta}$ is 0.22~km, and with $\chi=0.72$ and
$\tau=1.4$ a truck drives 0.23~km of road per stop. Supplementary Section~\ref{sec:calibration} fits $\chi$ to
observed driving on real routes.

After drones are introduced, stop density is no longer uniform: near a hub,
drones clear the stops of several classes, and near the edge of the cell they
clear fewer or none. We therefore apply the square-root law ring by ring and
average over the cell. To measure position in a cell, use
$u=(\text{distance from the hub}/L_\rho)^2$, the share of the cell's area that
is closer to the hub ($u=0$ at the hub, $u=1$ at the edge). The coverage
$a_j=(\ell_j/L_\rho)^2$ is measured on the same scale, so a clearable class $j$ is cleared
where $u\le a_j$, that is, within its radius. At position $u$ the remaining
stop density is therefore reduced by the shares $f_j$ of all clearable
classes with $a_j\ge u$, and local driving there falls to the square root of
the remaining share. If drones remove half the stops in a ring, the truck's
driving there falls to $\sqrt{0.5}\approx0.71$ of its former length, not to
one half, because the remaining stops are farther apart. Equal intervals of
$u$ contain equal numbers of addresses, so a plain average over $u$ gives each
ring its proper weight, and local driving per original parcel is $\bar\lambda p(a)$
with
\begin{equation}
 p(a)=\int_0^1\sqrt{1-\sum_{j\in\mathcal C:\,a_j\ge u}f_j}\;du.
 \label{eq:local}
\end{equation}
Thus $p$ is the share of local driving that remains: before drones, local
driving is $\bar\lambda$ km per parcel; with drones it is $\bar\lambda p$.
Only removed stops lower $p$: flying one parcel from an address that still receives
a truck visit leaves $p$ unchanged.

The approximation ignores route connections between areas of different density and boundary effects.
We assess its accuracy using truck tours constructed for synthetic districts and replays of Amazon delivery routes in Section~\ref{sec:experiments}.

\emph{Doorstep work and tours.} Truck time per original parcel adds the time for stops and the time for parcels:
\begin{equation}
 h(a)=\frac{s_Tq(a)}{\sigma}+s_p\bigl(1-\phi(a)\bigr).
 \label{eq:handling}
\end{equation}
For the stop term, each truck stop takes a fixed time $s_T$ (parking, walking to
the door). Each address is one truck stop, so with $\sigma$ parcels per address
there are $1/\sigma$ stops per parcel, of which a share $q$ remains. For the
parcel term, each parcel still on a truck adds handling time $s_p$, and a share
$1-\phi$ of the parcels remains. Both terms are divided by the original parcels,
including those that later fly, so that cases can be compared: $h$ times the original parcel count is always the district's total doorstep time.

Each tour drives a round-trip stem $L_S=2\tau r$ to reach the district and return, and has $\tilde H=H-L_S/v_T>0$ hours left for work inside it.
Each tour carries at most
$C$ parcels and works at most $\tilde H$ hours in the district, so the number of tours
per original parcel is the larger of $(1-\phi)/C$ (the load limit) and
$(h+\bar\lambda p/v_T)/\tilde H$ (the time limit).
The truck cost per original parcel is
\begin{equation}
 G_T(a)=\gamma_T h(a)+\beta_T\bar\lambda p(a)+
 L_S\beta_T\max\left\{\frac{1-\phi(a)}{C},
       \frac{h(a)+\bar\lambda p(a)/v_T}{\tilde H}\right\}.
 \label{eq:ground}
\end{equation}
The three terms price doorstep work, local driving, and the drive to and from
the depot (the \emph{stem}). Hub density enters the truck cost only through the
coverages $a_j=\pi\rho\ell_j^2$: for given coverages, the trucks' work does not explicitly depend on hub density $\rho$.
Tour counts are continuous in this approximation; actual routes use whole tours.

\subsubsection{Drone delivery cost}\label{sec:drone}

The flight distance per original parcel is $\bar L_\rho Z(a)$ in Eq.~\eqref{eq:flight}. Priced at $\beta_D$ per km, the distance-dependent flight cost per original parcel is
\begin{equation}
 b_{D,\rho}(a)=\beta_D\bar L_\rho Z(a).
 \label{eq:flightcost}
\end{equation}
Each sortie also incurs fixed time and energy costs $\gamma_Ds_D+p_eE_0$, which are combined with each flown parcel's share of the restocking stem into the fixed cost per flown parcel $d_0$ in Eq.~\eqref{eq:fixed}.

\subsubsection{Hub replenishment and infrastructure costs}\label{sec:replenishment}

Every drone parcel must first reach its hub. Ground
vehicles carrying up to $C_R$ parcels restock the hubs from the depot. Their
cost has two parts. The drive between the depot and the district, the stem,
costs $L_S\beta_T/C_R$ per flown parcel, $L_S\beta_T\phi/C_R$ per original parcel;
it is included in the fixed cost per flown parcel $d_0$. The second part is the
drive from hub to hub inside the district, whose cost per original parcel we
denote $\mathcal R_\rho(\phi)$. For $\phi>0$, each hub needs $\phi\delta/\rho$ drone parcels
a day, so one full load supplies $m=C_R\rho/(\phi\delta)$ hubs. When $m>1$, the
vehicle drives from hub to hub, about $\tau/\sqrt\rho$ of road per hub after
the first by the Beardwood--Halton--Hammersley approximation, so each load drives $(m-1)\tau/\sqrt\rho$ between hubs;
when $m\le1$, there is no hub-to-hub driving under the full-load approximation. Multiplying by
the $\phi/C_R$ loads per original parcel and by $\beta_T$ gives
\begin{equation}
 \mathcal R_\rho(\phi)=\max\{J_\rho-l_\rho\phi,0\},\qquad
 J_\rho=\frac{\tau\beta_T\sqrt{\rho}}{\delta},\quad
 l_\rho=\frac{\tau\beta_T}{C_R\sqrt{\rho}}.
 \label{eq:replenishment}
\end{equation}
To see this, count links: each load reaches its first hub by the stem, so the number of hub-to-hub links per day equals the number of hubs minus the number of loads. Per original parcel there are $\rho/\delta$ hubs and $\phi/C_R$ loads, and each link costs $\tau\beta_T/\sqrt{\rho}$, giving $\mathcal R_\rho=(\rho/\delta-\phi/C_R)\tau\beta_T/\sqrt{\rho}=J_\rho-l_\rho\phi$.
Here $J_\rho$ is the cost if every hub were reached by a link, and $l_\rho\phi$
is the saving from the one link each load skips. Loads are treated as divisible and full, and
priced at the delivery truck's rate $\beta_T$: the stem is charged per flown parcel as if every
trip carried $C_R$ parcels. When a trip carries less, as when the whole district needs less than
one load a day, the stem is under-charged; this is an approximation of real restocking tours. The hub-to-hub cost therefore
falls as more parcels fly, because more loads then start at a hub directly.
Unless the depot is very close, total restocking cost still rises
with $\phi$, because every additional load also drives the stem.

This is a planning approximation rather than an optimal replenishment route.
At $\phi=0$ the formula still gives $J_\rho$, although no hub then needs
restocking. The truck-only option, whose cost $G_0$ has no replenishment term, is evaluated separately. We use the continuous extension at $\phi=0$ in the active-network problem. For small $\phi>0$, the charge approaches $J_\rho$ under the full-load approximation, which assumes that all hubs are replenished. While loads visit several hubs, each extra flown parcel has two opposite effects on replenishment cost: it adds its share of a load's depot round trip at rate $L_S\beta_T/C_R=2\tau r\beta_T/C_R$ (part of the fixed cost per flown parcel $d_0$, (see Eq.~\eqref{eq:fixed})),
and saves its share of the link that the load skips at rate $l_\rho=\tau\beta_T/(C_R\sqrt\rho)$.
The net change, $\tau\beta_T(2r-1/\sqrt\rho)/C_R$, is nonnegative when the depot round trip is at least one hub spacing, $2r\ge1/\sqrt\rho$.
Flying more parcels then never lowers replenishment cost. Otherwise the approximation, which assumes full
loads, would credit extra flights with a saving that the operator could obtain by sending more, partly filled restocking trips.
The condition holds in all numerical settings below. Shorter depot distances require a different estimate and we omit this case for simplicity.
In the experiments we route replenishment explicitly.

Two costs do not depend on how far drones fly. The
first is the fixed cost per flown parcel, $d_0$, and the second the hubs' site cost
per original parcel, $H_\rho$:
\begin{equation}
 d_0=\gamma_Ds_D+p_eE_0+L_S\beta_T/C_R,\qquad
 H_\rho=c_H\rho/\delta.
 \label{eq:fixed}
\end{equation}
The fixed cost $d_0$ has three components. The first,
$\gamma_Ds_D$, is the drone's fixed time per sortie, $s_D$, at the drone's cost
per working hour $\gamma_D$ (Eq.~\eqref{eq:rates}), which covers the operator's
wage shared over $\mu$ drones and the aircraft and batteries. The second,
$p_eE_0$, is the energy $E_0$ for climbing and descending, at electricity price
$p_e$. The third, $L_S\beta_T/C_R$, is the parcel's share of the restocking
stem: each load of $C_R$ parcels drives the stem $L_S=2\tau r$ once, at the
truck's cost per km $\beta_T$. In $H_\rho$, each hub costs $c_H$ a day, and
$\rho/\delta$ is the number of hubs per daily parcel. The cost $d_0$
is a cost per flown parcel, not per hub.
The hub cost $H_\rho$ does not depend on the
number of flights, so it affects whether and how densely hubs are built, but
not the radii at a given hub density.

\subsection{Properties of the model}\label{sec:model_properties}

Serving each class within a radius of its hub is not merely a convenient
restriction. Among all spatial assignments that serve given fractions of each
class within a cell, disks centered on the hub minimize flight distance and
workload, because they serve the nearest addresses of every class. Centered
disks of different classes are nested, so the areas they clear overlap as much
as possible; by the concavity of the square root in the local-driving law
(Eq.~\eqref{eq:local} in Section~\ref{sec:remaining}), this also minimizes the
trucks' local driving. On real maps a disk need not be optimal: the truck work that removing an
address saves varies from street to street, so an address that costs the truck a long detour may
be worth flying beyond the radius, and one on a street the truck drives anyway may not be worth
flying inside it. Our continuous approximation model does not capture these details.

The local-driving integral in Eq.~\eqref{eq:local} becomes simple once the order of the radii is fixed. In particular, suppose that clearable addresses with fewer parcels have radii at least as large:
with the clearable classes ordered by parcel count, $n_{j_1}<n_{j_2}<\cdots$,
we have $a_{j_1}\ge a_{j_2}\ge\cdots$. Then $p$ is affine in the coverages $a$:
\begin{equation}
 p(a)=1-\sum_{j\in\mathcal C}c_ja_j,\qquad
 c_j=\sqrt{1-S_j}-\sqrt{1-S_j-f_j},\qquad
 S_j=\sum_{i\in\mathcal C:\,n_i<n_j}f_i.
 \label{eq:localcone}
\end{equation}
Here $S_j$ is the share of addresses in clearable classes with fewer parcels
than class $j$ (fewer than $n_j$); under the assumed ordering, these classes are
already cleared wherever class $j$ is. The coefficient $c_j$ is the marginal share of baseline local driving saved per unit increase in $a_j$ within this ordering. Clearing a class
saves more driving the more stops are already gone ($c_j$ grows with $S_j$),
because each remaining stop is then farther from its neighbours.

Local driving couples the address classes: how much driving clearing a class saves depends on
which other classes are cleared in the same area. The coupling preserves convexity, however.
Since $p$ is convex, the other terms of Eq.~\eqref{eq:objective} are convex in $a$ at a given hub density,
and the limits \eqref{eq:range} and \eqref{eq:site} define a convex set,
the active-network problem is convex for every given hub count.
Section~\ref{sec:rules} establishes that optimal service radii follow parcel-count order, in which case $p(a)$ reduces to the affine form in Eq.~\eqref{eq:localcone}, yielding closed-form optimal radii and characterizing the resulting drone network.

\section{Drone coverage, hub density, and entry rules}\label{sec:rules}

For a given hub density, Section~\ref{sec:thresholds} derives the inverse rule for the optimal service radius of each address class and introduces the simpler two-radius rule. Section~\ref{sec:entry} determines how many hubs to open and when adding drones reduces total delivery cost. Section~\ref{sec:procedure} shows how to use these rules to plan drone service network and assign deliveries each day.

\subsection{Optimal drone service radii}\label{sec:ordering}\label{sec:thresholds}

We first establish how the optimal radii are ordered across address classes. Proposition~\ref{prop:ordering} shows that radii fall with the parcels needed to clear an address.

\begin{proposition}[Ordering by parcel count]\label{prop:ordering}
For a fixed positive hub density, suppose $e_j>0$ for every class with eligible
parcels ($k_j>0$), and all classes face the same drone costs and physical
limits. Every optimal coverage satisfies:
\begin{enumerate}
\item[(a)] if $i,j\in\mathcal C$ and $n_i<n_j$, then $\ell_i^*\ge\ell_j^*$;
\item[(b)] if $j\in\mathcal C$ and $o\in\mathcal O$ with $k_o>0$, then $\ell_j^*\ge\ell_o^*$.
\end{enumerate}
\end{proposition}

\begin{figure}[tbp]
\centering
\includegraphics[width=0.90\textwidth]{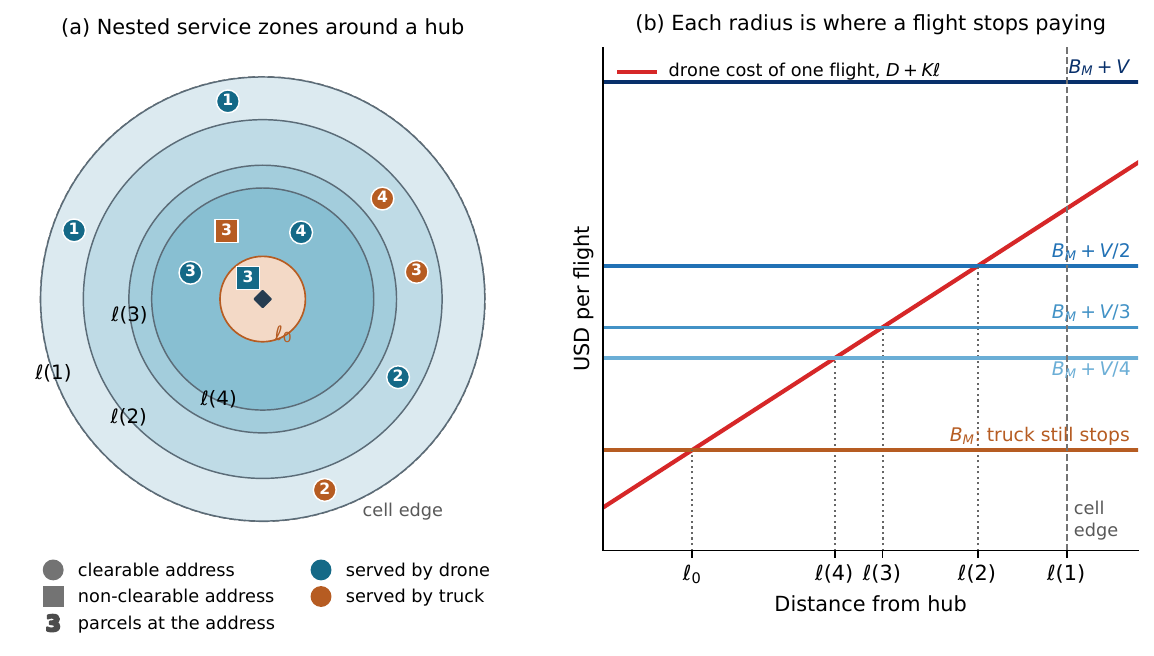}
\caption{Schematic illustration of the inverse parcel-count rule. (a) Around a hub, a clearable address (circle) with $n$ parcels is served by drone within radius $\ell(n)$, whereas a non-clearable address (square) has only its eligible parcels flown within the base radius $\ell_0$. (b) Each radius is where the per-flight drone cost $D+K\ell$ equals the truck saving per flight---$B_M$ when the truck still stops, and $B_M+V/n$ when $n$ flights eliminate the stop---capped at the cell edge.}
\label{fig:strategy}
\end{figure}

The proof is given in Appendix~\ref{app:proof:ordering}. The optimal service consists of nested zones (Figure~\ref{fig:strategy}a).
Near a hub, drones serve the eligible parcels of all classes that are worth serving. Farther out, they serve only addresses that they can clear with few flights. Beyond the outermost radius, trucks deliver every parcel.
Every clearable address class has a service radius at least as large as that of any mixed address class. Among clearable classes, the service radius does not increase with parcel count.
Any radius can be zero or reach the cell edge, so some zones need not exist.
At a fixed hub density this outer zone can be large, but when the hub density is also optimized, we will show that outermost radius reaches the cell edge (Proposition~\ref{prop:fullcoverage}). 

\paragraph{The inverse parcel-count rule.}
The rule compares what one more drone flight costs with the truck work it
saves. A flight to an address at distance $\ell$ from its hub costs a fixed
amount $D$ per sortie plus $K$ per kilometer of distance, $D+K\ell$. If the truck
must still stop at the address, because some of its parcels cannot fly, the
flight saves only the truck's work for that parcel, $B_M$. If drones can carry
all $n$ parcels, the truck's stop disappears as well, saving an additional $V$;
since $n$ flights are needed to earn it, each flight earns a share $V/n$.
Flying pays while its cost does not exceed its saving, which gives a base radius for non-clearable addresses and a longer one for clearable addresses (Figure~\ref{fig:strategy}b):
\begin{equation}
 \ell_0=\frac{B_M-D}{K},\qquad
 \ell(n)=\ell_0+\frac{V}{nK}.
 \label{eq:ruleplain}
\end{equation}
The base radius has the form of the classical market-area radius, a margin
divided by a cost per kilometer \citep{launhardt1885,losch1954economics}; the
extension for clearable addresses is specific to drone service. The rest of this
subsection derives $B_M$, $V$, $D$, and $K$ from the cost model and proves
that Eq.~\eqref{eq:ruleplain}, capped by the cell size and the
range, gives the optimal coverage. Whether the hub's fixed cost is recovered is
a separate question (Section~\ref{sec:entry}).

Work taken off a truck can save money in two ways. The \emph{direct saving} is
that the driver and van no longer work that hour or drive that kilometer. The
\emph{stem saving} comes on top if the trucks also need fewer tours: each tour
removed saves a trip to and from the depot, $L_S\beta_T$. Which savings remove
tours depends on which limit in Eq.~\eqref{eq:ground} sets their number, because
only the larger of the two counts. Let $\theta=1$ when the load limit $(1-\phi)/C$ is
strictly larger (trucks fill up before the shift ends), $\theta=0$ when the
time limit is strictly larger (shifts end before trucks fill up), and
$\theta\in[0,1]$ at a tie, where it weights the load-branch derivative and
$1-\theta$ weights the time-branch derivative to form a subgradient of the maximum.

When truck load sets the tours, each parcel removed from trucks saves $1/C$ of a tour.
Time and distance saved remove no tours. When time sets the tours,
each hour of district work saved removes $1/\tilde H$ of a tour, and a parcel removed
counts only through the time it takes. Using $\theta$ as a switch, the maximum
in Eq.~\eqref{eq:ground} equals $\theta(1-\phi)/C+(1-\theta)(h+\bar\lambda p/v_T)/\tilde H$.
Substituting this and collecting the terms in $h$, $p$, and $1-\phi$ gives
\[
 G_T(a)=\hat\gamma_Th(a)+\hat\beta_T\bar\lambda p(a)+\theta\frac{L_S\beta_T}{C}\bigl(1-\phi(a)\bigr),
\]
where
\begin{equation}
 \hat\gamma_T=\gamma_T+(1-\theta)\frac{L_S\beta_T}{\tilde H},\qquad
 \hat\beta_T=\beta_T+(1-\theta)\frac{L_S\beta_T}{\tilde H v_T}.
 \label{eq:effectiverates}
\end{equation}
Thus $G_T$ prices the remaining truck hours, local kilometers, and parcels at their full
values. Here $\hat\gamma_T$ is the full value of saving one hour of truck work
inside the district, and $\hat\beta_T$ the full value of saving one kilometer of
local driving. 
When time sets the tours, $\hat\gamma_T$ and $\hat\beta_T$ show that local hour and the kilometer savings have value reaching outside.
An hour saved locally is worth $L_S\beta_T/\tilde H$ on the stem, and a kilometer saved locally, which frees $1/v_T$ hours, is worth $L_S\beta_T/(\tilde H v_T)$ on the stem. When load sets the tours, local time and distance saved are still worth $\gamma_T$ and $\beta_T$ but have no stem saving, so $\hat\gamma_T=\gamma_T$ and $\hat\beta_T=\beta_T$; the stem saving comes instead from transporting less parcels, through the last term of $G_T$. The last term, $\theta L_S\beta_T/C$, is the value of the load space freed by taking one parcel off the trucks, shared among the $C$ parcels it carries (the handling time saving is counted separately, in $h$).
Either way it is counted once, because only one limit sets the tours. 

Consider first a flight to an address that the truck still visits. The truck stops there anyway, so its route does not change and the flight saves no driving. 
It saves only the parcel's handling time, at the full value $\hat\gamma_T$, and, when load sets the tours, the parcel's load space, the last
term of $G_T$:
\begin{equation}
 B_M=\hat\gamma_Ts_p+\theta\frac{L_S\beta_T}{C}.
 \label{eq:mixedsaving}
\end{equation}

This saving is the same for every class, because every flown parcel relieves the truck of one parcel. 
Clearing an address additionally removes its stop.
Define the truck work saved per removed stop of class $j\in\mathcal C$ as

\begin{equation}
 V_j=\hat\gamma_Ts_T+\hat\beta_T\psi_j,\qquad
 \psi_j=\frac{\bar d\,c_j}{f_j}
 =\bar d\,\frac{\sqrt{1-S_j}-\sqrt{1-S_j-f_j}}{f_j}.
 \label{eq:stopvalue}
\end{equation}

The stop value has two parts: the doorstep time of the stop, priced at $\hat\gamma_T$, and the local driving that disappears with it, $\psi_j$~km per
stop, priced at $\hat\beta_T$. 
The per-parcel saving $B_M$ already accounts for the reduction in truck load. Eliminating the stop adds the saving $V_j$ from avoided stop time and local driving.
Because the square root is concave, $\psi_j\ge\bar d/2$, half the mean local distance per stop, and $\psi_j$ increases with $S_j$: removing a stop saves more
driving where stops have already become sparse. Hence $\psi_j$ rises with $n_j$.
A stop saves more because it is removed later, when the remaining stops are farther apart. 
Since removing the stop requires $n_j$ flights, the truck saving per transferred parcel is

\begin{equation}
 B_j=B_M+\frac{V_j}{n_j},\qquad j\in\mathcal C.
 \label{eq:fullysaving}
\end{equation}

On the drone side, a flown parcel also changes the hub-to-hub restocking cost,
$\mathcal R_\rho=\max\{J_\rho-l_\rho\phi,0\}$ of Eq.~\eqref{eq:replenishment}. As
with the tour limits, only one branch applies. Let $\iota=1$ when
$J_\rho-l_\rho\phi>0$, that is, when there are fewer loads than hubs, so loads
still drive between hubs and each flown parcel saves $l_\rho$. Let $\iota=0$ when
it is negative, when every hub takes whole loads and there is no hub-to-hub
driving left to save, and $\iota\in[0,1]$ at equality. Let $\nu\ge0$ be the shadow price of
one drone-hour of fleet capacity in Eq.~\eqref{eq:site}; it is zero when
capacity is slack. We call the limit that applies a \emph{regime}: tours are
limited by load or by hours ($\theta$), and hub-to-hub driving remains or does
not ($\iota$). The \emph{subgradient weights} $\theta,\iota\in[0,1]$
identify the active branches of the truck-tour and replenishment-cost terms,
respectively, and allow combinations of their derivatives when branches are
equal. The \emph{Lagrange multiplier} $\nu\ge0$ represents the marginal value
of additional drone-fleet capacity.

Every radius comes from one comparison: what one more flight costs against what
it saves, $B_M$ or $B_j$. Consider one more flight to distance $\ell$, the edge
of the radius. The parts of its cost that do
not depend on distance add up to $D_\rho$, and those per kilometer of radius add
up to $K_\rho$:
\begin{equation}
 D_\rho=d_0-\iota l_\rho+\nu s_D,\qquad
 K_\rho=2\tau_D(\beta_D+\nu/v_D),\qquad
 \bar\ell_\rho=\min\{L_\rho,\ell_R\}.
 \label{eq:marginaldrone}
\end{equation}
One more flight therefore costs $D_\rho+K_\rho\ell$, including the opportunity
cost of scarce fleet capacity. It flies the round trip $2\tau_D\ell$ to the edge of
the radius, not the average $4\tau_D\ell/3$ in Eq.~\eqref{eq:flight}, because
widening a radius adds flights at its edge. $\bar\ell_\rho$ is the largest
possible radius, the cell radius or the farthest distance the range allows.

In Eq.~\eqref{eq:ruleplain}, by $D=D_\rho$, $K=K_\rho$, and $V=V_j$, we can solve for the optimal radii of each address class. The proposition~\ref{prop:cutoffs} states the rule precisely. Each service radius lies
between zero and the smaller of the cell radius and the flight limit.
The proposition also covers cases in which several address classes share the same service radius, which we call \emph{pooling}.

\emph{Pooling.} Proposition~\ref{prop:ordering} requires that a clearable class
with more parcels never receive a larger radius than one with fewer. The
per-class radius of Eq.~\eqref{eq:cutoffs} below usually respects this, because
$V_j/n_j$ falls with $n_j$. But $V_j$ rises with $\psi_j$, the local driving
saved per removed stop of class~$j$ (Eq.~\eqref{eq:stopvalue}), and $\psi_j$ rises
with $n_j$, so where driving dominates Eq.~\eqref{eq:fullysaving}
can give a class with more parcels the larger radius. The optimum then gives
the conflicting classes one shared radius; we call them \emph{pooled}. Which
classes pool is found by merging: compute each class's radius on its own,
in parcel-count order; wherever a class (or a group already merged) has a
larger radius than the group just before it, merge the two into one group with
a shared radius, and repeat until no such violation remains. The shared radius
of a group is the per-class formula with $V_j/n_j$ replaced by its mean over
the group, weighted by $e_j$ (Eq.~\eqref{eq:pooled} below), because widening
the shared radius adds flights of each class in proportion to its parcel share $e_j$.

\begin{proposition}[Inverse parcel-count rule]\label{prop:cutoffs}
Consider the optimum for a fixed active network, and evaluate $\theta$,
$\iota$, and $\nu$ there. (At a tie between two regimes, $\theta$ or $\iota$
takes a suitable value in $[0,1]$; $\nu$ is zero unless fleet capacity binds.) Then the following hold:
\begin{enumerate}\renewcommand{\theenumi}{\alph{enumi}}\renewcommand{\labelenumi}{(\theenumi)}
\item Every non-clearable class $o\in\mathcal O$ with eligible parcels ($k_o>0$) has the
base radius, $\ell_o^*=\ell_0^*$, where
\begin{equation}
 \ell_0^*=\min\left\{\bar\ell_\rho,\max\left\{0,\frac{B_M-D_\rho}{K_\rho}\right\}\right\}.
 \label{eq:baseradius}
\end{equation}
\item Each clearable class $j\in\mathcal C$ falls in exactly one of two cases.
\begin{enumerate}\renewcommand{\theenumii}{\roman{enumii}}\renewcommand{\labelenumii}{(\theenumii)}
\item \emph{Unpooled:}
\begin{equation}
 \ell_j^*=\min\left\{\bar\ell_\rho,\max\left\{0,
 \frac{B_M-D_\rho}{K_\rho}+\frac{V_j}{n_jK_\rho}\right\}\right\},
 \label{eq:cutoffs}
\end{equation}
and, if $\ell_j^*$ and $\ell_0^*$ are both interior,
\begin{equation}
 \ell_j^*-\ell_0^*=\frac{V_j}{n_jK_\rho}.
 \label{eq:radiusgap}
\end{equation}
\item \emph{Pooled:} Class $j$ shares its radius with its neighbors in the parcel-count order; the classes that share it form a group
$\Gamma$ of consecutive classes. If the shared radius is interior, it is
\begin{equation}
 \ell_\Gamma^*=\frac{B_M-D_\rho}{K_\rho}+\frac{\bar V_\Gamma}{K_\rho},\qquad
 \bar V_\Gamma=\frac{\sum_{j\in\Gamma}e_jV_j/n_j}{\sum_{j\in\Gamma}e_j}.
 \label{eq:pooled}
\end{equation}
\end{enumerate}
\end{enumerate}
For a group with one class, $\bar V_\Gamma=V_j/n_j$, so Eq.~\eqref{eq:pooled}
reduces to the unpooled case of Eq.~\eqref{eq:cutoffs}.
\end{proposition}

For an unpooled clearable class with interior class and base radii,
Proposition~\ref{prop:cutoffs} gives the extra reach above the base radius as $V_j/(n_jK_\rho)$.
If $B_M\ge D_\rho+K_\rho\bar\ell_\rho$, a flight pays even to the cell edge (or the
flight limit) without removing a stop. Every class then receives the radius
$\bar\ell_\rho$, every eligible parcel within it is flown. If $B_M+V_j/n_j\le D_\rho$ for every clearable class, a flight does not pay even next to the hub, and no class is served.
The above discussion provides an intuitive explanation.  A rigorous proof is provided in Appendix~\ref{app:proof:cutoffs}. 
Algorithm~\ref{alg:radii} computes class radii, merges adjacent classes whenever their radii violate parcel-count ordering, and searches the subgradient weights and fleet-capacity multiplier until the operating constraints are consistent. Nested bisection handles ties between truck-tour and replenishment branches.

\paragraph{A practical simplification: the two-radius rule.}
The inverse rule gives each address class its own radius. The \emph{two-radius rule} keeps
only the distinction on which the inverse rule is built, whether a flight removes a truck
stop: one radius for all clearable classes and one for all mixed classes, ignoring the
number of parcels at an address. 
Algorithm~\ref{alg:tworadii} implements the two-radius rule.
If each parcel is independently eligible with probability $p'$, an address receiving $n$ parcels is clearable with probability
$(p')^n$. Addresses with more parcels are therefore less likely to be clearable,
which helps explain why two-radius rule only lags slightly behind the inverse rule in practice.

\subsection{Drone entry and hub density}\label{sec:entry}

An economical marginal delivery does not by itself justify opening hubs. The
network must recover its fixed costs from all the deliveries it serves.

\begin{definition}[Entry test]
For a candidate hub count $N\in\mathcal N$, with hub density $\rho=N/A$, let
$G_\rho^*=\min_{a\in\mathcal A_\rho}G_\rho(a)$ (Eq.~\eqref{eq:fixed_density_problem})
be the lowest total cost that any feasible choice of radii achieves. A network of
$N$ hubs \emph{passes the entry test} if $G_0-G_\rho^*>0$. The plan selects the
$N\in\mathcal N$ with the lowest $G_\rho^*$; if no $N$ passes, truck-only delivery
is chosen.
\end{definition}

\paragraph{Searching for the optimal hub density.} 

Choosing the best drone hub density must balance shorter flights, which reduce operating cost, against higher site cost.
The first way is an exhaustive search over every $N$ up to the densest feasible layout. It is guaranteed to find
the best hub count in that range, and its computing time is acceptable: with Algorithm~\ref{alg:radii}, each $N$ takes about 0.25~ms in our Python code.
The second way tries only a few density levels, spaced by a constant step. The second way can lead to good solution for two reasons:
\begin{itemize}
\item Cost is flat near the best density. In the Amazon calibration at 45~USD/h,
the best network has six hubs in 50~km$^2$ and saves 7.1\,\% of $G_0$, but any $N$ from 5 to 9 saves at least 6.2\,\%.
\item An exact $N$ is false precision. The continuous model is approximate.
\end{itemize}

\paragraph{The structure of the best network.}

The entry test gives the best hub count, but it does not say what the best network looks like, or which inputs decide whether any network pays. 
The rest of this section answers both questions. The answer to the first is simple: if drone delivery can be profitable, hubs should be
added at least until the longest radius reaches the cell edge, so that no gap is left between neighboring hubs.

\begin{figure}[tbp]
\centering
\includegraphics[width=0.90\textwidth]{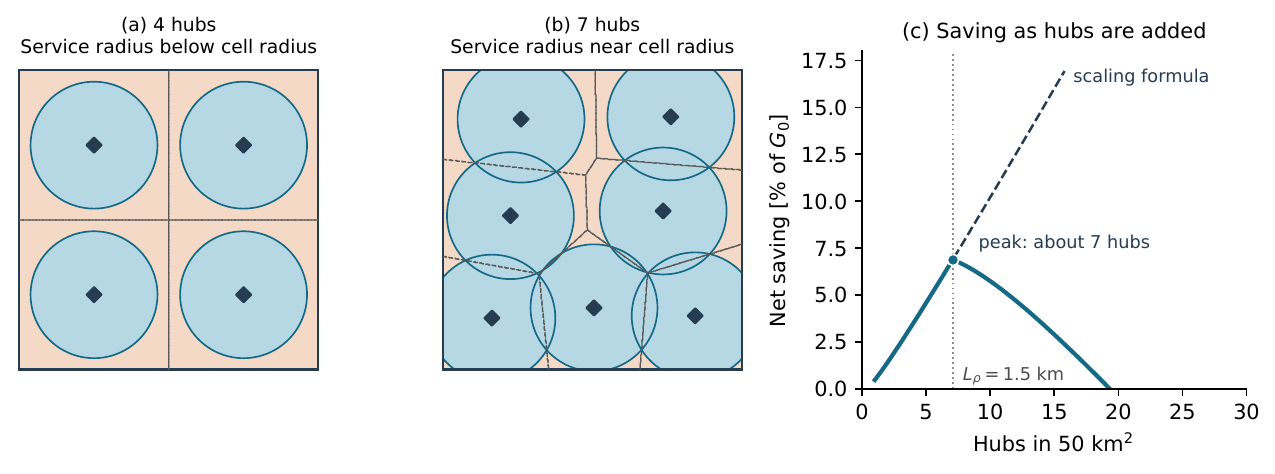}
\caption{Why the longest service radius reaches the cell edge at optimal hub density. (a) Four hubs (diamonds) with 1.5~km service disks in a 50~km$^2$ district; trucks serve the orange gaps. (b) Seven hubs with the same radius, shrinking the equivalent circular cell radius from 2.00 to 1.51~km (schematic; small gaps reflect square and polygonal cell geometry). (c) Modeled net saving versus hub count (Amazon calibration, 45~USD/h truck wage, fixed radii up to 1.5~km). Savings follow the scaling formula of Proposition~\ref{prop:fullcoverage} (dashed) until the cell radius hits 1.5~km (about 7.07 hubs), after which truncation lowers net savings.}
\label{fig:fullcoverage}
\end{figure}

When the longest service radius falls short of the cell edge, the network can
accommodate more hubs without changing any service radius
(Figure~\ref{fig:fullcoverage}). Under the conditions of
Proposition~\ref{prop:fullcoverage}, each hub then serves the same demand and
saves the same amount of truck work as before. 
With service radii fixed, only the cost of restocking travel between hubs depends on the spacing between them. 
Net savings before this cost grow in proportion to the number of hubs, while the cost of travel between hubs grows only with the square root of that number.
If the network already reduces total cost, a small increase in hub density therefore
increases net savings. At the optimum, the longest service radius must reach
the cell edge. 
Figure~\ref{fig:fullcoverage}c illustrates how hub density affects savings in the Amazon-calibrated example.
This property parallels the classical observation that, under free entry, market areas fill the plane without gaps \citep{losch1954economics}.
Our model extends this result in a key way: when drones are introduced, only the clearable class with the fewest parcels (typically one parcel) is guaranteed to have no coverage gaps, whereas other clearable classes (and non-clearable addresses) can still leave gaps at the optimum.

One condition is needed: each added hub must save as much as the others. That holds when the same term of the maximum in Eq.~\eqref{eq:ground}, load or hours,
sets the number of truck tours both under truck-only delivery and at the design. If
instead drones removed enough parcels to switch the term, say from load to hours,
parcels removed after the switch would save less than those removed before it.
We adopt this sufficient condition to obtain a direct proof; it is not claimed to be necessary.
Numerical results suggest that the property may hold under broader operating conditions and holds for more rules (e.g. two-radius and common-radius rules),
although this broader conclusion is not established analytically here. 

\begin{proposition}[The longest radius reaches the cell edge at optimality]\label{prop:fullcoverage}
Let hub density be chosen from $(0,\bar\rho]$, where $\bar\rho$ is the densest
feasible site layout, and let $(\rho^*,a^*)$ be an optimal design with positive
net saving and $0<\rho^*<\bar\rho$. Suppose the same term of the maximum in Eq.~\eqref{eq:ground}, load or hours, sets
the number of tours, without a tie, both at this design and under truck-only
delivery. Then:
\begin{enumerate}
\renewcommand{\labelenumi}{(\alph{enumi})}
\item The longest radius equals the cell radius: $\max_j\ell_j^*=L_{\rho^*}$,
that is, $\max_ja_j^*=1$.
\item If some clearable class has a positive radius, the longest radius belongs
to the clearable class with the fewest parcels (Proposition~\ref{prop:ordering}).
Every address of that class, anywhere in the district, is then served by drone.
The other radii follow Proposition~\ref{prop:cutoffs} at $\rho^*$.
\end{enumerate}
\end{proposition}

The proof is given in Appendix~\ref{app:proof:fullcoverage}.
This proposition allows hub density to vary continuously and represents each hub's assigned area $1/\rho$ as an equivalent circular cell of radius $L_\rho$.
Actual deployments require an integer number of hubs and may have noncircular cells. 
The proposition relies on this continuous approximation and does not resolve coverage at the corners or irregular boundaries of actual service cells.
An integer hub count can also leave a small coverage gap, because the optimal continuous density may be unavailable.

The result matters for planning because it says which radius sets the hub
spacing: the longest one. A planner can check a design directly. Under the
conditions of Proposition~\ref{prop:fullcoverage}, if the longest radius falls
short of the cell radius, the network has too few hubs. The exception is a small
district that needs only one or two hubs: one more hub is then a large step in
density, so a small gap can remain, and the neighboring hub counts should be
compared directly.

\paragraph{A closed-form entry condition.}
The full entry test optimizes coverage at each candidate hub density. We
derive a simpler test that can rule out entry before any density is chosen.
It gives an upper bound on how much one hub can save per day before paying
its site cost. If this bound is no greater than the daily site cost $c_H$,
no hub density can reduce total delivery cost. Let $\theta^0$ and $B_j^0$ denote $\theta$ and $B_j$ evaluated at the truck-only point ($a=0$), let $K_0=2\tau_D\beta_D$ denote the direct round-trip flight cost per kilometer from the hub (i.e., $K_\rho$ in Eq.~\eqref{eq:marginaldrone} when fleet capacity is slack, $\nu=0$), and let $\ell_j^\circ=\min\{\ell_R,(B_j^0-d_0)_+/K_0\}$ be the corresponding optimistic economic radius of class $j$, where $x_+=\max\{x,0\}$. We can prove a per-hub savings upper bound (Appendix~\ref{app:proof:entryradius}):
\begin{equation}
 \Pi^\circ=\pi\delta\sum_j e_j\left[(B_j^0-d_0)(\ell_j^\circ)^2-\tfrac23 K_0(\ell_j^\circ)^3\right].
 \label{eq:hub_gain_upper_bound}
\end{equation}
When the flight limit $\ell_R$ is slack for class $j$, its bracketed term simplifies to $(B_j^0-d_0)_+^3/(3K_0^2)$: doubling a positive margin doubles the economic radius, quadruples the area served, and increases the class's contribution to the upper bound eightfold.

\begin{proposition}[Drone entry rule-out condition]\label{prop:entryradius}
Using $\theta^0$, compute each class's cost margin $B_j^0-d_0$, its
economic radius $\ell_j^\circ$, and the upper bound $\Pi^\circ$ on one hub's
daily saving before site costs.
\begin{enumerate}
\item[(a)] If $\Pi^\circ \le c_H$, keep
trucks only: no hub density makes drone service reduce total cost. In
particular, because the flight-limit cap can only lower this saving,
drone delivery cannot reduce total cost if
\begin{equation}
 \frac{\pi\delta}{3K_0^2}\sum_je_j\left(B_j^0-d_0\right)_+^3\le c_H.
 \label{eq:cubelaw}
\end{equation}
\item[(b)] \emph{The two-class case.} Suppose a flight to a non-clearable address saves no more truck work than its fixed
sortie cost even before drones,
$B_M^0\le d_0$, and the flight-limit cap is slack. Under these assumptions,
drone delivery cannot reduce total cost if
\begin{equation}
 \frac{B_F^0-d_0}{K_0}\le\ell_e=\left(\frac{3c_H}{\pi\delta e_FK_0}\right)^{1/3}.
 \label{eq:entryradius}
\end{equation}
When $B_F^0>d_0$, the left side is the radius of the disk within which flights
to clearable addresses save money; otherwise, no positive radius is economical
even under the optimistic estimate. The \emph{entry radius} $\ell_e$ is the disk radius at
which one hub's saving, $\tfrac13\pi\delta e_FK_0\ell^3$, just equals its site
cost $c_H$. Under Eq.~\eqref{eq:entryradius}, the economic radius is too small
for even the optimistic saving estimate to exceed the site cost.
\end{enumerate}
These conditions can rule out drone entry but cannot establish that entry
is economical. If $\Pi^\circ>c_H$, the full network cost comparison is still
required.
\end{proposition}

Appendix~\ref{app:proof:entryradius} proves the proposition. 
The rule-out condition needs only inputs that are known before any drone design is computed.
Supplementary Section~\ref{sec:calibrated} compares the rule-out threshold with the entry decisions from full network optimization.
Part~(b) is that condition in its simplest form. The left side, $(B_F^0-d_0)/K_0$, is the farthest distance at which flying the parcel of a clearable address costs less than the truck work it saves, $d_0+K_0\ell<B_F^0$: the radius of the disk within which flights save money. One hub's saving grows with the cube of that radius,
$\tfrac13\pi\delta e_FK_0\ell^3$, and the \emph{entry radius} $\ell_e$ is the
radius at which this saving just equals the site cost. Drones can reduce total
cost only if the disk within which flights save money is larger than $\ell_e$. 
The entry radius grows with the site cost and falls with demand density and with the share of eligible parcels.

The cube law also says what drives entry. The margin of a clearable class
includes the stop value per flight, $V_j/n_j$, so addresses that few flights can
clear usually have the largest margins, and cubing magnifies the difference. On the
Amazon profiles, one-parcel addresses have the largest margin at every wage and
supply at least 66\,\% of $\Pi^\circ$, and 95\,\% on all routes at 35~USD/h, near
entry. The exception needs little doorstep time and nearly all addresses clearable:
the last stops removed then save the most driving, so a larger class can have the
larger margin. In either case, entry is highly sensitive to the value of the truck
stops removed and to the fixed sortie cost.
Supervision and drone equipment costs enter through both $d_0$ and $K_0$. 
A similar cubic scaling arises in the surplus of a spatial monopolist serving a homogeneous market area \citep{launhardt1885,beckmann1989shape}; Eq.~\eqref{eq:cubelaw} generalizes this relationship to a demand-weighted sum of cubed, class-specific margins.

\subsection{Applications to urban drone delivery service planning and operations}\label{sec:procedure}

\label{sec:dispatch}

A planner can apply the results in seven steps; the last turns the plan into a daily dispatch rule. The exact truck routing, drone sortie scheduling are operational problems that we do not solve in this study.
\begin{enumerate}
\item Zone the city if needed. When demand density varies substantially, group
neighboring areas of similar density and plan each zone separately. In the
Amazon application, we split a zone only if the two parts differ in density by
more than a factor of two and each covers at least $(4\ell_R)^2$
(Supplementary Section~\ref{sec:baselines}).

\item Calibration. From delivery records, estimate the distribution of parcels and eligible
parcels per address, the demand density, and the truck and drone cost and
capability inputs.

\item Screen entry. Compute $\theta^0$, each class's cost margin $B_j^0-d_0$, and one
hub's best daily saving $\Pi^\circ$. If $\Pi^\circ$ does not exceed the site cost, no hub
density can justify drones, so keep trucks only (Proposition~\ref{prop:entryradius}).

\item Search hub density. Try a step of 0.1~hubs/km$^2$, and then a step of 0.02 within
one step of the best level (Section~\ref{sec:entry}). 
At each density, compute the radii with Algorithm~\ref{alg:radii}, which handles pooled classes, ties between limits, and binding fleet capacity. 

\item Decide drone entry, hub density, and service radii. Drones enter if the lowest total cost, with hub
costs and restocking, is below the truck-only cost $G_0$, and the plan is the density with that lowest cost. 
At that density the longest radius should reach the cell edge (Proposition~\ref{prop:fullcoverage}); if it does not, the network has too few hubs,
unless the district is so small that one more hub is a large step in density.
The radii then give the service rule: the base radius $\ell_0$ for non-clearable addresses, the radius $\ell_j$ for each clearable class
(Proposition~\ref{prop:cutoffs}). 

\item Plan the drone hubs. Site the hubs using location--allocation heuristic such as \citet{cooper1964heuristic}. As our empirical replays confirm (Section~\ref{short:amazonpolicies}), aggregate cost savings are largely insensitive to fine-grained hub placement and cell geometry once hub density is well chosen. Still, planners should check the resulting layout against actual addresses, street routes, flight distances, and per-hub workloads, revising it if local constraints alter feasibility or the cost comparison.

\item Operate. On the delivery day, apply the planned service radii directly to decide which parcels to fly, checking each hub's assigned workload against its fleet capacity before dispatch. As our empirical tests show (Section~\ref{short:amazondaily}), re-optimizing service radii daily yields negligible additional savings; accordingly, the radii need to be reassessed only when the zone's typical demand, address mix, operating costs, or aircraft capabilities change substantially.
\end{enumerate}

\section{Experiments}\label{sec:experiments}

We compare the inverse rule (Algorithm~\ref{alg:radii}) and the two-radius rule (Algorithm~\ref{alg:tworadii}) with three baselines:
the \textit{common-radius rule} (Algorithm~\ref{alg:common} in supplementary material), which applies one drone service radius to all address classes, regardless of whether drone deliveries eliminate a truck stop;
\textit{all-eligible service} (Algorithm~\ref{alg:alleligible}), in which drones deliver every eligible parcel within the coverage bound and trucks deliver the rest; and \textit{truck-only service}, in which trucks deliver every parcel.
In some experiments, we also use a \emph{routed-cost search} (Algorithm~\ref{alg:routedsearch}) as a benchmark. 
It compares candidate radii by their total delivery cost on simulated truck tours, allowing a separate radius for each clearable class and one shared radius for mixed addresses. The search does not impose the radius ordering in Proposition~\ref{prop:ordering}.
Algorithm~\ref{alg:routedsearch} can achieve savings comparable to the inverse rule, but it requires a microscopic truck-routing model and a computationally demanding search that repeatedly constructs and evaluates tours, and it provides no analytical insights. Hence in this study we use Algorithm~\ref{alg:routedsearch} to validate the ordering property and the effectiveness of the inverse rule.

Truck-only service serves as the baseline for all comparisons. We report cost savings relative to truck-only service, as a percentage of its total cost.
All-eligible service requires drone deployment, whereas the other drone policies can choose truck-only service if adding drones does not reduce predicted total cost. 
In our experiments, the full-coverage property also holds for the common-radius rule. If adding drones reduces total delivery cost, the optimal common radius reaches the cell edge at optimal hub density, and drones serve every eligible parcel. The common-radius rule is therefore equivalent to the all-eligible rule with the option of staying out. 

The experiments progress from coverage design for a single drone hub to network design with multiple hubs, followed by operational simulations on street networks in six cities and replays of historical Amazon delivery routes.
Within each experiment, all policies use the same demand and cost assumptions.
Each drone policy selects coverage subject to its assignment rule and, unless the experiment
fixes the network, chooses its hub count. 
The \textbf{airfreight} package implements the planning and simulation methods. 
Detailed experimental settings and additional results are shared as online supplementary material. The package, supplementary material, and all experimental data are shared in a public repository~\citep{liu2026airfreight}.

\subsection{Coverage design for a single drone hub}\label{short:multiclass}\label{short:multisynthetic}

\begin{figure}[htbp]
\centering
\includegraphics[width=0.80\textwidth]{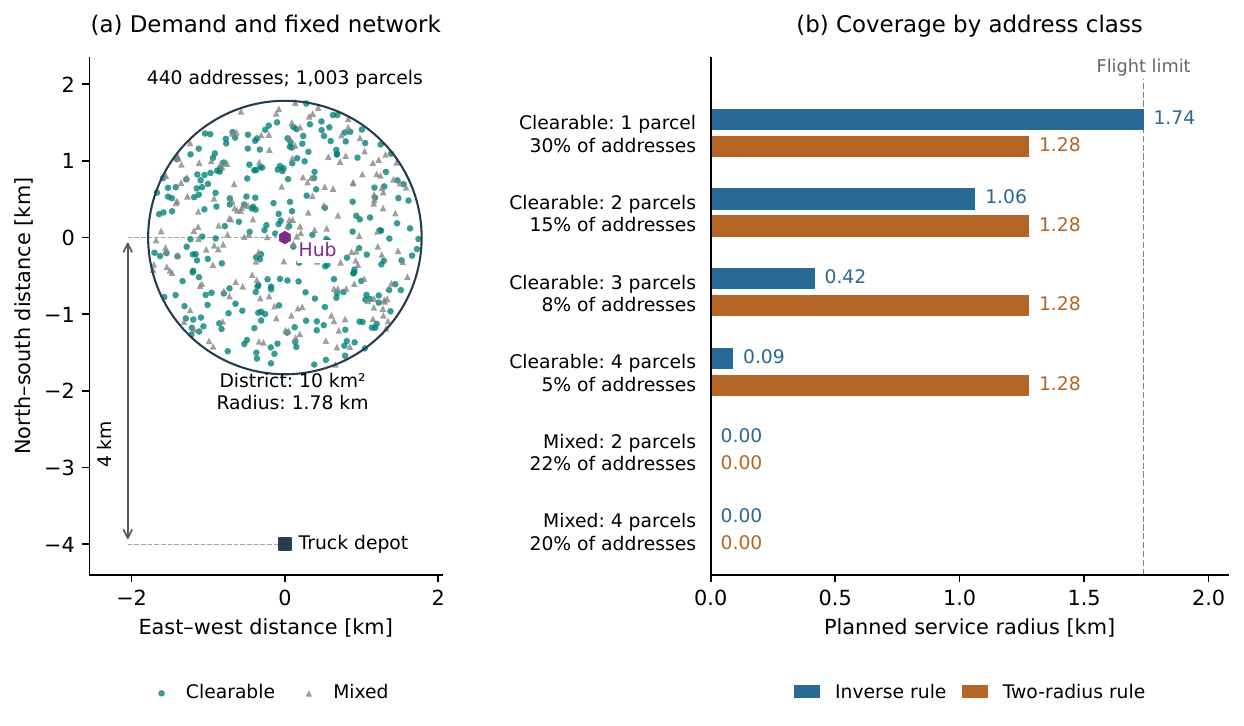}
\caption{Setup and planned coverage for the single-hub experiment. (a) First demand draw: 440 addresses (markers) and 1,003 parcels in a circular 10~km$^2$ district with one central hub and a truck depot 4~km away. (b) Analytically selected service radii at a 45~USD/h truck wage, eight drones per operator, 90~s per stop, and 15~s per parcel, with class labels showing prescribed address shares. The inverse rule shortens the radius as clearable parcel count increases, whereas the two-radius rule assigns 1.28~km to all clearable classes; both leave mixed addresses to trucks. The dashed line marks the 1.74~km flight limit.}
\label{fig:multilayout}
\end{figure}

We generate four demand draws for one hub in a 10~km$^2$ district, each with
440 addresses and about 1,000 parcels (Figure~\ref{fig:multilayout}). Clearable addresses receive one to four
eligible parcels. Mixed addresses receive two or four parcels, only one eligible.
For brevity, we use the term \emph{truck wage} to denote the total
hourly cost of employing a truck driver, including pay, benefits,
payroll taxes, and other employment-related expenses.
Three truck wage levels and two drone supervision levels yield
24 comparisons across the four districts.

We repeat the 24 comparisons under two sets of assumptions about
fixed service time per stop and handling time per parcel.
We construct truck tours using the Clarke--Wright savings algorithm
and improve them with 2-opt, subject to truck capacity and shift
duration limits. We assume a road circuity factor of 1.4 and a truck
speed of 20~km/h. We refer to the total delivery cost evaluated
using these constructed tours as the \emph{routed cost}.

\paragraph{Fewer flights can save more.}
Averaged over the four draws at truck wage 55~USD/h and eight drones per operator, all-eligible service uses 612 flights to
eliminate 244 truck stops and raises total cost by 6.11\,\%. The two-radius rule removes
the same stops with 438 flights and saves 5.78\,\%. The inverse rule concentrates on
clearable addresses with fewer parcels. It uses 37.6\,\% fewer flights than the two-radius
rule, removes 20.6\,\% fewer stops, and saves 8.59\,\%. The common radius uses the fewest
flights (258), yet removes only 102 stops and raises cost by 1.70\,\%
(Table~\ref{short:syntheticresults}).

\begin{table}[htbp]
\centering\footnotesize
\caption{Cost savings and optimal service radii for the single drone hub experiment. The inverse rule outperforms
both baseline drone policies in all six settings and the two-radius
rule in five. Savings are evaluated on constructed truck tours and
averaged over four demand realizations, assuming 90~s per stop and
15~s per parcel. The common-radius, two-radius, and inverse rules
determine coverage and entry analytically, whereas
Algorithm~\ref{alg:routedsearch} selects radii directly using
routed costs. Negative savings indicate higher costs than truck-only
delivery. The final column reports inverse-rule radii for clearable
addresses receiving $n$ parcels. Mixed addresses receive zero
coverage throughout.}
\label{short:syntheticresults}
\setlength{\tabcolsep}{3pt}
\begin{tabular}{@{}rrrrrrrl@{}}
\toprule
 & & \multicolumn{5}{c}{Savings [\% of truck-only cost]} & Inverse rule's radii [km]\\
\cmidrule(lr){3-7}
\shortstack[r]{Truck wage\\{[USD/h]}} & \shortstack[r]{Drones per\\operator} &
\shortstack[r]{All-\\eligible} & \shortstack[r]{Common-\\radius} &
\shortstack[r]{Two-radius\\rule} & \shortstack[r]{Inverse\\rule} & Alg.~\ref{alg:routedsearch} &
$n=1/2/3/4$\\
\midrule
45 &  8 & $-$16.75 &   0.00  & $-$0.96 &  3.91 &  4.30 & 1.74/1.06/0.42/0.09\\
55 &  8 &  $-$6.11 & $-$1.70 &    5.78 &  8.59 &  8.60 & 1.74/1.65/0.88/0.48\\
65 &  8 &     1.54 &   3.50  &   11.33 & 11.96 & 12.25 & 1.74/1.74/1.33/0.88\\
45 & 16 &  $-$2.57 &   0.14  &    8.24 &  9.42 &  9.95 & 1.74/1.74/1.10/0.68\\
55 & 16 &     5.75 &   5.75  &   14.30 & 13.52 & 14.64 & 1.74/1.74/1.69/1.18\\
65 & 16 &    11.74 &  11.74  &   18.65 & 18.82 & 19.00 & 1.74/1.74/1.74/1.69\\
\bottomrule
\end{tabular}
\end{table}

\paragraph{When does the inverse rule lead, and why?}
Near drone service entry. The inverse rule gains most when these radii differ within the cell, so that single-parcel
addresses pay throughout it but the largest clearable addresses, with four parcels, pay only
near the hub. And this happens when the drone service is on the verge of entry.
At 45~USD/h and eight drones per operator, these classes receive radii of 1.74 and 0.09~km. Among the analytical plans,
only the inverse rule saves money on all four draws (2.8--4.8\,\%).

Higher truck wages or cheaper drone supervision make longer flights to multi-parcel stops economical. With eight drones per operator, the inverse rule's mean lead over the
two-radius rule falls from 4.9 to 0.6 points as truck wages rise from 45 to 65~USD/h. 
Moving from 90~s per stop and 15~s per parcel to the Amazon-calibrated 44 and 42~s also narrows the mean advantage over the four draws to at most 1.03 percentage points.
Distinguishing clearable from mixed addresses still matters. 
The inverse rule beats the common radius in 22 of 24 calibrated cases and all-eligible service in 23.

\paragraph{Where does the inverse rule lose?}
The inverse rule only loses to two-radius rule in very few cases when they are nearly tied, and only by a little.
The two-radius rule wins on the tours in four cases, all at 55~USD/h and 16 drones per operator. At this setting, the analytical model predicts savings of 15.23\% for the inverse rule and 14.94\% for the
two-radius rule. On each of the four demand draws, however, the inverse plan
requires five truck tours and the two-radius plan requires four. The extra depot
trip gives the two-radius rule a routed savings advantage of 0.33--1.12 percentage
points. 
This minor discrepancy stems from the discreteness of whole truck tours, which the continuous approximation abstracts away.

Table~\ref{short:syntheticresults} also compares the inverse rule with
Algorithm~\ref{alg:routedsearch}, which searches directly on the constructed tours.
At 55~USD/h and eight drones per operator, their mean savings are 8.59\,\% and
8.60\,\%, respectively. The largest difference in mean savings is 1.12 percentage
points, at the same wage with 16 drones per operator. In four of the 24 individual
comparisons, the inverse rule's continuous radii yield a lower routed cost than
the best radii the benchmark finds on its grid.

\paragraph{Does the predicted radius ordering hold on truck tours?}
Mostly, and where it does not, following it costs little.
We compare the radii found by Algorithm~\ref{alg:routedsearch} with the ordering
predicted by Proposition~\ref{prop:ordering}. The search is free to choose any
ordering. In all 24 cases it gives mixed addresses a radius no larger than that of
any clearable class. In 17 cases the clearable radii never increase with parcel count. For each of the other seven, we tested two ways of restoring this ordering. The cheaper adjustment preserved the benchmark's tour count and increased cost by 0.17--0.88 percentage points of truck-only cost (Supplementary Section~\ref{sec:multiclass}).

\begin{figure}[htbp]
\centering
\includegraphics[width=0.50\textwidth]{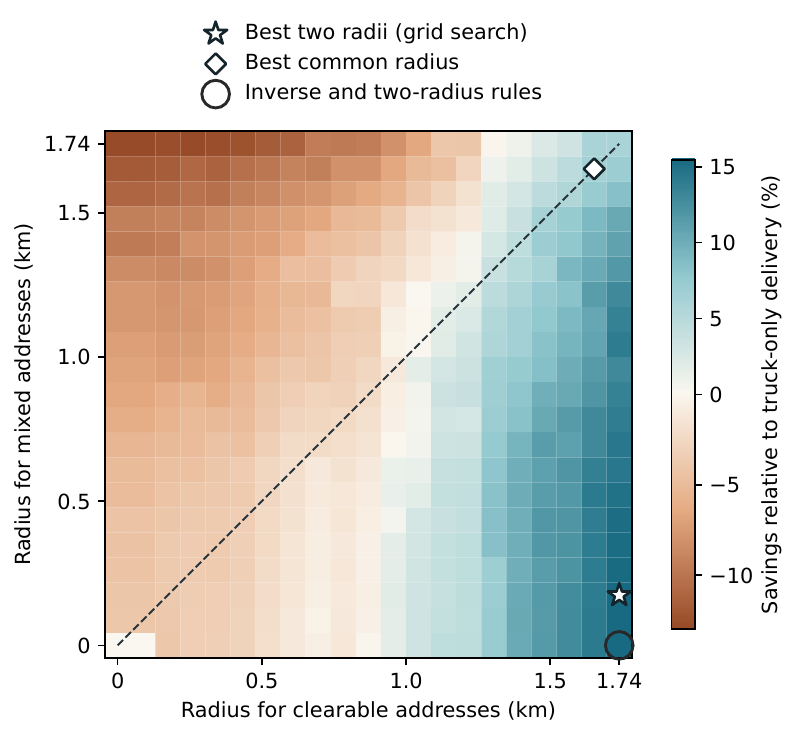}
\caption{Routed savings relative to truck-only delivery across 441 service-radius pairs in the two-class special case (880 parcels, 65~USD/h truck wage, eight drones per operator, 90~s per stop, and 15~s per parcel). The horizontal and vertical axes show the clearable and mixed service radii, respectively. The circle marks the inverse and two-radius rules (1.74 and 0~km), the star marks the best grid-search pair (1.74 and 0.17~km), and the diamond marks the best of the 21 common radii along the dashed diagonal.}
\label{short:twoclasssurface}
\end{figure}

\paragraph{A two-class special case.}
In this simplified setting, addresses fall into two equal classes: half receive a single eligible parcel, and the remainder receive three parcels, of which only one is eligible. Because only two radii are needed—one for clearable addresses and one for mixed addresses—we can plot the savings surface with these two radii on the $x$- and $y$-axes, respectively (Figure~\ref{short:twoclasssurface}).
Both proposed rules serve the 212 clearable stops within range and leave mixed stops to trucks, saving 15.41\%. 
The lowest-cost pair on the full grid serves five additional mixed addresses and saves 15.43\%.
The best common radius uses 380 flights, eliminates 192 stops, and saves 6.45\%.
Figure~\ref{short:twoclasssurface} highlights the advantage of the principle \emph{fly parcels to remove truck stops}: consistent with Proposition~\ref{prop:ordering}, savings peak when clearable addresses receive a much wider radius than mixed addresses.

\subsection{Drone hub network design}\label{short:sweep}
In this experiment, we tested drone hub network design performance on a 50~km$^2$ district. 
Synthetic multi-class demand is generated with geometric distribution with mean parcels per address $\sigma \in \{1.3, 1.65, 2.2, 3.0\}$ and independent per-parcel drone-eligibility shares $p' \in \{0.3, 0.5, 0.7, 0.85, 0.95\}$, yielding clearable shares from $13$ to $94\,\%$. 
Sweeping over truck stop and parcel-handling time pairs $(s_T, s_p)$ of $(90, 15)$, $(60, 30)$, $(44, 42)$, $(90, 42)$, and $(30, 60)\text{ s}$, truck wages $w_T$ of $25, 35, 45, 55, 65, 85,$ and $95\text{ USD/h}$, $4, 8, 16,$ or $30$ drones per operator $\mu$, and demand densities $\delta \in \{16, 32, 64, 100, 200\}\text{ parcels/km}^2\text{/day}$—with each policy selecting hub counts $N \in \{1, \dots, 40\}$—produces $14{,}000$ sweep cases.
Every tested policy chooses its own optimal number of hubs $N$.

\paragraph{Both proposed rules improve on the baselines.}
The inverse and two-radius rules enter while a common radius stays out in 1,804 and 1,251 cases, respectively. 
Their largest advantages over a common radius are 12.7 and 11.7 points. All-eligible service raises cost in 4,923 cases. 
Both rules therefore capture substantial benefits from the same stop-removal principle and both proposed rules gain most when a flight that leaves a stop in place saves too little truck work to cover its cost.

\paragraph{How far does each policy serve at its chosen hub count?}
Across all $10{,}914$ cases with entry, the longest radius reaches its bound—the cell edge in $9{,}744$ cases and the flight limit in $1{,}170$, consistent with the coverage result of Proposition~\ref{prop:fullcoverage}. The theorem's full coverage holds for a continuous hub density, and a whole number of hubs can leave this small gap.

Through experiments we find that the two-radius rule can be further simplified. 
For each candidate hub count, we set the radius for clearable addresses to be the cell edge or the flight limit, whichever is closer, and set the radius for mixed addresses to be the base radius given by Eq.~\eqref{eq:baseradius}. Across all 14,000 cases, this approach selected the same hub counts as numerical optimization of both radii, with savings differing by at most 0.018 percentage points.
The common-radius and all-eligible designs coincide in 8,548 of the 9,110 cases where the drone service enters.

\begin{figure}[htbp]
\centering
\includegraphics[width=0.95\textwidth]{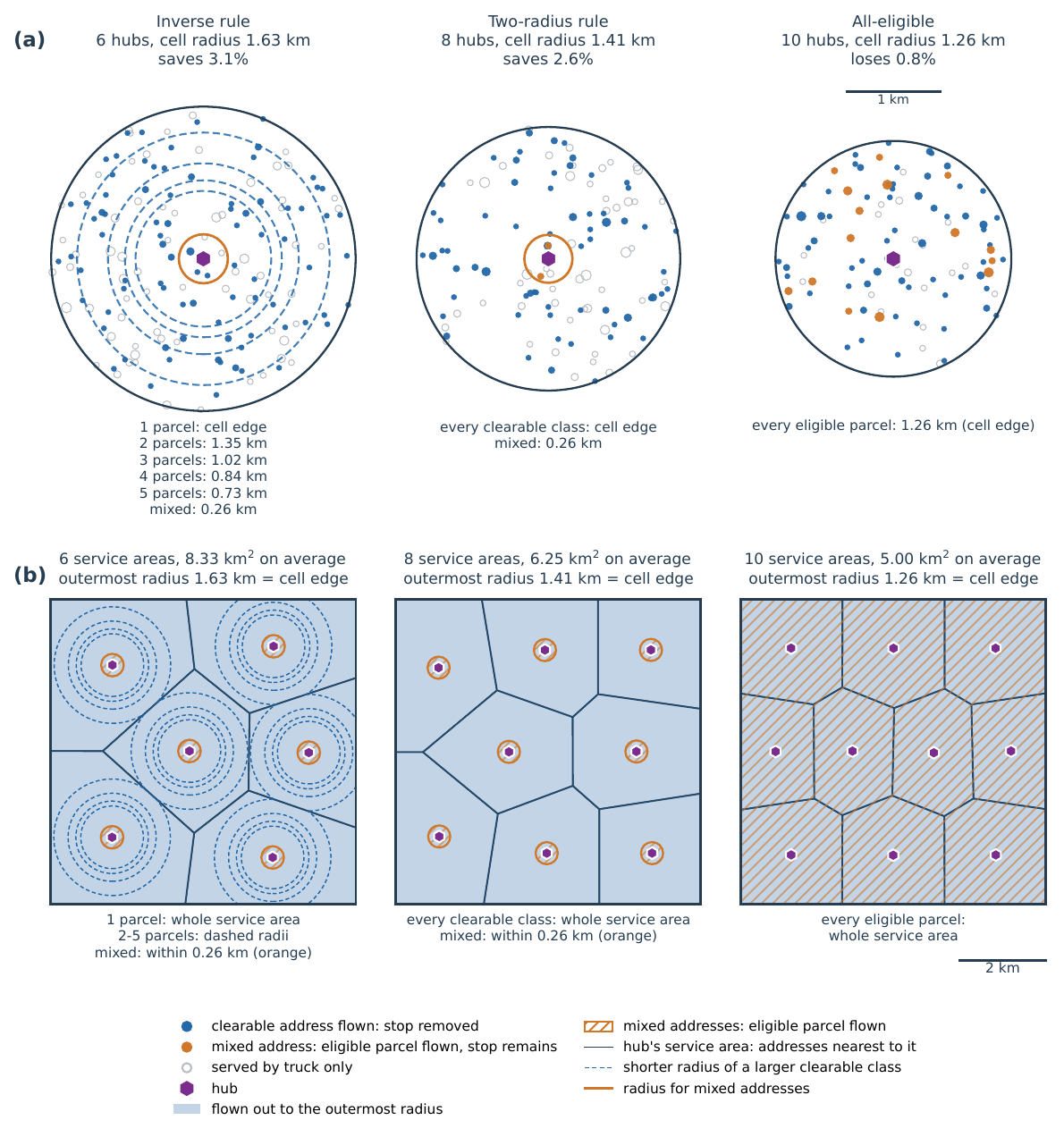}
\caption{Service selection and hub-network design under three policies in one sweep case (mean 1.65 parcels per address, 0.7 parcel eligibility, 30~s per stop, 60~s per parcel, 55~USD/h truck wage, four drones per operator, and 32~parcels/km$^2$/day). Columns compare the inverse rule, the two-radius rule, and all-eligible service; the common-radius policy retains truck-only delivery and is omitted. (a) One circular hub cell per policy on a common distance scale (cell areas of 8.33, 6.25, and 5.00~km$^2$ from left to right; marker size indicates parcel count). (b) Illustrative service areas in the 50~km$^2$ district. Moving from all-eligible to two-radius to inverse-rule service cuts the hub count from 10 to 8 to 6, enlarges cells, concentrates flights on low-parcel clearable addresses, and raises net savings from $-0.8\%$ to 2.6\% and 3.1\%; both proposed rules serve mixed addresses only within 0.26~km of a hub.}
\label{fig:multipolicies}
\end{figure}

\paragraph{Greater selectivity changes the hub network.}
More selective policies can reduce total delivery cost while flying fewer parcels and serving larger hub cells.
Figure~\ref{fig:multipolicies} illustrates the resulting ``cherry-picking'' effect observed. 
Moving from all-eligible to two-radius to inverse-rule service, hub counts fall from ten to eight to six, cell radii increase from 1.26 to 1.41 to
1.63~km, and savings rise from $-0.8$ to 2.6 to 3.1\,\%. 
Single-parcel clearable addresses account for approximately 37, 52, and 66\,\% of drone-delivered parcels,
respectively. Thus, increasingly selective service concentrates flights on
addresses offering greater truck savings per flight while reducing total cost.
An extra hub shortens flights but adds site and replenishment costs.
A larger cell can therefore cost less, and the key is to keep costly flights to multi-parcel addresses near the hub.
Hub counts follow this ordering, allowing ties, in all 10,361 cases where both
proposed rules enter. Median counts are eleven for all-eligible, nine for two-radius, and eight for inverse-rule service.

\begin{figure}[htbp]
\centering
\includegraphics[width=0.75\textwidth]{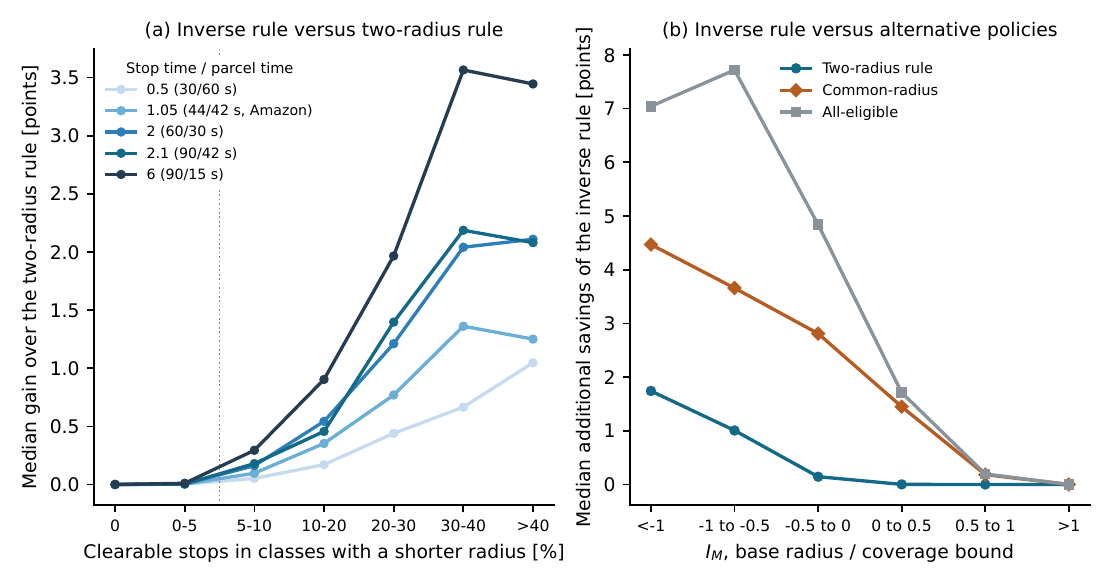}
\caption{Benefits of selective drone delivery across the 10,914
synthetic scenarios in which the inverse rule reduces total delivery
cost relative to truck-only service.
(a) Additional savings from distinguishing parcel counts among
clearable addresses, measured by the inverse rule's advantage over
the two-radius rule under different truck service-time assumptions.
(b) Additional savings of the inverse rule over the other three
policies as drone delivery to mixed addresses becomes increasingly
economical. All values are median differences in savings, expressed
in percentage points of truck-only cost.}
\label{fig:guidance}
\end{figure}

\paragraph{When does distinguishing parcel count add value?}
Where some clearable addresses cost more to clear than the truck stop they remove.
The inverse rule gives such a class a radius shorter than the cell edge.
Two-radius rule cannot: it has one radius for all clearable addresses, which at its best hub count reaches the cell edge, so it flies these costly clearable addresses too.
The indicator is therefore the share of clearable stops in classes with a shorter radius, counting every stop of such a class, flown or not.
When their share of clearable stops is zero, the two proposed rules coincide in all 5,668 cases. 
When it is positive but at most 5\%, the inverse rule gains at most 0.18 points in 95\% of cases over two-radius rule. 
Above 20\%, the median gain is 1.71 points (Table~\ref{tab:guidance}, Figure~\ref{fig:guidance}a).

Lower truck wages, costlier supervision, and larger clearable parcel counts can all
make distant multi-parcel stops uneconomical to clear. In the Amazon-like reference
case, the inverse rule's advantage over the two-radius rule falls from 0.42 to
0.03 points when truck wages rise from 45 to 55~USD/h and to 0.01 when supervision
rises from 8 to 16 drones per operator. Increasing mean parcels per address
from 1.3 to 2.2 raises the gain from 0.10 to 0.85 points. At three parcels per
address, too few stops are clearable for either rule to enter. The gain also peaks
at intermediate eligibility and density in this sensitivity test.

For the baseline comparison, the key question is how far mixed-address flights pay. Define

\begin{equation}
 I_M=\frac{B_M-D_\rho}{K_\rho\bar\ell_\rho}.
 \label{eq:mixedindex}
\end{equation}

This index is the uncapped economic radius for a mixed address divided by the coverage
bound. If $I_M\le0$, mixed flights do not pay even at the hub. If $0<I_M<1$, they pay
only nearby. If $I_M\ge1$, they pay throughout the cell and the common radius matches
the inverse rule in the sweep (Figure~\ref{fig:guidance}b). 
The common-radius and all-eligible rules fall behind whenever the base radius stops short of the coverage bound ($I_M<1$).

\begin{table}[htbp]
\centering\footnotesize
\caption{Planning guidance from 14,000 analytical multi-class cases. Top: additional savings of the inverse rule over the two-radius rule, in percentage points of truck-only cost, for the 10,914 cases where the inverse rule enters. The first column is the share of clearable stops in classes assigned a radius shorter than the coverage bound. Bottom: implications for policy choice within the tested ranges. The thresholds are empirical indicators, not universal guarantees.}
\label{tab:guidance}
\setlength{\tabcolsep}{4pt}
\begin{tabular}{@{}lrrrr@{}}
\toprule
Share of clearable stops & Cases & Median gain & 95th percentile & Largest\\
\midrule
None & 5,668 & 0.00 & 0.00 & 0.00\\
Up to 5\,\% & 2,761 & 0.01 & 0.18 & 0.88\\
5 to 10\,\% & 443 & 0.17 & 0.62 & 1.37\\
10 to 20\,\% & 930 & 0.50 & 2.08 & 4.34\\
Over 20\,\% & 1,112 & 1.71 & 5.61 & 9.23\\
\bottomrule
\end{tabular}

\medskip
\begin{tabular}{@{}>{\raggedright\arraybackslash}p{0.36\textwidth}>{\raggedright\arraybackslash}p{0.59\textwidth}@{}}
\toprule
Condition & Planning implication\\
\midrule
No feasible network reduces cost & Retain truck-only delivery.\\[3pt]
$I_M\ge1$ at an active inverse-rule design & A common radius matches the inverse rule in the sweep; check whether all-eligible requires more hubs for full coverage.\\[3pt]
$I_M<1$, with at most 5\,\% of clearable stops in classes with shorter radii & The two-radius rule usually captures most of the benefit of selective service.\\[3pt]
$I_M<1$, with a larger share or a small predicted saving & Evaluate the inverse rule's additional benefit; verify small margins on actual routes.\\[3pt]
\bottomrule
\end{tabular}
\end{table}

\paragraph{Address composition and truck service time influences.}
The eligible parcel share alone does not determine drone entry: address composition matters.
Two matched tests explain why the overall eligible share and total truck workload alone are insufficient. 
First, give every address two parcels and make half of all parcels eligible. 
At 65~USD/h with Amazon-calibrated times, neither rule enters when every address
has one eligible parcel. Putting both eligible parcels at half the addresses makes half
the truck stops removable, and either proposed rule saves 10.4\,\%.
Their advantage over a common radius peaks at an intermediate clearable share. 
Too few removable stops cannot support drone entry.

We examine whether the division of truck service time between fixed stop
activities and per-parcel handling affects drone savings. Holding average
service time at 113~s per address, we increase the proportion attributed
to fixed stop activities from 0 to 100\%. At 32~parcels/km$^2$/day and
a truck wage of 45~USD/h, inverse-rule savings increase from 4.2 to
11.0\%. 
A greater proportion of fixed stop time increases the benefit of proposed rules.
The split between fixed stop time and per-parcel time governs the value of stop-awareness and class-specific radii.

\subsection{Simulations in six cities}\label{short:citynetworks}
We simulate delivery operations in six circular districts, each covering 30~km$^2$ (radius 3.09~km), using street networks extracted from OpenStreetMap. 
The districts span contrasting layouts including streets shaped by fjords and hills in Bergen, a sprawling grid in the northern suburbs of Phoenix, a hilly grid in central San Francisco, radial streets in Paris's 11th and 12th arrondissements, narrow, irregular lanes in Tokyo's Setagaya district, and superblocks in Shenzhen's Nanshan district. 
For each city, we generate two demand draws (12 draws in total), each with 584 addresses on distinct street segments and approximately 960 parcels, corresponding to 32 parcels/km$^2$/day. We sample parcel counts and drone eligibility jointly from the address classes observed in the Amazon data~\citep{merchan2022amazon}. 
We fix the truck wage at 45~USD/h, supervision at 8 drones per operator. For each drone policy, the model compares networks of one to ten hubs and selects the service radii.
We construct truck tours with Clarke--Wright and 2-opt using shortest-path
distances on each street network. SUMO~\citep{lopez2018microscopic} executes
the delivery and replenishment tours. We calculate truck costs from simulated trip
time, including service at stops, and electricity use estimated from distance
and speed.

To evaluate the performance of plans developed under common routing
assumptions, we initially use the same road circuity factor
($\tau=1.4$), truck speed ($v_T=20$~km/h), and local tour constant
($\chi=1.0$) for all six cities. We then use truck-only tours from one demand
draw in each city to estimate $\tau$ and $v_T$, and re-optimize the hub count
and radii.

\begin{figure}[htbp]
\centering
\includegraphics[width=0.95\textwidth]{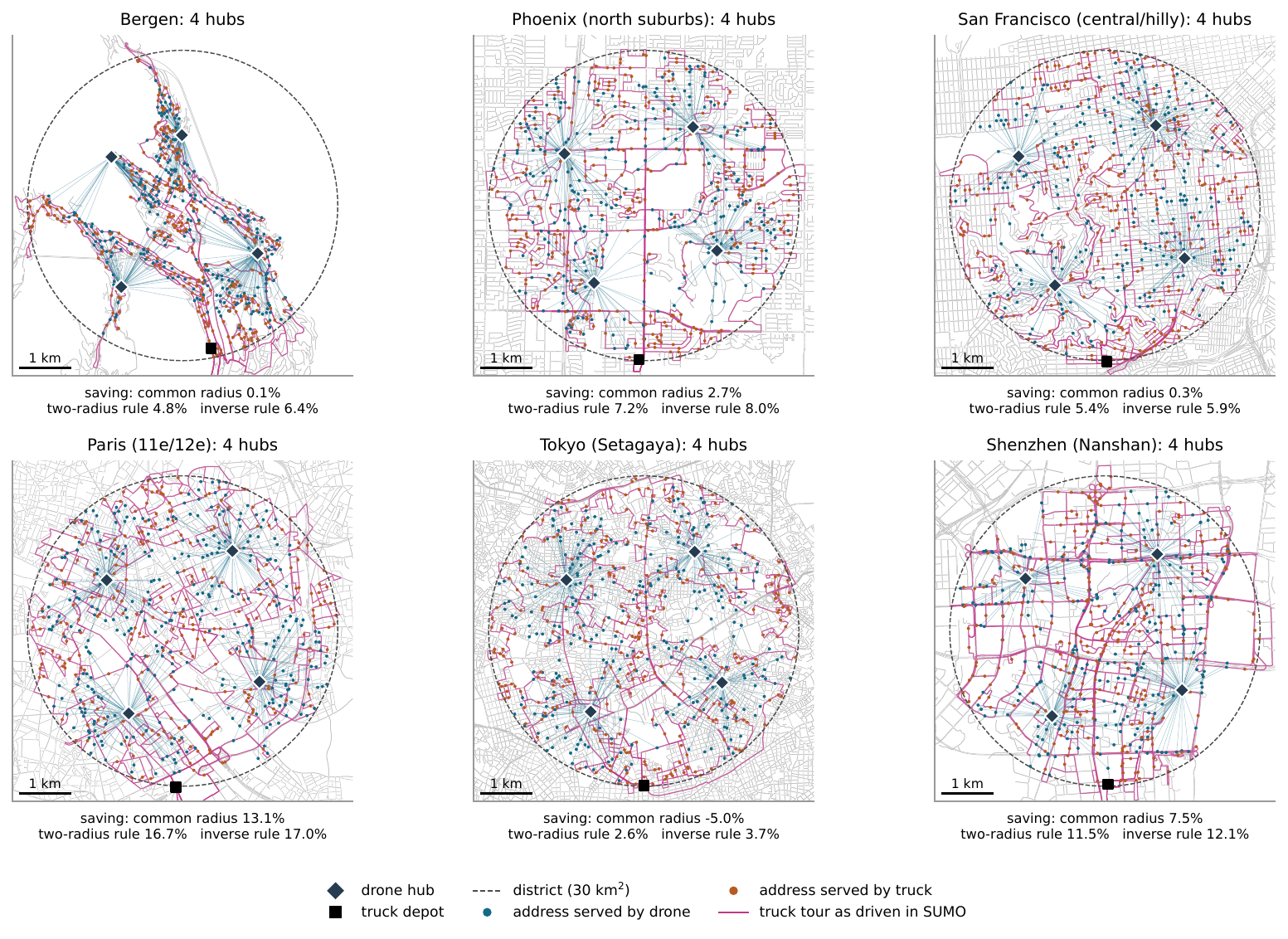}
\caption{Inverse-rule plans based on common routing inputs, shown on the
first demand draw in each city. Dashed circles delimit 30~km$^2$ districts.
Blue lines show drone flights and magenta lines show the remaining truck
tours driven in SUMO. Each inverse-rule plan uses four hubs. Savings below the maps are means of two demand draws, relative to simulated truck-only cost. Plans use common demand and cost assumptions, but sampled addresses differ between cities.}
\label{fig:cityrule}
\end{figure}

\paragraph{Selective coverage saves more with fewer hubs.}
With common routing inputs, both proposed rules choose four hubs in every
city and cost less than all three baselines on all 12 draws
(Figure~\ref{fig:cityrule}, Table~\ref{tab:cityrule}). The common-radius
and all-eligible policies choose the same five-hub plan, which costs more
than truck-only service on four draws. Relative to that plan, the inverse
and two-radius rules save an additional 3.4--8.8 and 3.4--7.9 percentage
points, respectively. Both leave mixed addresses to trucks. The inverse
rule uses shorter radii for clearable addresses with three or more parcels.
It requires fewer flights on every draw and costs less than the two-radius
rule on 11 of 12 draws. It trails by 0.4 points on one Paris draw.

\begin{table}[htbp]
\centering\footnotesize
\caption{Simulated savings as a percentage of truck-only cost, averaged over
two demand draws per city. The first three columns of results use common
routing inputs. The last four use plans re-optimized with speed and circuity
estimated on the other draw in the same city. The common-radius and
all-eligible policies coincide under common inputs. Zeros indicate that
the common-radius rule selects truck-only service on both draws.}
\label{tab:cityrule}
\setlength{\tabcolsep}{3.5pt}
\begin{tabular*}{\linewidth}{@{\extracolsep{\fill}}lrrrrrrr@{}}
\toprule
 & \multicolumn{3}{c}{Common routing inputs}
 & \multicolumn{4}{c}{Local speed and circuity}\\
\cmidrule(lr){2-4}\cmidrule(l){5-8}
 & Common radius & Two-radius & Inverse & Common & All-eligible & Two-radius & Inverse\\
City & and all-eligible & rule & rule & radius & service & rule & rule\\
\midrule
Bergen & 0.15 & 4.77 & \textbf{6.39} & 0.15 & 0.15 & 4.77 & \textbf{5.92}\\
Phoenix & 2.68 & 7.15 & \textbf{8.00} & 0.00 & 2.68 & 7.15 & \textbf{7.91}\\
San Francisco & 0.34 & 5.44 & \textbf{5.88} & $-$0.32 & 0.34 & 5.44 & \textbf{5.92}\\
Paris & 13.08 & 16.67 & \textbf{17.05} & 13.18 & 13.18 & 16.32 & \textbf{17.13}\\
Tokyo & $-$5.03 & 2.65 & \textbf{3.69} & 0.00 & $-$5.03 & 2.65 & \textbf{3.59}\\
Shenzhen & 7.46 & 11.51 & \textbf{12.09} & 0.00 & 7.46 & 11.51 & \textbf{11.81}\\
\midrule
Mean & 3.11 & 8.03 & \textbf{8.85} & 2.17 & 3.13 & 7.97 & \textbf{8.71}\\
\bottomrule
\end{tabular*}
\end{table}

\paragraph{Street layout changes the value of removing stops.}
Re-optimizing the inverse rule using local speed and circuity changes which parcels travel by drone at only 1--10 of the 584 addresses per draw. 
Both proposed rules still choose four hubs on all 12 draws. 
In Paris, recalibrating truck speed and road circuity increases the
optimal service radius for clearable addresses receiving three parcels
from 1.08~km to 1.55~km, extending drone coverage to the entire hub cell.
Both rules also serve mixed addresses in Paris, with radii of 0.18 and 0.24~km on the two draws. Elsewhere, the two-radius rule
leaves all assignments unchanged.
The common-radius rule is more sensitive to local inputs.
After recalibrating truck speed and circuity, it switches from drone
deployment to truck-only service on seven of the 12 demand draws.
Simulations support this decision in Tokyo, where introducing drones
would increase total cost by 5.03\% on average, but contradict it in
Shenzhen, where drones would reduce total cost by 7.46\%.

\begin{figure}[htbp]
\centering
\includegraphics[width=0.75\textwidth]{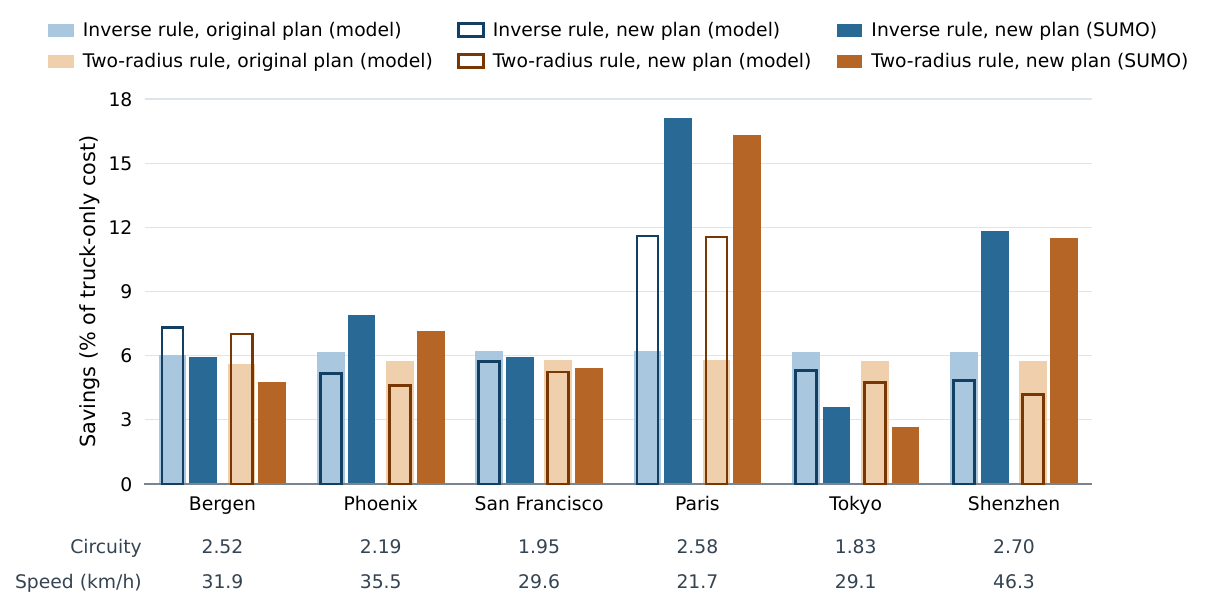}
\caption{Predicted and simulated savings in six cities. Light bars show the
original predictions with common routing inputs. Outlines show predictions
after re-optimizing hub counts and radii with local truck speed and road
circuity. Dark bars show SUMO results for these
re-optimized plans. Each local plan uses routing inputs estimated on the other
demand draw in the same city. Savings and routing inputs are means over
the two draws.}
\label{fig:cityexecution}
\end{figure}

Using local speed and circuity reduces the mean absolute error in predicted savings across the 12 draws from 3.91 to 3.21 percentage points for the inverse rule and
from 4.06 to 3.59 points for the two-radius rule.
Both rules still outperform all three baselines on every draw.
In Paris, the inverse rule's predicted savings rise from 6.22\% to 11.60\ (Figure~\ref{fig:cityexecution}). 
Recalculating the cost of the original plan with local inputs already predicts 11.36\%. 
Of the 5.38-percentage-point increase in predicted savings, 5.14 points
result from updating truck speed and road circuity, while re-optimizing
the service radii contributes only 0.24 points.

Among the six cities, Tokyo has the lowest simulated cost savings under both proposed rules.
Slower truck travel does not necessarily make drone delivery more
economical. For example, the inverse rule eliminates approximately
the same number of truck stops in Tokyo and Shenzhen (279 and 283,
respectively), but reduces truck travel by 72.9~km in Tokyo and
216.1~km in Shenzhen. Consequently, despite the higher truck speed
in Shenzhen, the corresponding driving time savings are substantially
greater (4.87 versus 2.71~h). These results highlight the importance
of street layout and stop spacing in determining the economic value
of drone delivery.

\subsection{Validation with Amazon delivery data}\label{short:amazon}

In this section, we experiment with real Amazon delivery data by replaying the recorded routes.
The Amazon Last Mile Routing Research Challenge data \citep{merchan2022amazon} contain 9,164 routes from 18 depots in five US metros (Austin, Boston, Chicago, Los Angeles, and Seattle), with 1.33~million stops and 2.18~million parcels. Historical travel times are available for 3,052 evaluation routes.
Each recorded stop is a van parking event. Parcel weights are unavailable, so we infer eligibility from dimensions and estimated mass (Supplementary Section~\ref{sec:calibration}).

\begin{figure}[htbp]
\centering
\includegraphics[width=0.85\textwidth]{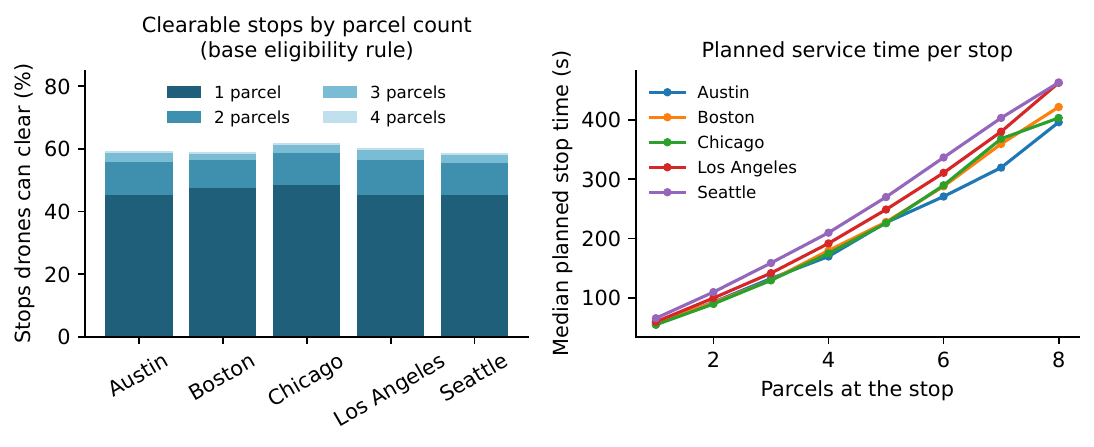}\par\medskip
\includegraphics[width=\textwidth]{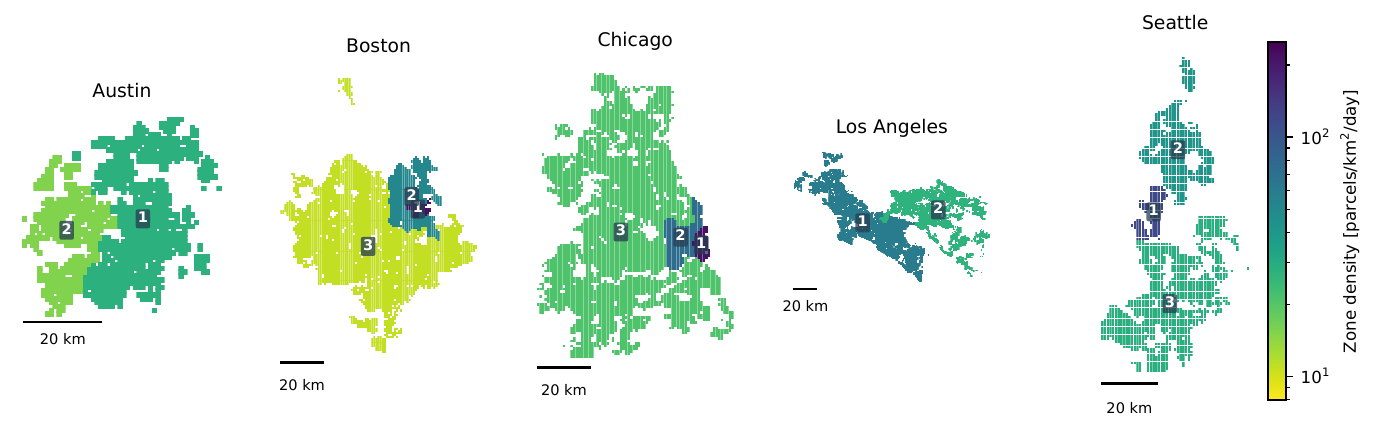}
\caption{Amazon data and planning zones. Top left: clearable stops by parcel
count under base eligibility criterion; most receive one or two parcels. Top right: median planned service time increases approximately linearly with parcel count. Bottom: the 13 zones used for planning, colored by their route-based demand density. Each square is an occupied 1~km grid cell; zone numbers correspond to Table~\ref{tab:lmrrczones}. Map panels have different scales.}
\label{fig:lmrrc}\label{fig:lmrrczones}
\end{figure}

Each metro was divided separately into contiguous planning zones based on parcel demand density, yielding 13 zones in total.
Density within the sampled routes ranges from 11 to 219~parcels/km$^2$/day across zones.
The central zones of Boston, Chicago, and Seattle have more parcels per stop and fewer clearable stops than their surroundings.
For each zone, we estimate the address mix and calibrate truck driving time between stops using the zone's historical routes. 
We estimate service time at stops separately for each metro. 
Across all five metros combined, estimated planned service time is 44.0~s per stop plus 42.2~s per parcel.
Under the base flying eligibility limits, 69\% of parcels can be flown and 60.5\% of stops are clearable. 
Single-parcel clearable stops account for 46.2\% of all stops, compared with 1.1\% for clearable stops with four or more parcels (Figure~\ref{fig:lmrrc}). 

For each zone, the continuous-approximation model determines the number of drone hubs and the service radii. 
We then replay each recorded delivery route, using the planned radii to assign eligible parcels to drones. 
The truck skips stops served entirely by drones and visits the remaining stops in the driver's recorded order. 
We calculate truck driving time from the historical travel times between successive retained stops.
The reference design uses eight drones per operator and a site cost of 50~USD/day.

\begin{figure}[htbp]
\centering
\includegraphics[width=0.85\textwidth]{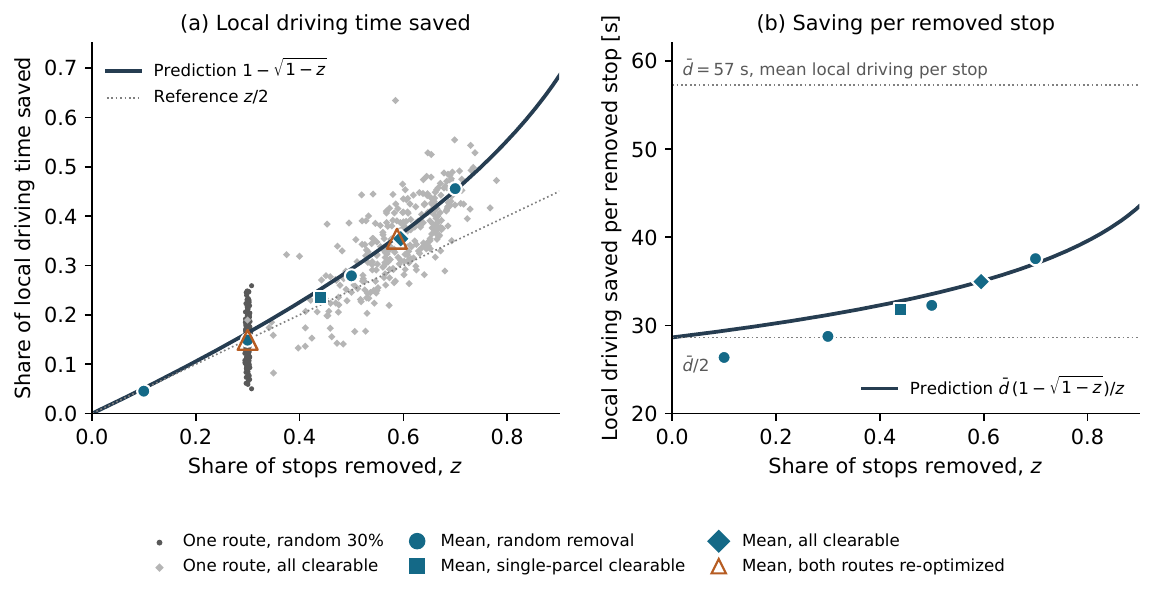}
\caption{Test of the square-root routing law on Amazon delivery routes.
(a) Share of local driving time saved as a function of the share of stops removed, $z$. We evaluate each of 306 sampled routes under two scenarios, retaining the driver's recorded stop order. Dark gray circles represent random removal of 30\% of stops, rounded to the nearest whole stop, forming a vertical band at $z\approx0.3$. Light gray diamonds represent removal of all clearable stops, whose share varies across routes. Open orange triangles show mean savings across the same 306 routes when a local search improves the truck's visiting order both before and after stop removal.
(b) Mean local driving time saved per removed stop compared with the analytical prediction, where $\bar d$ denotes the mean local driving time per stop. In both panels, blue symbols show averages across all 3,052 routes under six scenarios: random removal of 10, 30, 50, or 70\% of stops (circles), removal of all single-parcel clearable stops (square), and removal of all clearable stops (diamond).}
\label{fig:sqrtlaw}
\end{figure}

\paragraph{The routing law captures mean driving savings.}
Under the square-root law underlying Eq.~\eqref{eq:localbase},
driving time between stops is proportional to the square root of
the number of stops, assuming a fixed service area and truck speed.
Removing a fraction $z$ of the stops therefore reduces the predicted
driving time to $\sqrt{1-z}$ of its original value, yielding a
relative saving of $1-\sqrt{1-z}$.
We test this prediction on 3,052 Amazon routes by removing 10, 30, 50, or
70\% of stops at random, only single-parcel clearable stops, or all clearable
stops. We retain the driver's recorded order and use historical travel times
between the remaining stops. Across the six tests, predicted and replayed mean
savings differ by 0.4--1.8 percentage points. Removing all clearable stops, for
example, saves 35.43\% of local driving time on average, compared with the
predicted 36.68\% (Figure~\ref{fig:sqrtlaw}).

Individual routes vary even when the fraction removed is fixed. In the
306-route subsample, removing a random 30\,\% of stops saves about 5--26\,\%
of local driving time, depending on the route and the stops removed.
Across the six tests on the full sample, the mean absolute error for individual
routes ranges from 1.9 to 4.4 percentage points. In the two subsample tests
shown in Figure~\ref{fig:sqrtlaw}a, re-optimizing the stop order of both the
original and reduced routes changes mean savings by less than one percentage point.

\subsubsection{Policy performance on real routes}\label{short:amazonpolicies}

The inverse rule recommends drone service in 2, 9, and 13 of the 13 zones at truck wages of 35, 45, and 65~USD/h, respectively.
At 45~USD/h, the model predicts that introducing drones in nine of the 13 zones reduces total delivery cost across all zones by 3.41\%.
The optimal service radius decreases with parcel count, particularly in Chicago, where per-parcel handling time is shortest. 
In the two Chicago zones where drones enter, the service radius decreases from 1.69--1.74~km for single-parcel clearable addresses to 0.13--0.14~km for six-parcel clearable addresses.

Table~\ref{short:amazonreplay} compares predicted and replayed savings for all five metros combined and for each metro separately. 
When drones take over some deliveries, each truck route has fewer parcels and have fewer customer stops. 
A carrier can consolidate the remaining deliveries from several routes into fewer truck tours, reducing trips to and from the depot. 
In the Amazon experiment, we replay each recorded route separately and approximate consolidation by reducing its depot travel time in proportion to the share of parcels transferred to drones. 
We retain the unchanged-depot-travel scenario for comparison.

\begin{table}[htbp]
\centering\footnotesize
\caption{Predicted and replayed savings across the five Amazon metros. Each policy is planned separately for the 13 zones and replayed on 3,052 routes, with eight drones per operator and a hub cost of 50~USD/day. Savings are percentages of the corresponding truck-only cost. Negative values indicate cost increases.}
\label{short:amazonreplay}
\setlength{\tabcolsep}{3pt}
\begin{tabular}{@{}lr rrrr rrrr@{}}
\toprule
 & & \multicolumn{4}{c}{Analytical prediction} & \multicolumn{4}{c}{Replay with consolidation}\\
\cmidrule(lr){3-6}\cmidrule(l){7-10}
Metro & Truck wage & Common & Two- & Inverse & All- & Common & Two- & Inverse & All-\\
 & [USD/h] & radius & radius & rule & eligible & radius & radius & rule & eligible\\
\midrule
Austin & 35 & 0.00 & 0.00 & 0.00 & $-$27.54 & 0.00 & 0.00 & 0.00 & $-$28.47\\
 & 45 & 0.00 & 0.00 & 0.00 & $-$12.53 & 0.00 & 0.00 & 0.00 & $-$13.73\\
 & 65 & 4.93 & 7.87 & 7.90 & 4.89 & 3.41 & 5.65 & 5.63 & 3.39\\
\midrule
Boston & 35 & 0.00 & 0.00 & 0.02 & $-$27.92 & 0.00 & 0.00 & 0.65 & $-$25.32\\
 & 45 & 0.00 & 0.87 & 1.17 & $-$13.46 & 0.00 & 1.84 & 2.05 & $-$11.60\\
 & 65 & 3.72 & 5.71 & 5.72 & 3.34 & 6.06 & 5.59 & 5.58 & 4.31\\
\midrule
Chicago & 35 & 0.00 & 0.00 & 0.00 & $-$25.76 & 0.00 & 0.00 & 0.00 & $-$26.59\\
 & 45 & 0.00 & 0.05 & 0.48 & $-$10.95 & 0.00 & 0.72 & 1.17 & $-$12.10\\
 & 65 & 6.30 & 9.89 & 9.98 & 6.26 & 4.75 & 7.26 & 7.20 & 4.73\\
\midrule
Los Angeles & 35 & 0.00 & 0.00 & 0.00 & $-$14.80 & 0.00 & 0.00 & 0.00 & $-$16.30\\
 & 45 & 0.00 & 3.84 & 4.39 & $-$1.48 & 0.00 & 1.67 & 2.13 & $-$3.08\\
 & 65 & 13.99 & 15.56 & 15.56 & 13.99 & 12.26 & 12.98 & 12.97 & 12.26\\
\midrule
Seattle & 35 & 0.00 & 0.00 & 0.38 & $-$11.31 & 0.00 & 0.00 & 2.01 & $-$10.24\\
 & 45 & 0.97 & 5.83 & 6.19 & 0.87 & 2.21 & 5.41 & 5.42 & 1.32\\
 & 65 & 15.00 & 16.56 & 16.57 & 15.00 & 14.70 & 15.33 & 15.31 & 14.70\\
\midrule
All metros (pooled) & 35 & 0.00 & 0.00 & 0.07 & $-$18.43 & 0.00 & 0.00 & 0.37 & $-$18.78\\
 & 45 & 0.16 & 2.97 & 3.41 & $-$4.82 & 0.31 & 2.01 & 2.35 & $-$5.47\\
 & 65 & 11.04 & 13.05 & 13.07 & 10.98 & 10.23 & 11.11 & 11.09 & 9.98\\
\bottomrule
\end{tabular}
\end{table}

At a truck wage of 45~USD/h, the analytical model predicts savings of 3.41\% and 2.97\% of truck-only cost for the inverse and two-radius rules, respectively. In route replays with consolidation, the corresponding savings are 2.35\% and 2.01\%. By comparison,
the common-radius rule saves only 0.31\%, while all-eligible service increases total delivery cost by 5.47\%.
Both proposed rules thus retain their advantage on historical routes. 
Their gains over a common radius (2.04 and 1.70 points) are smaller than the 3.25 and 2.81 points predicted by analytical models. 
The two-radius rule captures most of the saving. 
Using a separate radius for each parcel count reduces mean flights per route from 85 to 73 while eliminating 58 rather than 61 truck stops.
The additional saving is 0.34 points (95\% interval 0.28--0.39, resampling depot-days). 
At 65~USD/h the two rules yield nearly identical aggregate savings.

\begin{figure}[htbp]
\centering
\includegraphics[width=0.85\textwidth]{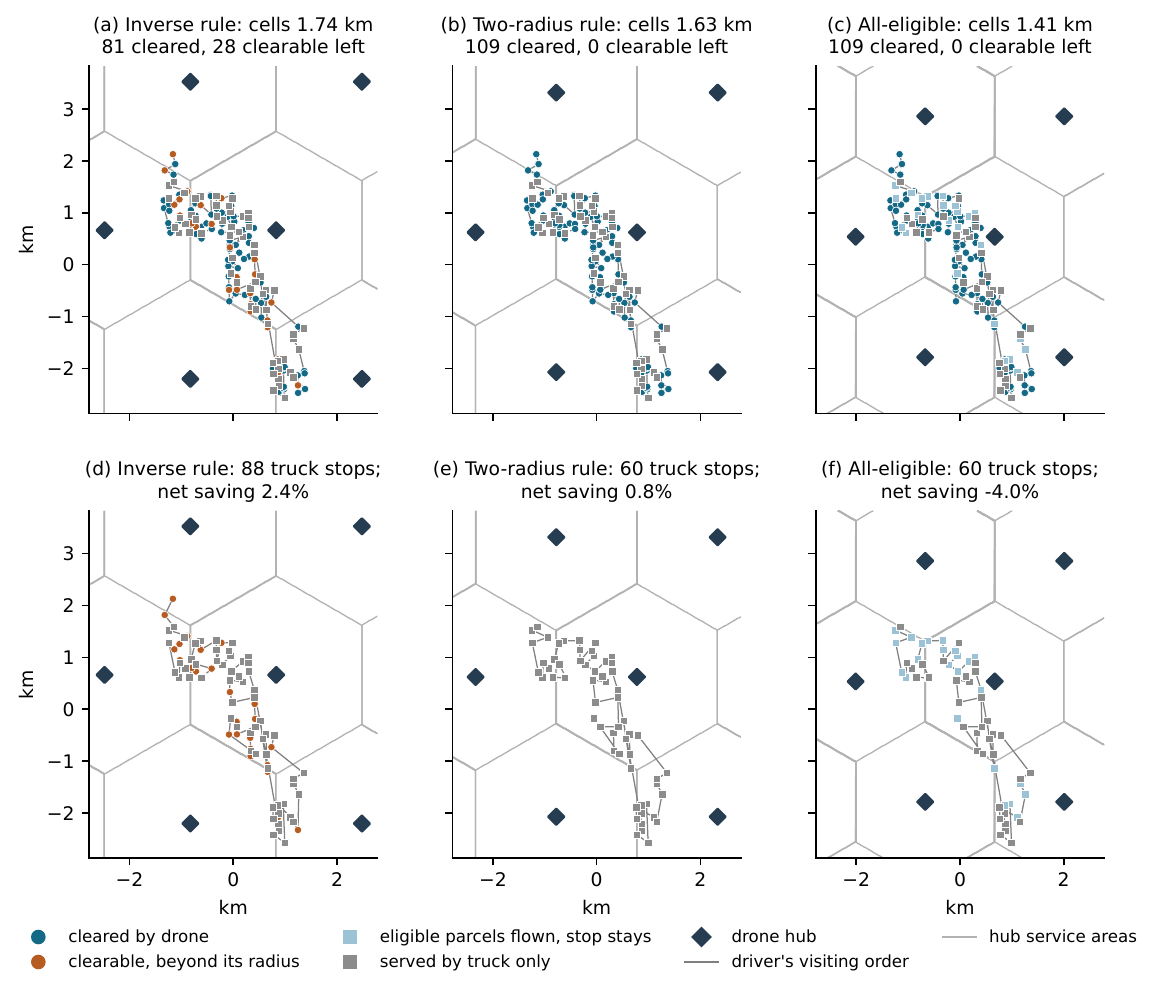}
\caption{Three policies on a Chicago route with 169 stops and 265 parcels, at 45~USD/h truck wage with route consolidation. Inverse-rule service flies 86 parcels, clears 81 stops, and saves 2.4\%; two-radius service flies 149 parcels, clears 109 stops, and saves 0.8\%; all-eligible service flies 194 parcels and increases cost by 4.0\%. Their cell radii are 1.74, 1.63, and 1.41~km, respectively. Top: original stop order; bottom: remaining stops. Lines join recorded coordinates; costs use historical travel times.}
\label{short:threepolicies}\label{fig:routemap}
\end{figure}

The Chicago route in Figure~\ref{short:threepolicies} illustrates
why flying fewer parcels can yield greater savings. Compared with
the inverse rule, the two-radius rule requires 63 additional flights
to eliminate 28 more truck stops. All-eligible service requires
another 45 flights without eliminating any additional stops.
The inverse rule achieves the lowest total cost because savings
in flight and hub costs outweigh the additional truck delivery costs.

\paragraph{Rules of thumb hold loosely on Amazon routes.}
We also validate the rules of thumb found in previous experiments on Amazon data.
At 45~USD/h truck wage, four metros contain zones where more than 5\% of clearable stops belong to classes assigned shorter radii. 
As Sec~\ref{short:sweep} result suggests, the inverse rule beats the two-radius rule by 0.21--0.45 points in Boston, Chicago, and Los Angeles. In Seattle the difference is below 0.01 points. At 65~USD/h, $I_M<1$ in every zone, the rule of thumb predicts that common radius is not enough anywhere.
The common-radius indeed saves less than the inverse rule in Austin, Chicago, Los Angeles, and Seattle, and it falls furthest behind where $I_M$ is lowest, in Chicago ($I_M$ of $-$0.15 to 0.15), by 2.45 points, and least where it is highest, in Los Angeles and Seattle (0.21 to 0.66), by 0.6 to 0.7 points. In Boston, however, it saves 0.48 points more than the inverse rule (Table~\ref{short:amazonreplay}).

\paragraph{Robustness to hub placement.}
The analytical model determines hub density but leaves individual
hub locations unspecified. To represent permanent hub locations,
we place hubs on a regular hexagonal grid at the planned density.
For each depot, we generate five random shifts and rotations of
the grid, retaining each configuration across all routes and
delivery days. We average the results over the five configurations.
At 45~USD/h with route consolidation, the policy ranking remains
unchanged, with the inverse rule achieving the largest savings
of 2.26\% across the five metropolitan areas.
We also test how to serve addresses near the corners of a hexagonal hub cell, which extend beyond the circular cell used in planning. Extending service for those classes to the flight limit changes inverse-rule savings by at most 0.01 percentage points across the replay comparisons.

\paragraph{Savings mostly come from fewer stops and less trips.}
Eliminating truck stops reduces local driving and service time.
Consolidating the remaining deliveries into fewer routes further
reduces travel to and from the depot.
At 45~USD/h, retaining all recorded depot trips turns the inverse
rule's 2.35\% saving into a 1.66\% cost increase.
At 65~USD/h, savings fall from 11.09\% to 4.40\%, indicating
that reduced depot travel accounts for approximately 60\% of
net savings. Supplementary Table~\ref{tab:replay} compares all
four policies under both depot-travel assumptions.

\subsubsection{When selective service matters and when drones enter}
\label{short:amazonconditions}

\begin{figure}[htbp]
\centering
\includegraphics[width=0.75\textwidth]{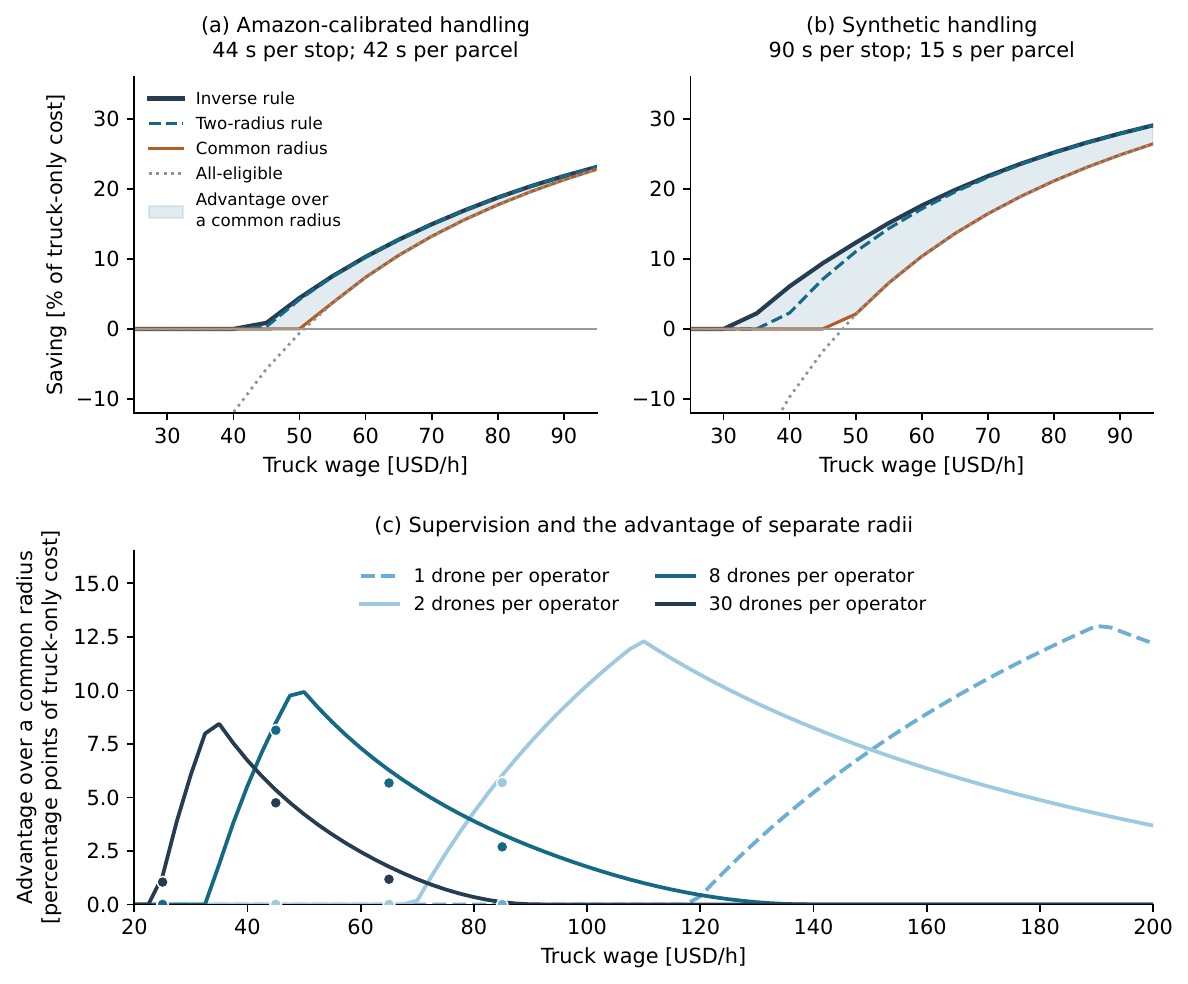}
\caption{How truck wages, handling times, and drone supervision
affect the benefits of selective drone coverage.
The upper panels show predicted savings relative to truck-only
delivery. Both use the Amazon address mix, eight drones per operator,
and a daily hub cost of 50~USD. Each policy optimizes its hub count.
Shading indicates the additional savings of the inverse rule over
the common-radius rule.
(a) Amazon-calibrated demand and handling times, with
32~parcels/km$^2$/day, 44~s per stop, and 42~s per parcel.
(b) A synthetic 50~km$^2$ district with 100~parcels/km$^2$/day,
90~s per stop, 15~s per parcel, and $\chi=0.72$.
(c) Effect of the number of drones per operator on the additional
savings from selective coverage. This experiment retains the
demand density and handling times in (b), with four fixed hubs
in 8~km$^2$ at 20~USD/day per hub.}
\label{fig:whenitmatters}
\label{fig:supervisiontent}
\end{figure}

The inverse rule's advantage over a common radius rises from 0.37 to 2.04 points and falls to 0.86 as wages rise from 35 to 45 to 65~USD/h. The two-radius rule shows the same pattern (0.00, 1.70, and 0.88 points). The finer analytical sweep places the inverse rule's peak advantage at 4.4 points near
50~USD/h, where common-radius service first pays (Figure~\ref{fig:whenitmatters}a). 

\paragraph{Why does the advantage peak near entry?}
As truck wages rise, flights that remove stops pay first. Selective coverage can enter
while a common radius still includes too many uneconomical flights to mixed addresses.
At higher wages these flights save enough truck time to pay as well, narrowing the
advantage. More fixed time per stop and less handling per parcel broaden this wage
range (Figure~\ref{fig:whenitmatters}b). The Amazon results thus reproduce the tent-shaped advantage of the proposed rules (Figure~\ref{fig:whenitmatters}c).
Costlier drone supervision shifts the peak toward higher truck wages. The modeled peaks occur near 35, 50, and 110~USD/h for 30, 8, and 2 drones per operator (Figure~\ref{fig:supervisiontent}c).

\paragraph{How well does the rule-out condition locate entry?}
Proposition~\ref{prop:entryradius} lets a planner rule out drones at low truck wages with a single-hub calculation. 
Although the rule-out and entry thresholds vary considerably across
the five metropolitan areas (37--51 and 38--56~USD/h, respectively),
the gap between them is only 1--5~USD/h within each metropolitan area (Table~\ref{tab:entrythresholds}).

\begin{table}[htbp]
\centering
\caption{Truck wage thresholds for drone entry (USD/h), with eight
drones per operator and a daily hub cost of 50~USD.}
\label{tab:entrythresholds}
\small
\begin{tabular}{@{}lccccc@{}}
\toprule
Threshold & Austin & Boston & Chicago & Los Angeles & Seattle \\
\midrule
Rule-out threshold    & 49 & 51 & 47 & 38 & 37 \\
Model entry threshold & 53 & 56 & 50 & 40 & 38 \\
\bottomrule
\end{tabular}
\end{table}

\begin{figure}[htbp]
\centering
\includegraphics[width=\textwidth]{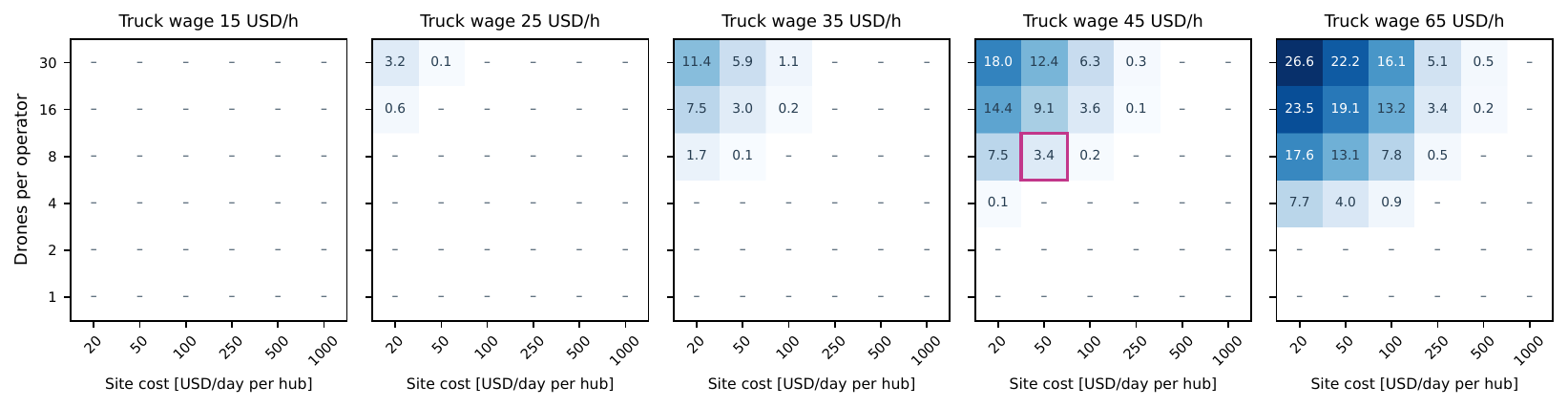}
\caption{When drones pay on the Amazon data. Inverse-rule savings in percent of truck-only cost, with all five metros planned zone by zone.
Each panel fixes the truck wage; rows vary drones per operator and columns
vary daily hub cost. A dash indicates no entry in any zone. The outlined
cell marks 45~USD/h, eight drones per operator, and 50~USD/day per hub.}
\label{fig:costsensitivity}
\end{figure}

\paragraph{How do drone supervision, hub costs, and truck wages affect savings?}
Higher truck wages make the driver time saved by drones more valuable.
With eight drones per operator and a daily cost of 50~USD per hub, predicted inverse-rule savings across the 13 zones rise from 0.07\% at a truck wage of 35~USD/h to 3.41\% at 45~USD/h and 13.07\% at 65~USD/h (Figure~\ref{fig:costsensitivity}). 
Higher hub costs can erase these gains.
At 45~USD/h and the same supervision level, daily hub costs of 20, 50, and 100~USD yield savings of 7.48, 3.41, and 0.20\%, respectively.
At 250~USD per hub, every zone chooses truck-only service. With only one or two drones per operator, no zone saves money by adding drones at any of the
truck wages or hub costs tested.

\paragraph{How parcel flying eligibility limits affect savings.}
The Small, Base, and Large eligibility scenarios allow progressively larger parcels to fly, with longest sides of 30, 40, and 60~cm and corresponding volume and mass limits
(Tables~\ref{tab:eligibilitylimits} and~\ref{tab:eligibilitysavings} in the supplement).
At truck wage 65~USD/h, the inverse rule saves 2.56\%, 13.07\%, and 21.41\% under Small, Base, and Large, compared with 1.61\%, 11.04\%, and 19.80\% for a common radius. 
Thus, broader eligibility substantially increases the overall benefit of drone delivery, but does not necessarily increase the additional benefit of selective service.

\subsubsection{Planning coverage once and assigning deliveries daily}
\label{short:amazondaily}

\begin{figure}[htbp]
\centering
\includegraphics[width=\textwidth]{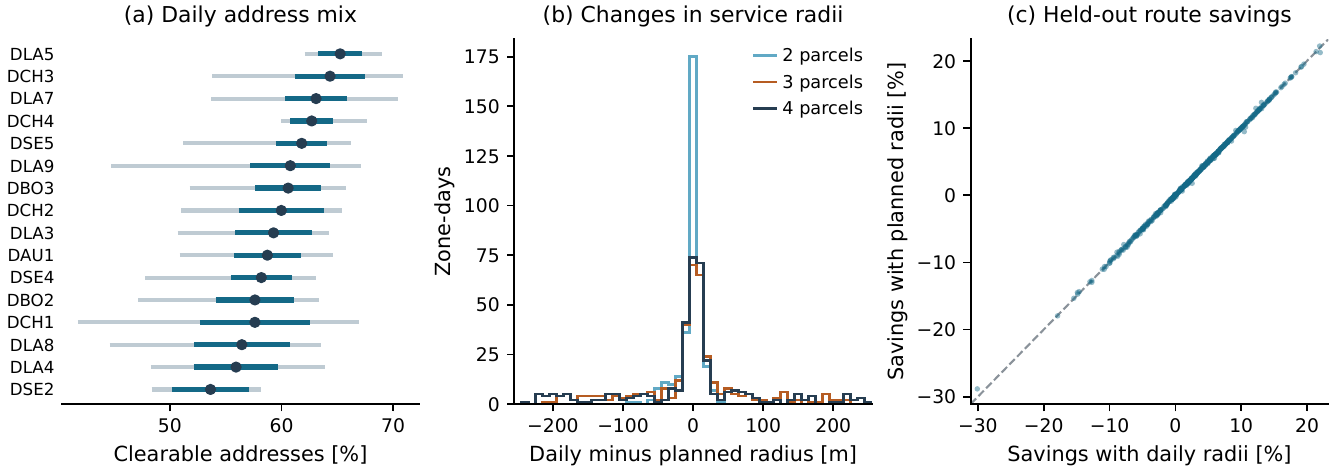}
\caption{Planned and daily re-optimized service radii on the Amazon data.
(a) Each dot shows the overall share of clearable addresses in one depot's
service area. Gray bars span the daily range. Blue bars extend one standard
deviation on either side of the dot. (b) Daily optimal radius minus planned
radius for three clearable address classes over 350 zone-days.
(c) Savings relative to truck-only cost on held-out routes with consolidation.
Each point represents one zone on one of its delivery days (562 observations).
The dashed line indicates equal savings.}
\label{fig:lmrrc_operation}
\end{figure}

We group sampled routes by depot and delivery date, yielding 556 daily
observations across 16 depot service areas. Figure~\ref{fig:lmrrc_operation}a
shows how the share of clearable addresses varies from day to day in each
area. After accounting for variation due to route sampling, both this share
and the average number of parcels per stop vary less within service areas
over time than across areas. The share of clearable addresses averages
1.8 percentage points above the local mean on Sundays and 1.3 points below
it on Fridays. We did not test separate dispatch policies by day of the week.

\paragraph{Daily radii re-optimization barely improve savings.}
We use each zone's average address mix to determine its hub count and
service radii. Holding the hub count fixed, we then re-optimize the radii
for each day's address mix. At 45~USD/h, the daily and planned radii
differ by at most 50~m in 78\% of comparisons for clearable addresses
with two to four parcels (Figure~\ref{fig:lmrrc_operation}b).
Daily re-optimization increases average savings by only 0.005 percentage
points at 45~USD/h (350 daily observations across eight zones) and
0.006 points at 65~USD/h (460 observations across eleven zones).

We next examine whether these findings hold on unseen Amazon routes.
We plan each zone's network using the address mix observed over 39 training
dates. At 45~USD/h with route consolidation, retaining the planned radii
on 2,421 held-out routes saves 3.03\% of truck-only cost, nearly matching
the 3.04\% achieved by daily re-optimization at the same hub counts.
The points cluster along the diagonal in Figure~\ref{fig:lmrrc_operation}c,
indicating close agreement even for individual zones and delivery days.

\section{Conclusion}\label{sec:conclusion}

This study shows how stop-level cost indivisibility couples parcel selection, service coverage, and hub-network sizing in urban hybrid truck--drone delivery. Extending classical spatial market-area theory to multi-parcel addresses, we establish that optimal deployment obeys the principle \emph{fly parcels to remove truck stops}: the \emph{inverse parcel-count rule} assigns wider service radii to clearable addresses requiring fewer sorties and a shorter base radius to non-clearable addresses. Under the conditions for optimal hub density, the longest radius---belonging to the clearable class with the fewest parcels---reaches the cell edge without gaps, while other address classes can remain selectively served near the hub. A closed-form cubic entry threshold further screens out unprofitable markets ex ante from truck-only inputs, and the simpler \emph{two-radius rule} retains the core stop-removal distinction while closely tracking the inverse rule whenever few clearable classes require shortened radii.

Moving from all-eligible to two-radius to inverse-rule designs reveals a counterintuitive ``cherry-picking'' effect: concentrating flights on high-yield stops lowers total cost while flying fewer parcels from fewer hubs with larger service cells. Across synthetic sweeps, six city street networks, and historical Amazon routes, both proposed rules consistently outperform uniform-coverage baselines. The advantage of selective coverage is ``tent-shaped,'' peaking near the drone entry threshold---especially where fixed stop time is large relative to per-parcel handling---and narrowing at higher truck wages once even flights to non-clearable addresses become economical.

These results yield clear practical guidance for last-mile carriers. First, realizing savings depends on consolidating residual deliveries into fewer truck routes to cut depot travel. Second, strategic hub planning can be decoupled from daily dispatch, as static radii calibrated from historical address mixes perform nearly as well as radii re-optimized each day. Third, economic viability hinges on truck wages, multi-drone supervision, and daily hub costs, making higher supervision ratios and low-cost or shared hub sites critical in moderate-density markets. Future research could extend this stop-aware framework to account for day-to-day demand volatility, weather- and airspace-driven flight unavailability, multi-parcel drone payloads, and integrated operational truck routing and sortie scheduling.

\bibliographystyle{plainnat}
\bibliography{references}

\clearpage
\appendix
\renewcommand{\thesection}{\Alph{section}}
\renewcommand{\thesubsection}{\Alph{section}.\arabic{subsection}}
\makeatletter
\renewcommand{\@seccntformat}[1]{%
  \ifcsname prefix@#1\endcsname\csname prefix@#1\endcsname
  \else\csname the#1\endcsname\quad\fi}
\newcommand\prefix@section{Appendix~\thesection.\ }
\makeatother
\numberwithin{equation}{section}
\numberwithin{figure}{section}
\numberwithin{table}{section}
\numberwithin{algorithm}{section}

\section{Proofs of the main results}\label{app:proofs}

\subsection{Proof of Proposition~\ref{prop:ordering}}\label{app:proof:ordering}

\begin{proof}
An optimum exists, because the cost is continuous and the feasible set is compact. For~(a),
take an optimal coverage and suppose clearable classes have $n_i<n_j$ and $a_i<a_j$. 
For small $\epsilon>0$, raise $a_i$ by $\epsilon/e_i$ and lower $a_j$ by $\epsilon/e_j$. 
The flown share $\phi$ is unchanged, so fixed sortie cost \(d_0\phi\) and replenishment costs are unchanged. 
The remaining stop share $q$ changes by $-f_i\epsilon/e_i+f_j\epsilon/e_j=-\epsilon\sigma(1/n_i-1/n_j)<0$,
since $f_h/e_h=\sigma/n_h$ for a clearable class, so handling time falls. 

Recall from Eq.~\eqref{eq:flight} that $Z(a)=\sum_h e_h a_h^{3/2}$. 
The exchange changes $Z(a)$ by $\tfrac32\epsilon(\sqrt{a_i}-\sqrt{a_j})+O(\epsilon^2)<0$: the moved parcels now
fly within the smaller radius. So the flight cost $b_{D,\rho}=\beta_D\bar L_\rho Z$
falls. With $\phi$ unchanged, the workload $w_\rho=s_D\phi+t_{D,\rho}$ also falls, so the
capacity limit, Eq.~\eqref{eq:site}, still holds. The range limit holds too,
since $a_i+\epsilon/e_i<a_j\le\bar a_\rho$ for small $\epsilon$. 

To compare local driving, use the integral definition of $p(a)$ in
Eq.~\eqref{eq:local}, which applies to any ordering of the coverages.
The class shares $f_h$ stay fixed. Only two parts of the cell change:
class $i$ gains an inner ring of area fraction $\epsilon/e_i$, and class
$j$ loses an outer ring of area fraction $\epsilon/e_j$. Choose $\epsilon$
small enough that the rings are disjoint and neither contains another
coverage boundary in its interior.

In the inner ring, the classes already served before the exchange are those
whose coverage extends beyond $a_i$. The cleared share there therefore rises
from $S_{\rm in}=\sum_{h\in\mathcal C:\,a_h>a_i}f_h$ to $S_{\rm in}+f_i$.
In the outer ring, every clearable class whose coverage reaches $a_j$ is
initially served, including $j$ itself. The cleared share there falls from
$S_{\rm out}=\sum_{h\in\mathcal C:\,a_h\ge a_j}f_h$ to $S_{\rm out}-f_j$.
Weighting the change in the integrand by each ring's area fraction gives
\[
\begin{aligned}
 \Delta p={}&-\frac{\epsilon}{e_i}
   \bigl(\sqrt{1-S_{\rm in}}-\sqrt{1-S_{\rm in}-f_i}\bigr)\\
 &+\frac{\epsilon}{e_j}
   \bigl(\sqrt{1-S_{\rm out}+f_j}-\sqrt{1-S_{\rm out}}\bigr).
\end{aligned}
\]
The first term measures driving saved in the inner ring and the second
measures driving added in the outer ring. Class $i$ is initially served in
neither ring, so the remaining stop share in each is at least $f_i>0$.
By concavity of the square root,
$\sqrt{x}-\sqrt{x-f}\ge f/(2\sqrt{x})$ and
$\sqrt{x+f}-\sqrt{x}\le f/(2\sqrt{x})$. Since $f_h/e_h=\sigma/n_h$ for
clearable classes, these inequalities give
\[
 \Delta p\le \frac{\epsilon\sigma}{2}
 \left(\frac{1}{n_j\sqrt{1-S_{\rm out}}}
       -\frac{1}{n_i\sqrt{1-S_{\rm in}}}\right)<0.
\]
The strict inequality follows because $n_i<n_j$ and every class that
reaches the outer ring also reaches the inner ring, so
$S_{\rm in}\ge S_{\rm out}$. 

Hence neither tour limit in Eq.~\eqref{eq:ground} increases, and total cost falls strictly, a
contradiction. Part~(b) is the same exchange with a class $o$ that removes no
stops and does not enter $p$. On the ordering of Eq.~\eqref{eq:localcone}, $p$
is linear, $G_T$ and $\mathcal R_\rho$ are maxima of affine functions, the flight
cost is strictly convex because $a^{3/2}$ is strictly convex and $e_j>0$, and
the workload constraint is convex. Strict convexity in the coverages of classes with eligible
parcels makes the optimum unique in them.
\end{proof}

\subsection{Proof of Proposition~\ref{prop:cutoffs}}\label{app:proof:cutoffs}

\begin{proof}
\emph{Step 1: the problem.} By Proposition~\ref{prop:ordering}, the optimum solves
the convex program on the ordering of Eq.~\eqref{eq:localcone}. Choose the
coverages $a_j$ to minimize
\[
 G_\rho(a)=G_T(a)+d_0\phi(a)+b_{D,\rho}(a)+H_\rho+\mathcal R_\rho(\phi(a))
\]
subject to the constraints below. Here $a_{\rm prev}$ and $a_{\rm next}$ are the
coverages of the classes just before and just after class~$j$ in the parcel-count
order of the clearable classes, so that $a_{j_1}\ge a_{j_2}\ge\cdots$.
\begin{center}\small
\begin{tabular}{@{}lll@{}}
\toprule
Constraint & & Multiplier\\
\midrule
Fleet capacity & $w_\rho(a)\le W_\rho$ & $\nu$\\
Lower bound & $a_j\ge0$, written $-a_j\le0$ & $\xi_j$\\
Upper bound & $a_j-\bar a_\rho\le0$ & $\zeta_j$\\
Order with the class before $j$ & $a_j-a_{\rm prev}\le0$ & $y_j^-$\\
Order with the class after $j$ & $a_{\rm next}-a_j\le0$ & $y_j^+$\\
\bottomrule
\end{tabular}
\end{center}
Every multiplier is nonnegative and is zero unless its constraint binds, and
$y_j^-$ or $y_j^+$ is zero where there is no such neighbor. The constraint between
two neighboring classes is a single constraint listed once for each of them, so
if class $j'$ follows class $j$, then $y_j^+=y_{j'}^-$.

\emph{Step 2: the Lagrangian.} The Lagrangian is the cost plus each multiplier
times its constraint:
\[
 \mathcal L=G_\rho(a)+\nu\bigl(w_\rho(a)-W_\rho\bigr)-\sum_j\xi_ja_j
 +\sum_j\zeta_j(a_j-\bar a_\rho)+\sum_jy_j^+(a_{\rm next}-a_j),
\]
where the last sum runs over the classes that have a next class. Setting
$\partial\mathcal L/\partial a_j=0$ gives Eq.~\eqref{eq:kkt} below. The last four
terms of that equation come directly from the constraints: $-\xi_j$, $+\zeta_j$,
$+y_j^-$, and $-y_j^+$. For example, $a_j$ enters the constraint with its next
class with a minus sign, which gives $-y_j^+$, and it enters the constraint with
its previous class with a plus sign, which gives $+y_j^-$.

\emph{Step 3: differentiate each term.} Two building blocks are needed. The
flown share is $\phi=\sum_je_ja_j$, and $Z=\sum_je_ja_j^{3/2}$ by
Eq.~\eqref{eq:flight}, so
\[
 \partial_{a_j}\phi=e_j,\qquad
 \partial_{a_j}Z=\frac32e_j\sqrt{a_j}.
\]
Every cost term therefore carries the factor $e_j$: raising $a_j$ moves
class~$j$'s parcels, a share $e_j$ of all parcels, to drones. The derivatives are:
\begin{center}\small
\begin{tabular}{@{}ll@{}}
\toprule
Term & Derivative with respect to $a_j$\\
\midrule
$G_T$ & $-e_jB_j$ (Step 4)\\
$d_0\phi$ & $e_jd_0$\\
$b_{D,\rho}=\beta_D\bar L_\rho Z$ & $e_j\frac32\beta_D\bar L_\rho\sqrt{a_j}$\\
$H_\rho$ & $0$, because it does not depend on $a$\\
$\mathcal R_\rho=\max\{J_\rho-l_\rho\phi,0\}$ & $-e_j\iota l_\rho$\\
$\nu w_\rho=\nu s_D\phi+\nu\bar L_\rho Z/v_D$ & $e_j\nu s_D+e_j\frac32(\nu/v_D)\bar L_\rho\sqrt{a_j}$\\
\bottomrule
\end{tabular}
\end{center}
For $\mathcal R_\rho$, defined in Eq.~\eqref{eq:replenishment}, $\iota=1$ if
hub-to-hub driving remains and $\iota=0$ if none does. Since $G_T$ and
$\mathcal R_\rho$ are maxima, at a tie these derivatives are subgradients. 

\emph{Step 4: the truck term.} Handling time $h$ is defined in
Eq.~\eqref{eq:handling}, and $q=1-\sum_{j\in\mathcal C}f_ja_j$ in
Eq.~\eqref{eq:remaining}. Local distance $p$ is defined in Eq.~\eqref{eq:local},
and on this ordering it takes the linear form of Eq.~\eqref{eq:localcone}. Their
derivatives are
\[
 \partial_{a_j}h=-s_pe_j-\frac{s_Tf_j}{\sigma}\mathbf 1[j\in\mathcal C],\qquad
 \partial_{a_j}p=-c_j\mathbf 1[j\in\mathcal C].
\]
Take a clearable class~$j$. From
$G_T=\hat\gamma_Th+\hat\beta_T\bar\lambda p+\theta(L_S\beta_T/C)(1-\phi)$ in
Eq.~\eqref{eq:effectiverates},
\[
 \partial_{a_j}G_T=-\hat\gamma_T\left(s_pe_j+\frac{s_Tf_j}{\sigma}\right)
 -\hat\beta_T\bar\lambda c_j-\theta\frac{L_S\beta_T}{C}e_j.
\]
Two identities pull out $e_j$. First, $f_j/\sigma=e_j/n_j$, because
$e_j=f_jn_j/\sigma$ for a clearable class. Second, $\bar\lambda c_j=e_j\psi_j/n_j$,
because $\psi_j=\bar dc_j/f_j$ by Eq.~\eqref{eq:stopvalue} and
$\bar d=\bar\lambda\sigma$ by Eq.~\eqref{eq:localbase}, so that
\[
 \frac{e_j\psi_j}{n_j}=\frac{1}{n_j}\cdot\frac{f_jn_j}{\sigma}\cdot
 \frac{\bar\lambda\sigma c_j}{f_j}=\bar\lambda c_j.
\]
Then, by Eqs.~\eqref{eq:mixedsaving}, \eqref{eq:stopvalue},
and~\eqref{eq:fullysaving},
\[
 \partial_{a_j}G_T=-e_j\left[\hat\gamma_Ts_p+\theta\frac{L_S\beta_T}{C}
 +\frac{\hat\gamma_Ts_T+\hat\beta_T\psi_j}{n_j}\right]
 =-e_j\left[B_M+\frac{V_j}{n_j}\right]=-e_jB_j.
\]
For a non-clearable class $j\in\mathcal O$, the stop and local-driving
terms are absent, so $\partial_{a_j}G_T=-e_jB_M$ and $B_j=B_M$.

\emph{Step 5: add everything up.} Summing the derivatives of Step~3, collecting
$e_j$, and adding the multiplier terms of Step~2 gives the Karush--Kuhn--Tucker
condition in Eq.~\eqref{eq:kkt}. Eq.~\eqref{eq:slackness} states that a
multiplier is zero unless its constraint binds:
\begin{align}
 e_j\left[-B_j+d_0-\iota l_\rho+\nu s_D+
       \frac32(\beta_D+\nu/v_D)\bar L_\rho\sqrt{a_j}\right]
       -\xi_j+\zeta_j+y_j^--y_j^+&=0,\label{eq:kkt}\\
 \nu(w_\rho-W_\rho)=0,\qquad \xi_j a_j=0,\qquad
 \zeta_j(a_j-\bar a_\rho)&=0.\label{eq:slackness}
\end{align}
A small coverage vector with strictly decreasing entries lies in the interior of
the feasible set with slack workload, so Slater's condition holds and, by
convexity, these conditions are necessary and sufficient.

\emph{Step 6: from Eq.~\eqref{eq:kkt} to the rule.} The rule of
Eq.~\eqref{eq:ruleplain} compares what one more flight costs with the truck work
it saves. The flight costs $D+K\ell$ and saves $B_M+V/n$. Flying is worthwhile
until the two are equal, which gives $\ell(n)=\ell_0+V/(nK)$. Check against Eq.~\eqref{eq:marginaldrone}, we can see that the bracket in
Eq.~\eqref{eq:kkt} has the same pieces under other names:
\begin{center}\small
\begin{tabular}{@{}lll@{}}
\toprule
Part of the bracket & Name in the rule & Meaning\\
\midrule
$d_0-\iota l_\rho+\nu s_D$ & $D$ & cost of a flight that does not depend on distance\\
$\frac32(\beta_D+\nu/v_D)\bar L_\rho\sqrt{a_j}$ & $K\ell$ & cost that grows with distance\\
$-B_j$ & $-(B_M+V/n)$ & truck saving\\
\bottomrule
\end{tabular}
\end{center}
The first row is $D_\rho$ by Eq.~\eqref{eq:marginaldrone}. In the second row,
$\sqrt{a_j}=\sqrt{\pi\rho}\,\ell_j$ and $\bar L_\rho\sqrt{\pi\rho}=4\tau_D/3$ by Eq.~\eqref{eq:flight}, so
the term equals $2\tau_D(\beta_D+\nu/v_D)\ell_j=K_\rho\ell_j$. In the third row,
$B_j=B_M+V_j/n_j$ for $j\in\mathcal C$ by Eq.~\eqref{eq:fullysaving}, and
$B_j=B_M$ for $j\in\mathcal O$. So the bracket is simply
\[
 \text{flight cost}-\text{truck saving}=D_\rho+K_\rho\ell_j-B_j,
\]
the net cost per parcel moved, and Eq.~\eqref{eq:kkt} reads
\begin{equation}
 e_j\left[D_\rho+K_\rho\ell_j-B_j\right]-\xi_j+\zeta_j+y_j^--y_j^+=0.
 \label{eq:kktrule}
\end{equation}
When no constraint binds on class~$j$, its multipliers are zero, so $e_j$ cancels
and the bracket is zero. For a clearable class, solving for the radius gives
\[
 \ell_j=\frac{B_M-D_\rho}{K_\rho}+\frac{V_j}{n_jK_\rho},
\]
which is Eq.~\eqref{eq:ruleplain}. The factor $e_j$ remains, as a weight, only
when classes pool. For a class whose ordering constraints are slack,
$y_j^-=y_j^+=0$, and the bracket vanishes at an cell-interior radius, is
nonnegative at zero coverage, and is nonpositive at the upper bound, which
gives Eqs.~\eqref{eq:baseradius}--\eqref{eq:cutoffs}. Subtracting two interior
conditions gives Eq.~\eqref{eq:radiusgap}.

For a pooled group $\Gamma$ with interior radius $\ell_\Gamma$, every class in $\Gamma$ has $\ell_j=\ell_\Gamma$ and $\xi_j=\zeta_j=0$. 
Sum Eq.~\eqref{eq:kktrule} over $\Gamma$. Each ordering
constraint inside the group appears in two consecutive conditions, once as
$y_j^+$ and once as $y_{j'}^-$ for the next class $j'$, so it cancels; the
constraints linking $\Gamma$ to its neighbors are slack, so their multipliers are
zero. With $B_j=B_M+V_j/n_j$, what remains is
\[
 \sum_{j\in\Gamma}e_j\left[D_\rho+K_\rho\ell_\Gamma-B_M-\frac{V_j}{n_j}\right]=0,
 \quad\text{that is,}\quad
 (D_\rho+K_\rho\ell_\Gamma-B_M)\sum_{j\in\Gamma}e_j=\sum_{j\in\Gamma}e_j\frac{V_j}{n_j}.
\]
Dividing by $K_\rho\sum_{j\in\Gamma}e_j$ gives Eq.~\eqref{eq:pooled}.
\end{proof}

\subsection{Proof of Proposition~\ref{prop:fullcoverage}}\label{app:proof:fullcoverage}

\begin{proof} If the longest radius stops short of the cell edge, the disks leave
gaps between hubs (Figure~\ref{fig:fullcoverage}a). More hubs then fit into those
gaps with every radius unchanged. Each hub saves as much as before, so the saving
grows in proportion to the hub count, while restocking between hubs grows only with
its square root. A denser network therefore saves more, so an optimal design can
have no gaps. The steps below make this exact.

\emph{Step 1: add hubs.} Suppose \(\max_j a_j^*<1\). Increase hub density from \(\rho^*\) to \(\Omega\rho^*\), keeping each service radius \(\ell_j^*\) fixed. The area served by each hub for class \(j\) remains \(\pi(\ell_j^*)^2\), while the cell area falls from \(1/\rho^*\) to \(1/(\Omega\rho^*)\). The fraction of the cell served for class \(j\) therefore rises from \(a_j^*\) to \(\Omega a_j^*\). Since every original fraction is below one, we can choose \(\Omega>1\) close enough to one that every service disk still fits within the smaller cell.

\emph{Step 2: the new design is feasible.} Step~1 ensures that the new
coverages remain below one, and keeping the service radii fixed preserves
the flight-range limit. Thus the bounds in Eq.~\eqref{eq:range} remain satisfied. 
Under uniform demand, unchanged radii imply unchanged workload per hub. Each additional hub provides the same fleet
capacity, so total drone workload and available fleet-hours both increase
by the factor $\Omega$, leaving fleet utilization unchanged and preserving
the fleet-capacity constraint in Eq.~\eqref{eq:site}.

\emph{Step 3: how each term changes.} The net saving is $G_0-G_\rho(a)$, with
$G_\rho(a)$ from Eq.~\eqref{eq:objective}. Its terms change as follows.
\begin{itemize}
\item The flown share $\phi=\sum_je_ja_j$ scales by $\Omega$, and so does the sortie
cost $d_0\phi$.
\item The hub cost $H_\rho=c_H\rho/\delta$, Eq.~\eqref{eq:fixed}, scales by $\Omega$,
because it is proportional to $\rho$.
\item The flight cost $b_{D,\rho}=\beta_D\bar L_\rho Z$, Eq.~\eqref{eq:flightcost}, scales by
$\Omega$, since $\bar L_\rho$ scales by $1/\sqrt\Omega$ and $Z$ by $\Omega^{3/2}$.
\item The truck saving, $G_0-G_T(a)$, scales by $\Omega$. Here $G_0=G_T(0)$ is the truck-only cost and
$G_T(a)$ the truck cost that remains at coverage $a$, so $G_0-G_T(a)$ is the truck cost
that drones save. $G_0$ does not change; $G_T$ falls as more parcels fly. To see that
the saving scales, note that on this ordering $p$ is linear in the coverages,
Eq.~\eqref{eq:localcone}, so $G_T$ is affine wherever the same term of the maximum in
Eq.~\eqref{eq:ground} is the larger one. That set is convex. It contains the
truck-only point and, because there is no tie, the design and the coverages just
beyond it, so it contains the segment between them. On that segment the saving
$G_0-G_T$ is linear in the coverages and zero at $a=0$, so multiplying every $a_j$ by
$\Omega$ multiplies the saving by $\Omega$: each hub removes the same truck work, and
there are $\Omega$ times as many hubs.
\item Restocking between hubs, $\mathcal R_\rho(\phi)=\max\{J_\rho-l_\rho\phi,0\}$,
Eq.~\eqref{eq:replenishment}, scales by $\sqrt\Omega$, since $J_\rho$ scales by
$\sqrt\Omega$, $l_\rho$ by $1/\sqrt\Omega$, and $\phi$ by $\Omega$.
\end{itemize}

\emph{Step 4: a denser network saves more.} Let $\mathcal A$ be the net saving at
$\rho^*$ before restocking between hubs, and $\mathcal R\ge0$ that restocking term.
By Step~3, the net saving at density $\Omega\rho^*$ is
$\Omega\mathcal A-\sqrt\Omega\,\mathcal R$. At $\Omega=1$, the original design
yields positive net savings, $\mathcal A-\mathcal R>0$. Increasing hub density
slightly raises these savings because
\[
 \left.\frac{d}{d\Omega}
 \left(\Omega\mathcal A-\sqrt{\Omega}\,\mathcal R\right)\right|_{\Omega=1}
 =(\mathcal A-\mathcal R)+\frac{\mathcal R}{2}>0.
\]
Thus, the original design cannot be optimal if its longest radius falls short
of the cell edge. This contradiction establishes $\max_ja_j^*=1$. By Proposition~\ref{prop:ordering}, the clearable class with the fewest parcels has the longest radius, which gives~(b).
\end{proof}

\subsection{Proof of Proposition~\ref{prop:entryradius}}\label{app:proof:entryradius}

\begin{proof}
\emph{Step 1: bound the truck savings.}
For a given design, the net saving per original parcel is
\begin{equation}
 G_0-G_\rho(a)=\Bigl\{\bigl[G_0-G_T(a)\bigr]-d_0\phi(a)-b_{D,\rho}(a)\Bigr\}
                -H_\rho-\mathcal R_\rho(\phi(a)).
 \tag{*}\label{eq:entrydecomposition}
\end{equation}
The term in braces is the truck delivery cost saved, less the cost of drone flights and of supplying their parcels from the depot. 
The remaining costs are the hub site cost $H_\rho$ and travel between hubs, $\mathcal R_\rho(\phi(a))$. 
The latter depends on hub spacing and on the total volume flown across all classes. 
Omitting this nonnegative cost allows us to bound each class's contribution separately, without choosing a hub density.

Write $G_T^{(\theta)}(a)$ for the truck cost obtained from Eq.~\eqref{eq:ground} by using the load count
($\theta=1$) or the hours count ($\theta=0$). Collecting terms with the
rates in Eq.~\eqref{eq:effectiverates} gives
\[
 G_T^{(\theta)}(a)=\hat\gamma_T h(a)+\hat\beta_T\bar\lambda p(a)
       +\theta\frac{L_S\beta_T}{C}(1-\phi(a)).
\]
Hold $\theta$ fixed when subtracting the cost at $a$ from the cost at zero
coverage. By Eqs.~\eqref{eq:remaining} and~\eqref{eq:handling},
$h(0)-h(a)=s_p\phi(a)+(s_T/\sigma)\sum_{j\in\mathcal C}f_ja_j$.
On the parcel-count ordering, $p(0)-p(a)=\sum_{j\in\mathcal C}c_ja_j$.
Substitution gives
\[
\begin{aligned}
 G_T^{(\theta)}(0)-G_T^{(\theta)}(a)
 &=\underbrace{\left(\hat\gamma_T s_p+\theta L_S\beta_T/C\right)}_{B_M(\theta)}
       \sum_j e_ja_j
   +\sum_{j\in\mathcal C}a_j
      \left(\hat\gamma_T s_T f_j/\sigma+\hat\beta_T\bar\lambda c_j\right)\\
 &=\sum_j e_ja_j B_M(\theta)
   +\sum_{j\in\mathcal C}e_ja_j\frac{V_j(\theta)}{n_j}
 =\sum_j e_ja_j B_j(\theta).
\end{aligned}
\]
The second line uses $f_j/\sigma=e_j/n_j$ for a clearable class and
$\bar\lambda c_j=e_j\psi_j/n_j$, since $\psi_j=\bar d c_j/f_j$ and
$\bar d=\sigma\bar\lambda$ (Eq.~\eqref{eq:localbase}). 
Thus every flown parcel earns $B_M(\theta)$, and parcels at a clearable address share the additional stop saving $V_j(\theta)$.

The truck saving per flown parcel, $B_j$ in Eqs.~\eqref{eq:mixedsaving} and~\eqref{eq:fullysaving}, depends on $\theta$, which
records whether load ($\theta=1$) or hours ($\theta=0$) set the number of tours. 
The value of $\theta$ at the optimum is known only once the design is known. To screen
entry before any design exists, we fix $\theta$ at its truck-only value. With no
drones, $\phi=0$, $p=1$, and $h=s_T/\sigma+s_p$, so Eq.~\eqref{eq:ground} gives
\[
 \theta^0=\begin{cases}
 1 & \text{if }\dfrac1C>\dfrac{s_T/\sigma+s_p+\bar\lambda/v_T}{\tilde H},\\[6pt]
 0 & \text{otherwise.}
 \end{cases}
\]
Write $B_j(\theta)$ for $B_j$ at a given $\theta$, and let $B_j^0=B_j(\theta^0)$;
likewise $B_M^0$ and $V_j^0$ are $B_M$ and $V_j$ at $\theta=\theta^0$. These need only
truck inputs. If the same term of the maximum applies with and without drones, then
$\theta^0=\theta$ and $B_j^0=B_j$. 

The exact truck saving needs the right $\theta$ along the way from truck-only delivery to the design, 
because the term of the maximum in Eq.~\eqref{eq:ground} can switch partway. 
If it does not switch, a single $\theta$ gives the exact saving. Before any design exists, we know only $\theta^0$. To see what
it gives, note that the number of tours is the larger of two counts, so it cannot
fall below either one:
\[
 \text{tours}=\max\{\text{load tours},\ \text{hours tours}\}.
\]
Say load is the larger count under truck-only delivery, so $\theta^0=1$. Tours start
at the load count and afterward cannot be below it, so
\[
 \text{tours saved}=\text{tours before}-\text{tours after}
 \le\text{load tours before}-\text{load tours after}.
\]
Tours saved therefore cannot exceed the drop in the load count, and that drop is
what $B_j(\theta^0)$ prices. Using $\theta^0$ thus gives an upper bound on the saving: exact
if no switch happens, and an overestimate if one does, because parcels removed after
a switch save less. Hence we have:
\begin{equation}
G_0-G_T(a)
 \le\sum_je_jB_j(\theta^0)\,a_j
 \label{eq:savingbounds}
\end{equation}

To convert the term in braces in Eq.~\eqref{eq:entrydecomposition} from savings per original parcel to daily savings per hub, multiply by
$\delta/\rho$, the daily number of original parcels per hub. 
Substituting Eq.~\eqref{eq:savingbounds} and $a_j=\pi\rho\ell_j^2$ gives the per-hub savings upper bound $\Pi(\ell)$:
\begin{equation}
 \Pi(\ell)=\pi\delta\sum_j e_j g_j(\ell_j),\qquad
 g_j(\ell)=(B_j^0-d_0)\ell^2-\tfrac23 K_0\ell^3.
 \label{eq:hubgain}
\end{equation}
Here $B_j^0-d_0$ is the class's cost margin before distance-dependent flight
costs, and $K_0=2\tau_D\beta_D$ is the flight cost per kilometer of
hub-to-address distance. Since $g_j'(\ell)=2\ell(B_j^0-d_0-K_0\ell)$, the
radius that maximizes the contribution of class $j$ within the flight limit is
\[
 \ell_j^\circ=\min\{\ell_R,(B_j^0-d_0)_+/K_0\},\qquad x_+=\max\{x,0\}.
\]
Maximizing each class's contribution separately gives the upper bound
$\Pi^\circ=\Pi(\ell^\circ)$. When the flight limit does not bind,
\[
 g_j(\ell_j^\circ)=\frac{(B_j^0-d_0)_+^3}{3K_0^2}.
\]

\emph{Step 2: the net saving at one density.} Take a density $\rho$ and radii on the
parcel-count ordering, we have:
\begin{equation}
 G_0-G_\rho(a)\le\frac\rho\delta\bigl[\Pi(\ell)-c_H\bigr]-\mathcal R_\rho(\phi(a)).
 \label{eq:netbound}
\end{equation}

\emph{Step 3: part~(a).} By Proposition~\ref{prop:ordering}, the optimum at any density
lies on this ordering, so Eq.~\eqref{eq:netbound} applies to it. Since
$\mathcal R_\rho\ge0$ and $\Pi(\ell)\le\Pi^\circ$ for radii within range,
$\Pi^\circ\le c_H$ implies $G_0-G_\rho(a)\le0$. The flight-limit cap can only
lower each $g_j(\ell_j^\circ)$ below $(B_j^0-d_0)_+^3/(3K_0^2)$. Hence
Eq.~\eqref{eq:cubelaw} implies $\Pi^\circ\le c_H$ and rules out any reduction
in total cost.

\emph{Step 4: part~(b).} $B_M^0\le d_0$ makes the mixed class's economic radius zero, so
only the clearable class contributes to $\Pi^\circ$. If $B_F^0\le d_0$, its
economic radius is zero too, so $\Pi^\circ=0\le c_H$, part~(a) rules out drones, and
Eq.~\eqref{eq:entryradius} holds. Otherwise, with the flight-limit cap slack,
$\ell_F^\circ=(B_F^0-d_0)/K_0$ and $\Pi^\circ=\tfrac13\pi\delta e_FK_0\ell_F^{\circ3}$.
The rule-out condition $\Pi^\circ\le c_H$ is then equivalent to
$\ell_F^{\circ3}\le3c_H/(\pi\delta e_FK_0)=\ell_e^3$, which gives
Eq.~\eqref{eq:entryradius}.
\end{proof}

\clearpage
\section{Algorithms for drone service design}\label{app:technical}

\begin{algorithm}[htbp]
\caption{Optimal radii for a fixed drone network}\label{alg:radii}
\small

\begin{algorithmic}[1]
\Require Address classes $(f_j,n_j,k_j)$, truck and drone inputs, and fixed hub density $\rho$ for one planning zone
\Ensure base radius $\ell_0^*$, clearable-class radii $\ell_j^*$, subgradient weights $\theta,\iota$, multiplier $\nu$
\Function{Radii}{$\theta,\iota,\nu$}
 \State Compute $B_M$, $V_j$, $D_\rho$, $K_\rho$ from $\theta,\iota,\nu$
 \Comment{Eqs.~\eqref{eq:effectiverates}--\eqref{eq:stopvalue}, \eqref{eq:marginaldrone}}
 \State $\ell_0^*\gets\min\{\bar\ell_\rho,\max\{0,(B_M-D_\rho)/K_\rho\}\}$
 \label{alg:base}\Comment{Eq.~\eqref{eq:baseradius}}
 \State List the clearable classes in parcel-count order; make each a group
 $\Gamma=\{j\}$ with radius $r_\Gamma\gets(B_M-D_\rho)/K_\rho+V_j/(n_jK_\rho)$
 \label{alg:alone}
 \While{some group $\Gamma$ has $r_\Gamma>r_{\Gamma'}$ for the group $\Gamma'$ just before it}
  \State Merge $\Gamma'$ and $\Gamma$ into one group $\Gamma''$; \label{alg:while}
  $r_{\Gamma''}\gets(B_M-D_\rho)/K_\rho+\bar V_{\Gamma''}/K_\rho$ \Comment{Eq.~\eqref{eq:pooled}}
 \EndWhile
 \State $\ell_j^*\gets\min\{\bar\ell_\rho,\max\{0,r_\Gamma\}\}$ for every class $j$ in
 every group $\Gamma$ \label{alg:cap}
 \State \Return the radii
\EndFunction

\State
\Function{FindBranchWeight}{$g$} \Comment{Find the weight consistent with the active cost branch; $g(m)$ returns $\text{slack}$ and $\text{results}$}
 \State $\text{slack}_1$, $\text{results}_1$ $\gets g(1)$ \Comment{slack falls as $m$ rises, so $\text{slack}_1\le\text{slack}_0$}
 \State \textbf{if} $\text{slack}_1\ge0$ \textbf{then return} $1$, $\text{results}_1$
 \State $\text{slack}_0$, $\text{results}_0$ $\gets g(0)$
 \State \textbf{if} $\text{slack}_0\le0$ \textbf{then return} $0$, $\text{results}_0$
 \State $m_{\rm lo}\gets0$; $m_{\rm hi}\gets1$
 \While{$m_{\rm hi}-m_{\rm lo}$ exceeds a small tolerance}
  \State $m\gets(m_{\rm lo}+m_{\rm hi})/2$
  \State slack, results $\gets g(m)$
  \State \textbf{if} $slack>0$ \textbf{then} $m_{\rm lo}\gets m$ \textbf{else} $m_{\rm hi}\gets m$
 \EndWhile
 \State $m\gets(m_{\rm lo}+m_{\rm hi})/2$
 \State slack, results $\gets g(m)$
 \State \Return $m$, results
\EndFunction

\State
\Function{ReplenishmentBranchDifference}{$\iota,\theta,\nu$} \Comment{$\iota$: hub-to-hub driving remains (1) or not (0)}
 \State radii $\gets$ \Call{Radii}{$\theta,\iota,\nu$}
 \State \Return slack $J_\rho-l_\rho\phi$ at these radii, results: radii
\EndFunction

\State
\Function{TruckTourBranchDifference}{$\theta,\nu$} \Comment{$\theta$: tours are limited by load (1) or by hours (0)}
 \State $\iota$, radii $\gets$ \Call{FindBranchWeight}{\textsc{ReplenishmentBranchDifference}$(\,\cdot\,,\theta,\nu)$} \label{alg:iota}
 \State \Return slack $(1-\phi)/C-(h+\bar\lambda p/v_T)/\tilde H$ at these radii, results: $\iota$, radii
\EndFunction

\State \Comment{Entry point}
\State $\nu\gets0$
\Repeat
 \State $\theta$, $\iota$, radii $\gets$ \Call{FindBranchWeight}{\textsc{TruckTourBranchDifference}$(\,\cdot\,,\nu)$} \label{alg:regimes}
 \State If the drone workload exceeds capacity, raise $\nu$; if $\nu>0$ and
 capacity is idle, lower $\nu$ toward $0$ \label{alg:nu}
\Until{either $\nu=0$ with the workload within capacity or $\nu>0$ with the
 workload equal to capacity}
\end{algorithmic}
\end{algorithm}

\begin{algorithm}[htbp]
\caption{The two-radius rule: the inverse rule simplified}\label{alg:tworadii}
\small
\begin{algorithmic}[1]
\Require planning zones $z$ (a uniform district is one zone), each with its own address classes $(f_j,n_j,k_j)$, density, and area $A_z$; truck and drone inputs; hub counts $\mathcal N$
\Ensure for each zone, hub count $N_z^*$, radius $r_{F,z}^*$ for clearable classes, and radius $r_{M,z}^*$ for mixed classes
\ForAll{zones $z$} \Comment{all inputs below are those of zone $z$}
 \ForAll{$N\in\mathcal N$}
  \State $\rho\gets N/A_z$; $\bar\ell_\rho\gets$ the smaller of the cell radius $L_\rho$ and the flight limit
  \State For radii $(r_F,r_M)$, set $a_j\gets(r_F/L_\rho)^2$ for classes with $k_j=n_j$, $a_j\gets(r_M/L_\rho)^2$ for classes with $0<k_j<n_j$, and $a_j\gets0$ otherwise \Comment{Eq.~\eqref{eq:coverage}}
  \State $(r_F^N,r_M^N)\gets$ the best of the $25\times25$ pairs of evenly spaced values in $[0,\bar\ell_\rho]$, by the cost $G_\rho(a(r_F,r_M))$ \Comment{Eq.~\eqref{eq:objective}}
  \State Refine the pair by Nelder--Mead; keep the result if it costs less, limited to $[0,\bar\ell_\rho]$
  \State \textbf{if} the drone workload of $a(r_F^N,r_M^N)$ exceeds capacity, Eq.~\eqref{eq:site}, \textbf{then} drop $N$
 \EndFor
 \State $N_z^*\gets$ the remaining hub count with the lowest cost; $(r_{F,z}^*,r_{M,z}^*)\gets(r_F^{N_z^*},r_M^{N_z^*})$
 \State \textbf{if} that cost is not below the zone's truck-only cost $G_0$ \textbf{then} zone $z$ uses trucks only
\EndFor
\State \Return $N_z^*$, $r_{F,z}^*$, $r_{M,z}^*$ for every zone that uses drones
\end{algorithmic}
\end{algorithm}

\end{document}